\documentclass[longauth]{aa}  

\usepackage{graphics}
\usepackage{graphicx}
\usepackage{multicol}
\usepackage{longtable}
\usepackage{supertabular}
\usepackage{txfonts}
\usepackage{color,soul}
\usepackage{placeins}
\usepackage{makecell}
\usepackage{pdflscape}
\usepackage{natbib,twoopt}
\usepackage{soul}
\usepackage{amsmath} 
\usepackage[breaklinks=true]{hyperref} 
\bibpunct{(}{)}{;}{a}{}{,} 
\makeatletter
\newcommandtwoopt{\citeads}[3][][]{\href{http://adsabs.harvard.edu/abs/#3}%
{\def\hyper@linkstart##1##2{}%
\let\hyper@linkend\@empty\citealp[#1][#2]{#3}}}
\newcommandtwoopt{\citepads}[3][][]{\href{http://adsabs.harvard.edu/abs/#3}%
{\def\hyper@linkstart##1##2{}%
\let\hyper@linkend\@empty\citep[#1][#2]{#3}}}
\newcommandtwoopt{\citetads}[3][][]{\href{http://adsabs.harvard.edu/abs/#3}%
{\def\hyper@linkstart##1##2{}%
\let\hyper@linkend\@empty\citet[#1][#2]{#3}}}
\newcommandtwoopt{\citeyearads}[3][][]%
{\href{http://adsabs.harvard.edu/abs/#3}
{\def\hyper@linkstart##1##2{}%
\let\hyper@linkend\@empty\citeyear[#1][#2]{#3}}}
\makeatother

\definecolor{mygreen}{RGB}{0,128,0}

\newcommand{\orcit}[1]{\protect\href{https://orcid.org/#1}{\protect\includegraphics[width=8pt]{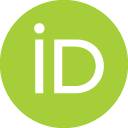}}}
\hypersetup{colorlinks=true,linkcolor=blue,citecolor=blue,urlcolor=blue}

\begin{document}


\title{\textit{Gaia} Data Release 4: High-accuracy dynamics of the nearest stars}

\author{{\it Gaia} Collaboration
\and P.~Kervella\orcit{0000-0003-0626-1749}\inst{\ref{inst:0001},\ref{inst:0002}} \corrauth{pierre.kervella@obspm.fr}
\and P.~Panuzzo\orcit{0000-0002-0016-8271}\inst{\ref{inst:0003},\ref{inst:0001}} \email{pasquale.panuzzo@obspm.fr}
\and F.~Arenou\orcit{0000-0003-2837-3899}\inst{\ref{inst:0003},\ref{inst:0001}} \email{frederic.arenou@obspm.fr}
\and L.~Lindegren\orcit{0000-0002-5443-3026}\inst{\ref{inst:0007}} \email{lennart.lindegren@fysik.lu.se}
\and F.~Th\'{e}venin\orcit{0000-0002-5032-2476}\inst{\ref{inst:0008}} \email{frederic.thevenin@oca.eu}
\and S.A.~Klioner\orcit{0000-0003-4682-7831}\inst{\ref{inst:0009}} \email{sergei.klioner@tu-dresden.de}
\and C.~Babusiaux\orcit{0000-0002-7631-348X}\inst{\ref{inst:0010}} \email{carine.babusiaux@univ-grenoble-alpes.fr}
\and J.-B.~Delisle\orcit{0000-0001-5844-9888}\inst{\ref{inst:0011}} \email{jean-baptiste.delisle@unige.ch}
\and D.~S\'{e}gransan\orcit{0000-0003-2355-8034}\inst{\ref{inst:0011}} \email{Damien.Segransan@unige.ch}
\and A.~Sozzetti\orcit{0000-0002-7504-365X}\inst{\ref{inst:0013}} \email{alessandro.sozzetti@inaf.it}
\and M.~Pinamonti\orcit{0000-0002-4445-1845}\inst{\ref{inst:0013}} \email{matteo.pinamonti@inaf.it}
\and F.~Mignard\orcit{0000-0002-9525-6505}\inst{\ref{inst:0008}} \email{francois.mignard@oca.eu}
\and A.G.A.~Brown\orcit{0000-0002-7419-9679}\inst{\ref{inst:0016}} \email{brown@strw.leidenuniv.nl}
\and A.~Vallenari\orcit{0000-0003-0014-519X}\inst{\ref{inst:0017}} \email{antonella.vallenari@inaf.it}
\and J.~Sahlmann\orcit{0000-0001-9525-3673}\inst{\ref{inst:0018}} \email{johannes.sahlmann@esa.int}
\and J.H.J.~de Bruijne\orcit{0000-0001-6459-8599}\inst{\ref{inst:0019}} \email{jos.de.bruijne@esa.int}
\and T.~Prusti\orcit{0000-0003-3120-7867}\inst{\ref{inst:0020},\ref{inst:0019}} \email{timo.prusti@sci.muni.cz}
\and J.~Bakker\inst{\ref{inst:0018}} \email{jorgo.bakker@esa.int}
\and A.~Barbier\orcit{0009-0004-0983-931X}\inst{\ref{inst:0023}} \email{angelique.barbier@cnes.fr}
\and M.~Biermann\orcit{0000-0002-5791-9056}\inst{\ref{inst:0024}} \email{biermann@ari.uni-heidelberg.de}
\and O.L.~Creevey\orcit{0000-0003-1853-6631}\inst{\ref{inst:0008}} \email{orlagh.creevey@oca.eu}
\and C.~Ducourant\orcit{0000-0003-4843-8979}\inst{\ref{inst:0026}} \email{christine.ducourant@u-bordeaux.fr}
\and D.W.~Evans\orcit{0000-0002-6685-5998}\inst{\ref{inst:0027}} \email{dwe@ast.cam.ac.uk}
\and L.~Eyer\orcit{0000-0002-0182-8040}\inst{\ref{inst:0011}} \email{laurent.eyer@unige.ch}
\and C.~Jordi\orcit{0000-0001-5495-9602}\inst{\ref{inst:0029},\ref{inst:0030},\ref{inst:0031}} \email{carme@fqa.ub.edu}
\and U.~Lammers\orcit{0000-0001-8309-3801}\inst{\ref{inst:0018}} \email{uwe.lammers@esa.int}
\and X.~Luri\orcit{0000-0001-5428-9397}\inst{\ref{inst:0029},\ref{inst:0034},\ref{inst:0030}} \email{xluri@fqa.ub.edu}
\and S.~Randich\orcit{0000-0003-2438-0899}\inst{\ref{inst:0036}} \email{sofia.randich@inaf.it}
\and P.~Sartoretti\orcit{0000-0002-6574-7565}\inst{\ref{inst:0003},\ref{inst:0001}} \email{paola.sartoretti@obspm.fr}
\and R.~Smiljanic\orcit{0000-0003-0942-7855}\inst{\ref{inst:0039}} \email{rsmiljanic@camk.edu.pl}
\and P.~Tanga\orcit{0000-0002-2718-997X}\inst{\ref{inst:0008},\ref{inst:0036}} \email{paolo.tanga@oca.eu}
\and D.~Teyssier\orcit{0000-0002-6261-5292}\inst{\ref{inst:0018},\ref{inst:0043}} \email{david.teyssier@esa.int}
\and N.A.~Walton\orcit{0000-0003-3983-8778}\inst{\ref{inst:0027}} \email{naw@ast.cam.ac.uk}
\and C.~Aerts\orcit{0000-0003-1822-7126}\inst{\ref{inst:0045},\ref{inst:0046},\ref{inst:0047}} \email{conny.aerts@kuleuven.be}
\and C.A.L.~Bailer-Jones\inst{\ref{inst:0047}} \email{bailer-jones@mpia.de}
\and U.~Bastian\orcit{0000-0002-8667-1715}\inst{\ref{inst:0024}} \email{bastian@ari.uni-heidelberg.de}
\and M.~Cropper\orcit{0000-0003-4571-9468}\inst{\ref{inst:0050}} \email{m.cropper@ucl.ac.uk}
\and R.~Drimmel\orcit{0000-0002-1777-5502}\inst{\ref{inst:0013}} \email{ronald.drimmel@inaf.it}
\and A.~Hutton\inst{\ref{inst:0018}} \email{alexander.hutton@esa.int}
\and F.~Jansen\inst{\ref{inst:0053}} \email{Fredericus.A.Jansen@gmail.com}
\and D.~Katz\orcit{0000-0001-7986-3164}\inst{\ref{inst:0001}} \email{david.katz@obspm.fr}
\and M.G.~Lattanzi\orcit{0000-0003-0429-7748}\inst{\ref{inst:0013},\ref{inst:0056}} \email{mario.lattanzi@inaf.it}
\and C.~Nicolas\inst{\ref{inst:0023}} \email{clara.nicolas@cnes.fr}
\and C.~Soubiran\orcit{0000-0003-3304-8134}\inst{\ref{inst:0026}} \email{caroline.soubiran@u-bordeaux.fr}
\and F.~van Leeuwen\orcit{0000-0003-1781-4441}\inst{\ref{inst:0027}} \email{fvl@ast.cam.ac.uk}
\and R.~Andrae\orcit{0000-0001-8006-6365}\inst{\ref{inst:0047},\ref{inst:0061}} \email{andrae@mpia-hd.mpg.de}
\and M.~Audard\orcit{0000-0003-4721-034X}\inst{\ref{inst:0011}} \email{marc.audard@unige.ch}
\and R.~Blomme\orcit{0000-0002-2526-346X}\inst{\ref{inst:0063}} \email{ronny.blomme@oma.be}
\and J.~Casta\~{n}eda\orcit{0000-0001-7820-946X}\inst{\ref{inst:0064},\ref{inst:0029},\ref{inst:0030}} \email{jcastapo@fqa.ub.edu}
\and F.~De Angeli\orcit{0000-0003-1879-0488}\inst{\ref{inst:0027}} \email{fda@ast.cam.ac.uk}
\and C.~Fabricius\orcit{0000-0003-2639-1372}\inst{\ref{inst:0030},\ref{inst:0029},\ref{inst:0034}} \email{claus@fqa.ub.edu}
\and M.~Fouesneau\orcit{0000-0001-9256-5516}\inst{\ref{inst:0047}} \email{fouesneau@mpia.de}
\and Y.~Fr\'{e}mat\orcit{0000-0002-4645-6017}\inst{\ref{inst:0063}} \email{yves.fremat@observatory.be}
\and L.~Galluccio\orcit{0000-0002-8541-0476}\inst{\ref{inst:0008},\ref{inst:0074}} \email{laurent.galluccio@oca.eu}
\and A.~Guerrier\orcit{0009-0009-8218-5670}\inst{\ref{inst:0023}} \email{antoine.guerrier@cnes.fr}
\and U.~Heiter\orcit{0000-0001-6825-1066}\inst{\ref{inst:0076}} \email{ulrike.heiter@physics.uu.se}
\and E.~Masana\orcit{0000-0002-4819-329X}\inst{\ref{inst:0030},\ref{inst:0029},\ref{inst:0034}} \email{emasana@fqa.ub.edu}
\and R.~Messineo\inst{\ref{inst:0080}} \email{rosario.messineo@altecspace.it}
\and K.~Nienartowicz\orcit{0000-0001-5415-0547}\inst{\ref{inst:0081},\ref{inst:0082}} \email{krzysztof.nienartowicz@sedn.ai}
\and F.~Pailler\orcit{0000-0002-4834-481X}\inst{\ref{inst:0023}} \email{frederic.pailler@cnes.fr}
\and W.~Roux\orcit{0000-0002-7816-1950}\inst{\ref{inst:0023}} \email{wilhem.roux@cnes.fr}
\and G.M.~Seabroke\orcit{0000-0003-4072-9536}\inst{\ref{inst:0050}} \email{g.seabroke@ucl.ac.uk}
\and R.~Sordo\orcit{0000-0003-4979-0659}\inst{\ref{inst:0017}} \email{rosanna.sordo@inaf.it}
\and G.~Gracia-Abril\orcit{0009-0002-3537-2982}\inst{\ref{inst:0087},\ref{inst:0024}} \email{gonzalo.gracia@ext.esa.int}
\and A.~Mora\inst{\ref{inst:0043}} \email{Alcione.Mora@ext.esa.int}
\and J.~Portell\orcit{0000-0002-8886-8925}\inst{\ref{inst:0064},\ref{inst:0029},\ref{inst:0030}} \email{jportell@fqa.ub.edu}
\and M.~Altmann\orcit{0000-0002-0530-0913}\inst{\ref{inst:0024},\ref{inst:0094}} \email{maltmann@ari.uni-heidelberg.de}
\and K.~Benson\inst{\ref{inst:0050}} \email{k.benson@ucl.ac.uk}
\and J.~Berthier\orcit{0000-0003-1846-6485}\inst{\ref{inst:0094}} \email{jerome.berthier@obspm.fr}
\and P.W.~Burgess\orcit{0009-0002-6668-4559}\inst{\ref{inst:0027}} \email{pwb30@cam.ac.uk}
\and D.~Busonero\orcit{0000-0002-3903-7076}\inst{\ref{inst:0013}} \email{busonero@oato.inaf.it}
\and G.~Busso\orcit{0000-0003-0937-9849}\inst{\ref{inst:0027}} \email{giorgia@ast.cam.ac.uk}
\and H.~C\'{a}novas\orcit{0000-0001-7668-8022}\inst{\ref{inst:0043}} \email{Hector.Canovas@ext.esa.int}
\and J.M.~Carrasco\orcit{0000-0002-3029-5853}\inst{\ref{inst:0034},\ref{inst:0029},\ref{inst:0030}} \email{carrasco@fqa.ub.edu}
\and B.~Carry\orcit{0000-0001-5242-3089}\inst{\ref{inst:0008}} \email{benoit.carry@oca.eu}
\and A.~Cellino\orcit{0000-0002-6645-334X}\inst{\ref{inst:0013}} \email{alberto.cellino@inaf.it}
\and N.~Cheek\inst{\ref{inst:0106}} \email{Neil.Cheek@ext.esa.int}
\and G.~Clementini\orcit{0000-0001-9206-9723}\inst{\ref{inst:0107}} \email{gisella.clementini@inaf.it}
\and Y.~Damerdji\orcit{0000-0002-3107-4024}\inst{\ref{inst:0108},\ref{inst:0109},\ref{inst:0110}} \email{yassine.damerdji@uliege.be}
\and M.~Davidson\orcit{0000-0001-9271-4411}\inst{\ref{inst:0111}} \email{mdv@roe.ac.uk}
\and P.~de Teodoro\inst{\ref{inst:0018}} \email{pilar.deteodoro@gmail.com}
\and L.~Delchambre\orcit{0000-0003-2559-408X}\inst{\ref{inst:0109}} \email{ldelchambre@uliege.be}
\and A.~Dell'Oro\orcit{0000-0003-1561-9685}\inst{\ref{inst:0036}} \email{aldo.delloro@inaf.it}
\and E.~Fraile Garcia\orcit{0000-0001-7742-9663}\inst{\ref{inst:0115}} \email{emilio.fraile.garcia@ext.esa.int}
\and D.~Garabato\orcit{0000-0002-7133-6623}\inst{\ref{inst:0116},\ref{inst:0117}} \email{daniel.garabato@udc.es}
\and P.~Garc\'{i}a-Lario\orcit{0000-0003-4039-8212}\inst{\ref{inst:0018}} \email{Pedro.Garcia.Lario@esa.int}
\and N.~Garralda Torres\inst{\ref{inst:0119}} \email{nora.garraldatorres@ext.esa.int}
\and P.~Gavras\orcit{0000-0002-4383-4836}\inst{\ref{inst:0115}} \email{panagiotis.gavras@ext.esa.int}
\and R.~Haigron\inst{\ref{inst:0003},\ref{inst:0001}} \email{regis.haigron@obspm.fr}
\and N.C.~Hambly\orcit{0000-0002-9901-9064}\inst{\ref{inst:0111}} \email{nch@roe.ac.uk}
\and D.L.~Harrison\orcit{0000-0001-8687-6588}\inst{\ref{inst:0027}} \email{dlh@ast.cam.ac.uk}
\and D.~Hatzidimitriou\orcit{0000-0002-5415-0464}\inst{\ref{inst:0125}} \email{deshatzi@phys.uoa.gr}
\and J.~Hern\'{a}ndez\orcit{0000-0002-0361-4994}\inst{\ref{inst:0018}} \email{Jose.Hernandez@esa.int}
\and S.T.~Hodgkin\orcit{0000-0002-5470-3962}\inst{\ref{inst:0027}} \email{sth@ast.cam.ac.uk}
\and B.~Holl\orcit{0000-0001-6220-3266}\inst{\ref{inst:0011},\ref{inst:0082}} \email{berry.holl@unige.ch}
\and S.~Jamal\orcit{0000-0002-3929-6668}\inst{\ref{inst:0047}} \email{sarajamal.pro@gmail.com}
\and G.~Jevardat de Fombelle\orcit{0000-0001-6166-8221}\inst{\ref{inst:0011}} \email{gregory.jevardat@unige.ch}
\and S.~Jordan\orcit{0000-0001-6316-6831}\inst{\ref{inst:0024}} \email{jordan@ari.uni-heidelberg.de}
\and A.~Krone-Martins\orcit{0000-0002-2308-6623}\inst{\ref{inst:0133},\ref{inst:0134}} \email{algol@uci.edu}
\and A.C.~Lanzafame\orcit{0000-0002-2697-3607}\inst{\ref{inst:0135},\ref{inst:0136}} \email{alessandro.lanzafame@inaf.it}
\and A.~Lobel\orcit{0000-0001-5030-019X}\inst{\ref{inst:0063}} \email{alex.lobel@oma.be}
\and W.~L\"{o}ffler\orcit{0009-0003-1319-5601}\inst{\ref{inst:0024}} \email{loeffler@ari.uni-heidelberg.de}
\and A.~Lorca\orcit{0000-0002-7985-250X}\inst{\ref{inst:0139}} \email{Alejandro.Lorca@ext.esa.int}
\and O.~Marchal\orcit{0000-0001-7461-8928}\inst{\ref{inst:0140}} \email{olivier.marchal@astro.unistra.fr}
\and P.M.~Marrese\orcit{0000-0002-8162-3810}\inst{\ref{inst:0074},\ref{inst:0142}} \email{paola.marrese@inaf.it}
\and A.~Moitinho\orcit{0000-0003-0822-5995}\inst{\ref{inst:0143},\ref{inst:0144}} \email{andre@sim.ul.pt}
\and P.~Montegriffo\orcit{0000-0001-5013-5948}\inst{\ref{inst:0107}} \email{paolo.montegriffo@inaf.it}
\and K.~Muinonen\orcit{0000-0001-8058-2642}\inst{\ref{inst:0146},\ref{inst:0147}} \email{karri.muinonen@helsinki.fi}
\and M.~Nu\~{n}ez Campos\inst{\ref{inst:0139}} \email{Maria.Del.Mar.Nunez.Campos@ext.esa.int}
\and I.~Oreshina-Slezak\inst{\ref{inst:0008}} \email{inna.slezak@oca.eu}
\and P.~Osborne\orcit{0000-0003-4482-3538}\inst{\ref{inst:0027}} \email{posborne@ast.cam.ac.uk}
\and E.~Pancino\orcit{0000-0003-0788-5879}\inst{\ref{inst:0036}} \email{elena.pancino@inaf.it}
\and T.~Pauwels\inst{\ref{inst:0063}} \email{thierry.pauwels@oma.be}
\and A.~Recio-Blanco\orcit{0000-0002-6550-7377}\inst{\ref{inst:0008}} \email{arecio@oca.eu}
\and M.~Riello\orcit{0000-0002-3134-0935}\inst{\ref{inst:0027}} \email{mriello@ast.cam.ac.uk}
\and A.C.~Robin\orcit{0000-0001-8654-9499}\inst{\ref{inst:0155}} \email{annie.robin@obs-besancon.fr}
\and T.~Roegiers\orcit{0000-0002-1231-4440}\inst{\ref{inst:0156}} \email{tineke.roegiers@ext.esa.int}
\and L.M.~Sarro\orcit{0000-0002-5622-5191}\inst{\ref{inst:0157}} \email{lsb@dia.uned.es}
\and C.~Siopis\orcit{0000-0002-6267-2924}\inst{\ref{inst:0158},\ref{inst:0159}} \email{Christos.Siopis@ulb.be}
\and M.~Smith\inst{\ref{inst:0050}} \email{ms2@mssl.ucl.ac.uk}
\and E.~Utrilla\inst{\ref{inst:0161}} \email{enrique.utrillamolina@ext.esa.int}
\and K.~Weingrill\orcit{0000-0002-8163-2493}\inst{\ref{inst:0162}} \email{kweingrill@aip.de}
\and H.~Zhao\orcit{0000-0003-2645-6869}\inst{\ref{inst:0163}} \email{he.zhao@imu.edu.cn}
\and U.~Abbas\orcit{0000-0002-5076-766X}\inst{\ref{inst:0013}} \email{ummi.abbas@inaf.it}
\and P.~\'{A}brah\'{a}m\orcit{0000-0001-6015-646X}\inst{\ref{inst:0165},\ref{inst:0166}} \email{abraham@konkoly.hu}
\and A.~Abreu Aramburu\orcit{0000-0003-3959-0856}\inst{\ref{inst:0167}} \email{asabre01@ucm.es}
\and S.~Ahmed\orcit{0000-0001-8304-5586}\inst{\ref{inst:0027}} \email{sa2173@ast.cam.ac.uk}
\and V.S.~Akhmetov\orcit{0000-0001-8824-9385}\inst{\ref{inst:0013},\ref{inst:0170},\ref{inst:0171}} \email{volodymyr.akhmetov@inaf.it}
\and B.~Alessi\orcit{0000-0003-3900-0254}\inst{\ref{inst:0143}} \email{bsalessi@fc.ul.pt}
\and D.~Almeida\orcit{0009-0007-7230-1434}\inst{\ref{inst:0143},\ref{inst:0144},\ref{inst:0175}} \email{duarte.almeida@sim.ul.pt}
\and G.~Altavilla\orcit{0000-0002-9934-1352}\inst{\ref{inst:0074},\ref{inst:0142}} \email{giuseppe.altavilla@inaf.it}
\and M.A.~\'{A}lvarez\orcit{0000-0002-6786-2620}\inst{\ref{inst:0116},\ref{inst:0117}} \email{marco.antonio.agonzalez@udc.es}
\and F.~Anders\orcit{0000-0003-4524-9363}\inst{\ref{inst:0029},\ref{inst:0034},\ref{inst:0030}} \email{fanders@fqa.ub.edu}
\and R.I.~Anderson\orcit{0000-0001-8089-4419}\inst{\ref{inst:0183}} \email{richard.anderson@uni-goettingen.de}
\and E.~Anglada Varela\orcit{0000-0001-7563-0689}\inst{\ref{inst:0139}} \email{Eduardo.Anglada@ext.esa.int}
\and T.~Antoja\orcit{0000-0003-2595-5148}\inst{\ref{inst:0029},\ref{inst:0034},\ref{inst:0030}} \email{tantoja@fqa.ub.edu}
\and S.~Baig\orcit{0009-0004-8992-680X}\inst{\ref{inst:0188}} \email{sayanbaig@gmail.com}
\and D.~Baines\orcit{0000-0002-6923-3756}\inst{\ref{inst:0018}} \email{Deborah.Baines@esa.int}
\and S.G.~Baker\orcit{0000-0002-6436-1257}\inst{\ref{inst:0050}} \email{Steven.Baker@ucl.ac.uk}
\and L.~Balaguer-N\'{u}\~{n}ez\orcit{0000-0001-9789-7069}\inst{\ref{inst:0030},\ref{inst:0029},\ref{inst:0034}} \email{lola.balaguer@ub.edu}
\and Z.~Balog\orcit{0000-0003-1748-2926}\inst{\ref{inst:0024}} \email{zoltan.balog@alumni.uni-heidelberg.de}
\and C.~Barache\inst{\ref{inst:0094}} \email{christophe.barache@obspm.fr}
\and A.~Barbieri\orcit{0009-0004-8303-0076}\inst{\ref{inst:0196},\ref{inst:0017},\ref{inst:0011}} \email{adriana.barbieri@phd.unipd.it}
\and M.A.~Barstow\orcit{0000-0002-7116-3259}\inst{\ref{inst:0199}} \email{mab@le.ac.uk}
\and S.~Bartolom\'{e}\orcit{0000-0002-6290-6030}\inst{\ref{inst:0064},\ref{inst:0029},\ref{inst:0030}} \email{sbartolome@fqa.ub.edu}
\and D.~Bashi\orcit{0000-0002-9035-2645}\inst{\ref{inst:0203},\ref{inst:0204},\ref{inst:0027}} \email{dolev.bashi@biu.ac.il}
\and J.-L.~Bassilana\inst{\ref{inst:0206}} \email{jean-luc.bassilana@thalesgroup.com}
\and N.~Baudeau\orcit{0009-0002-9116-3296}\inst{\ref{inst:0207}} \email{nicolas.baudeau.external@cnes.fr}
\and U.~Becciani\orcit{0000-0002-4389-8688}\inst{\ref{inst:0135}} \email{ugo.becciani@inaf.it}
\and M.~Bellazzini\orcit{0000-0001-8200-810X}\inst{\ref{inst:0107}} \email{michele.bellazzini@inaf.it}
\and W.~Beordo\orcit{0000-0002-5094-1306}\inst{\ref{inst:0013},\ref{inst:0211}} \email{william.beordo@inaf.it}
\and M.~Bernet\orcit{0000-0001-7503-1010}\inst{\ref{inst:0029},\ref{inst:0034},\ref{inst:0030}} \email{bernet.marcel@gmail.com}
\and C.~Bertolotto\inst{\ref{inst:0080}} \email{chiara.bertolotto@altecspace.it}
\and S.~Bertone\orcit{0000-0001-9885-8440}\inst{\ref{inst:0013},\ref{inst:0217}} \email{stefano.bertone@inaf.it}
\and L.~Bianchi\orcit{0000-0002-7999-4372}\inst{\ref{inst:0218}} \email{bianchi@eurixgroup.com}
\and A.~Binnenfeld\orcit{0000-0002-9319-3838}\inst{\ref{inst:0219}} \email{avrahambinn@gmail.com}
\and J.~Bland-Hawthorn\orcit{0000-0001-7516-4016}\inst{\ref{inst:0220}} \email{jonathan.bland-hawthorn@sydney.edu.au}
\and T.~Boch\orcit{0000-0001-5818-2781}\inst{\ref{inst:0140}} \email{thomas.boch@astro.unistra.fr}
\and C.~Boeche\inst{\ref{inst:0017}} \email{corrado.boeche@inaf.it}
\and F.~Boix Duran\orcit{0009-0000-6092-1256}\inst{\ref{inst:0030},\ref{inst:0029},\ref{inst:0034}} \email{boix@fqa.ub.edu}
\and A.~Bombrun\inst{\ref{inst:0226}} \email{alex@bombrunbecker.com}
\and D.~Bossini\orcit{0000-0002-9480-8400}\inst{\ref{inst:0196},\ref{inst:0017}} \email{diego.bossini@unipd.it}
\and S.~Bouquillon\inst{\ref{inst:0094}} \email{sebastien.bouquillon@obspm.fr}
\and J.~Braine\orcit{0000-0003-1740-1284}\inst{\ref{inst:0026}} \email{jonathan.braine@u-bordeaux.fr}
\and L.~Bramante\inst{\ref{inst:0080}} \email{lorenzo.bramante@altecspace.it}
\and E.~Breedt\orcit{0000-0001-6180-3438}\inst{\ref{inst:0027}} \email{ebreedt@ast.cam.ac.uk}
\and N.~Brouillet\orcit{0000-0002-3274-7024}\inst{\ref{inst:0026}} \email{nathalie.brouillet@u-bordeaux.fr}
\and B.~Bucciarelli\orcit{0000-0002-5303-0268}\inst{\ref{inst:0013},\ref{inst:0211}} \email{bucciarelli@oato.inaf.it}
\and A.G.~Butkevich\orcit{0000-0002-4098-3588}\inst{\ref{inst:0013}} \email{alexey.butkevich@inaf.it}
\and R.~Buzzi\orcit{0000-0001-9389-5701}\inst{\ref{inst:0013}} \email{raffaella.buzzi@inaf.it}
\and I.~Caballero\orcit{0000-0001-7675-7956}\inst{\ref{inst:0238}} \email{Isabel.Caballero.Domenech@ext.esa.int}
\and D.~Cabezas\inst{\ref{inst:0106}} \email{David.Cabezas@ext.esa.int}
\and E.~Caffau\orcit{0000-0001-6011-6134}\inst{\ref{inst:0001}} \email{elisabetta.caffau@obspm.fr}
\and R.~Cancelliere\orcit{0000-0002-9120-3799}\inst{\ref{inst:0241}} \email{rossella.cancelliere@unito.it}
\and T.~Cantat-Gaudin\orcit{0000-0001-8726-2588}\inst{\ref{inst:0047}} \email{tristancantat@gmail.com}
\and C.~Cantero Mitjans\orcit{0000-0003-2073-782X}\inst{\ref{inst:0011}} \email{ccanteromitjans@gmail.com}
\and D.~Capilla Guilarte\inst{\ref{inst:0027}} \email{davidcapillag@gmail.com}
\and R.~Carballo\orcit{0000-0001-7412-2498}\inst{\ref{inst:0245}} \email{ruth.carballo@unican.es}
\and M.I.~Carnerero\orcit{0000-0001-5843-5515}\inst{\ref{inst:0013}} \email{maria.carnerero@inaf.it}
\and L.~Casamiquela\orcit{0000-0001-5238-8674}\inst{\ref{inst:0001}} \email{laia.casamiquela@obspm.fr}
\and A.R.~Casey\orcit{0000-0003-0174-0564}\inst{\ref{inst:0248},\ref{inst:0249}} \email{andrew.casey@monash.edu}
\and M.~Castellani\orcit{0000-0002-7650-7428}\inst{\ref{inst:0074}} \email{marco.castellani@inaf.it}
\and A.~Castro-Ginard\orcit{0000-0002-9419-3725}\inst{\ref{inst:0034},\ref{inst:0029},\ref{inst:0030}} \email{acastro@fqa.ub.edu}
\and V.~Cesare\orcit{0000-0003-1119-4237}\inst{\ref{inst:0254}} \email{valentina.cesare@inaf.it}
\and S.~Chamarthi\inst{\ref{inst:0027}} \email{siree.chamarthi@gmail.com}
\and P.~Charlot\orcit{0000-0002-9142-716X}\inst{\ref{inst:0026}} \email{patrick.charlot@u-bordeaux.fr}
\and C.~Chaudet\orcit{0000-0003-2535-0202}\inst{\ref{inst:0082}} \email{claude.chaudet@unige.ch}
\and L.~Chemin\orcit{0000-0002-3834-7937}\inst{\ref{inst:0258},\ref{inst:0140}} \email{laurent.chemin@unistra.fr}
\and A.~Chiavassa\orcit{0000-0003-3891-7554}\inst{\ref{inst:0008}} \email{andrea.chiavassa@oca.eu}
\and N.~Chornay\orcit{0000-0002-8767-3907}\inst{\ref{inst:0082}} \email{nickchornay@gmail.com}
\and D.~Chosson\orcit{0009-0009-2092-5514}\inst{\ref{inst:0003},\ref{inst:0001}} \email{dylan.chosson@obspm.fr}
\and M.~Chritin\inst{\ref{inst:0011}} \email{Mathurin.Chritin@unige.ch}
\and W.J.~Cooper\orcit{0000-0003-3501-8967}\inst{\ref{inst:0188},\ref{inst:0013}} \email{w.cooper@herts.ac.uk}
\and T.~Cornez\inst{\ref{inst:0206}} \email{thomas-t.cornez@thalesgroup.com}
\and A.~Couanon\inst{\ref{inst:0206}} \email{antoine.couanon.external@cnes.fr}
\and S.~Cowell\inst{\ref{inst:0027}} \email{sc-ast@uk.fea.st}
\and N.~Cristi-Cambiaso\orcit{0009-0005-2053-1671}\inst{\ref{inst:0008},\ref{inst:0271}} \email{nicolas.cristi@oca.eu}
\and M.~Crosta\orcit{0000-0003-4369-3786}\inst{\ref{inst:0013},\ref{inst:0273}} \email{mariateresa.crosta@inaf.it}
\and C.~Crowley\orcit{0000-0002-9391-9360}\inst{\ref{inst:0274}} \email{cian.crowley@ext.esa.int}
\and M.~Cruz Reyes\orcit{0000-0003-2443-173X}\inst{\ref{inst:0275}} \email{mauricio.cruzre@gmail.com}
\and C.~Dafonte\orcit{0000-0003-4693-7555}\inst{\ref{inst:0116},\ref{inst:0117}} \email{dafonte@udc.es}
\and M.~Dal Ponte\orcit{0000-0003-1056-2747}\inst{\ref{inst:0017}} \email{mari.dalponte@gmail.com}
\and M.~David\orcit{0000-0002-4172-3112}\inst{\ref{inst:0279}} \email{marc.david@uantwerpen.be}
\and P.~de Laverny\orcit{0000-0002-2817-4104}\inst{\ref{inst:0008}} \email{Patrick.de\_Laverny@oca.eu}
\and R.~De March\orcit{0000-0003-0567-842X}\inst{\ref{inst:0080}} \email{ruben.demarch@altecspace.it}
\and J.~De Ridder\orcit{0000-0001-6726-2863}\inst{\ref{inst:0045}} \email{joris.deridder@kuleuven.be}
\and G.~De Somma\orcit{0000-0002-5819-3461}\inst{\ref{inst:0283},\ref{inst:0284}} \email{giulia.desomma@inaf.it}
\and R.~de Souza\orcit{0009-0007-7669-0254}\inst{\ref{inst:0285}} \email{ronaldo@astro.iag.usp.br}
\and A.~de Torres\inst{\ref{inst:0274}} \email{Alfonso.DeTorres@ext.esa.int}
\and E.F.~del Peloso\inst{\ref{inst:0024}} \email{eduardo@fernandezdelpeloso.com}
\and M.~Delbo\orcit{0000-0002-8963-2404}\inst{\ref{inst:0008}} \email{marco.delbo@obs-nice.fr}
\and A.~Delgado\inst{\ref{inst:0115}} \email{Arancha.Delgado@ext.esa.int}
\and L.~Denglos\inst{\ref{inst:0023}} \email{leo.denglos@cnes.fr}
\and T.E.~Dharmawardena\orcit{0000-0002-9583-5216}\inst{\ref{inst:0047},\ref{inst:0249},\ref{inst:0248}} \email{thavisha.dharmawardena@monash.edu}
\and F.~Di Giacomo\orcit{0000-0002-9180-1019}\inst{\ref{inst:0017}} \email{federico.digiacomo@inaf.it}
\and C.~Diener\inst{\ref{inst:0027},\ref{inst:0296}} \email{catrina.diener@sbfi.admin.ch}
\and E.~Distefano\orcit{0000-0002-2448-2513}\inst{\ref{inst:0135}} \email{elisa.distefano@inaf.it}
\and C.~Dolding\orcit{0009-0003-7199-6108}\inst{\ref{inst:0050}} \email{c.dolding@ucl.ac.uk}
\and I.~Dolgakov\orcit{0009-0009-8144-3789}\inst{\ref{inst:0009}} \email{ivan.dolgakov@tu-dresden.de}
\and K.~Dsilva\orcit{0000-0002-1476-9772}\inst{\ref{inst:0158},\ref{inst:0159}} \email{karan.singh.dsilva@ulb.be}
\and K.~El-Badry\orcit{0000-0002-6871-1752}\inst{\ref{inst:0302},\ref{inst:0047}} \email{kelbadry@caltech.edu}
\and H.~Enke\orcit{0000-0002-2366-8316}\inst{\ref{inst:0162}} \email{henke@aip.de}
\and J.J.~Escribano\inst{\ref{inst:0043}} \email{juanjose.escribano@ext.esa.int}
\and P.~Esquej\inst{\ref{inst:0115}} \email{Pilar.Esquej@ext.esa.int}
\and M.~Fabrizio\orcit{0000-0001-5829-111X}\inst{\ref{inst:0074},\ref{inst:0142}} \email{michele.fabrizio@inaf.it}
\and S.~Faes\orcit{0009-0005-3013-7774}\inst{\ref{inst:0003}} \email{sebastien.faes@obspm.fr}
\and S.~Faigler\orcit{0000-0002-8368-5724}\inst{\ref{inst:0310}} \email{simchonf@mail.tau.ac.il}
\and M.~Fatovi\'{c}\orcit{0000-0003-1911-4326}\inst{\ref{inst:0311},\ref{inst:0312},\ref{inst:0283}} \email{mfatovic@irb.hr}
\and G.~Fedorets\orcit{0000-0002-8418-4809}\inst{\ref{inst:0314}} \email{grigori.fedorets@helsinki.fi}
\and A.~Fernandez Centeno\inst{\ref{inst:0106}} \email{alejandro.fernandezcenteno@ext.esa.int}
\and J.~Fern\'{a}ndez-Hern\'{a}ndez\inst{\ref{inst:0115}} \email{Jorge.Fernandez.Hernandez@ext.esa.int}
\and P.~Fernique\orcit{0000-0002-3304-2923}\inst{\ref{inst:0140}} \email{pierre.fernique@astro.unistra.fr}
\and A.~Fienga\orcit{0000-0002-4755-7637}\inst{\ref{inst:0318},\ref{inst:0319}} \email{fienga@geoazur.unice.fr}
\and F.~Figueras\orcit{0000-0002-3393-0007}\inst{\ref{inst:0029},\ref{inst:0034},\ref{inst:0030}} \email{cesca@fqa.ub.edu}
\and L.~Filipello\orcit{0009-0004-1059-5316}\inst{\ref{inst:0013},\ref{inst:0211}} \email{lorenzo.filipello@inaf.it}
\and C.~Fouron\inst{\ref{inst:0207}} \email{celine.fouron.external@cnes.fr}
\and M.~Gai\orcit{0000-0001-9008-134X}\inst{\ref{inst:0013}} \email{mario.gai@inaf.it}
\and N.~Gaillard\orcit{0009-0007-9914-4109}\inst{\ref{inst:0018},\ref{inst:0328}} \email{nellygaillard.ng@gmail.com}
\and M.~Galinier\orcit{0000-0001-7920-0133}\inst{\ref{inst:0329}} \email{marjorie.galinier@inaf.it}
\and A.~Garcia-Serrano\orcit{0009-0001-7124-2766}\inst{\ref{inst:0030},\ref{inst:0029},\ref{inst:0034}} \email{agarcias@icc.ub.edu}
\and A.~Garofalo\orcit{0000-0002-5907-0375}\inst{\ref{inst:0107}} \email{alessia.garofalo@inaf.it}
\and E.~Gerlach\orcit{0000-0002-9533-2168}\inst{\ref{inst:0009}} \email{enrico.gerlach@tu-dresden.de}
\and R.~Geyer\orcit{0000-0001-6967-8707}\inst{\ref{inst:0009}} \email{robin.geyer@tu-dresden.de}
\and P.~Giacobbe\orcit{0000-0001-7034-7024}\inst{\ref{inst:0013}} \email{paolo.giacobbe@inaf.it}
\and G.~Gilmore\orcit{0000-0003-4632-0213}\inst{\ref{inst:0027},\ref{inst:0338}} \email{gil@ast.cam.ac.uk}
\and S.~Girona\orcit{0000-0002-1975-1918}\inst{\ref{inst:0339}} \email{sergi.girona@bsc.es}
\and G.~Giuffrida\orcit{0000-0002-8979-4614}\inst{\ref{inst:0074}} \email{giuliano.giuffrida@gmail.com}
\and A.~Gomboc\orcit{0000-0002-0908-914X}\inst{\ref{inst:0341}} \email{andreja.gomboc@ung.si}
\and A.~Gomez\orcit{0000-0002-3796-3690}\inst{\ref{inst:0116}} \email{angel.gomez@udc.es}
\and J.~Gonz\'{a}lez-N\'{u}\~{n}ez\orcit{0000-0001-5311-5555}\inst{\ref{inst:0106},\ref{inst:0344}} \email{juangnu@gmail.com}
\and E.~Gosset\inst{\ref{inst:0109}} \email{Eric.Gosset@uliege.be}
\and M.~Granvik\orcit{0000-0002-5624-1888}\inst{\ref{inst:0146},\ref{inst:0347}} \email{mgranvik@iki.fi}
\and V.~Gregori Barrera\inst{\ref{inst:0030},\ref{inst:0029},\ref{inst:0034}} \email{victorr.gregorii@gmail.com}
\and B.~Grieger\orcit{0000-0002-9420-4295}\inst{\ref{inst:0139}} \email{b.grieger@winterfell.hamburg}
\and R.~Guerra\orcit{0000-0002-9850-8982}\inst{\ref{inst:0018}} \email{rocio.guerra@esa.int}
\and R.~Guti\'{e}rrez-S\'{a}nchez\orcit{0009-0003-1500-4733}\inst{\ref{inst:0353}} \email{raulguti@gmail.com}
\and S.~Harnqvist\orcit{0000-0002-6315-5531}\inst{\ref{inst:0111}} \email{sharnqvi@ed.ac.uk}
\and M.~Haywood\orcit{0000-0003-0434-0400}\inst{\ref{inst:0001}} \email{misha.haywood@obspm.fr}
\and A.~Helmi\orcit{0000-0003-3937-7641}\inst{\ref{inst:0356}} \email{ahelmi@astro.rug.nl}
\and S.L.~Hidalgo\orcit{0000-0002-0002-9298}\inst{\ref{inst:0357},\ref{inst:0358}} \email{sebhidrod@gmail.com}
\and T.~Hilger\orcit{0000-0003-1646-0063}\inst{\ref{inst:0009}} \email{thomas.hilger@gmail.com}
\and D.~Hobbs\orcit{0000-0002-2696-1366}\inst{\ref{inst:0007}} \email{david.hobbs@fysik.lu.se}
\and C.~Hottier\orcit{0000-0002-3498-3944}\inst{\ref{inst:0003}} \email{clement.hottier@obspm.fr}
\and H.E.~Huckle\inst{\ref{inst:0050}} \email{h.huckle@ucl.ac.uk}
\and P.~Huijse\orcit{0000-0003-3541-1697}\inst{\ref{inst:0045},\ref{inst:0364}} \email{pablo.huijse@kuleuven.be}
\and J.~Hurtado Moreno\inst{\ref{inst:0064},\ref{inst:0029},\ref{inst:0030}} \email{joel.hurtado@icc.ub.edu}
\and M.~Illingworth\inst{\ref{inst:0111}} \email{m.illingworth@roe.ac.uk}
\and \'{O}.~Jim\'{e}nez-Arranz\orcit{0000-0001-7434-5165}\inst{\ref{inst:0007}} \email{oscar.jimenez\_arranz@fysik.lu.se}
\and A.~Jorissen\orcit{0000-0002-1883-4578}\inst{\ref{inst:0158},\ref{inst:0159}} \email{Alain.Jorissen@ulb.be}
\and J.~Juaristi Campillo\inst{\ref{inst:0024}} \email{juaristi@uni-heidelberg.de}
\and T.~Juhasz\inst{\ref{inst:0165}} \email{juhasz.timea@csfk.org}
\and Z.~Kaczmarek\orcit{0009-0007-4089-5012}\inst{\ref{inst:0024}} \email{zofia.kaczmarek@uni-heidelberg.de}
\and I.N.~Kallimanis\orcit{0009-0003-9842-7087}\inst{\ref{inst:0017},\ref{inst:0196}} \email{ioannis.kallimanis@inaf.it}
\and S.~Khanna\orcit{0000-0002-2604-4277}\inst{\ref{inst:0013}} \email{shourya.khanna@inaf.it}
\and G.~Kordopatis\orcit{0000-0002-9035-3920}\inst{\ref{inst:0008}} \email{gkordo@oca.eu}
\and A.J.~Korn\orcit{0000-0002-3881-6756}\inst{\ref{inst:0076}} \email{andreas.korn@physics.uu.se}
\and \'{A}.~K\'{o}sp\'{a}l\orcit{0000-0001-7157-6275}\inst{\ref{inst:0165}} \email{kospal.agnes@csfk.org}
\and Z.~Kostrzewa-Rutkowska\inst{\ref{inst:0016},\ref{inst:0119}} \email{zuzanna.kostrzewa@gmail.com}
\and K.~Kruszy\'{n}ska\orcit{0000-0002-2729-5369}\inst{\ref{inst:0383},\ref{inst:0384}} \email{kruszynskakat@gmail.com}
\and V.~Lainey\orcit{0000-0003-1618-4281}\inst{\ref{inst:0094}} \email{valery.lainey@obspm.fr}
\and S.~Lambert\orcit{0000-0001-6759-5502}\inst{\ref{inst:0386}} \email{sebastien.lambert@obspm.fr}
\and A.F.~Lanza\orcit{0000-0001-5928-7251}\inst{\ref{inst:0135}} \email{antonino.lanza@inaf.it}
\and C. F. P.~Laporte\inst{\ref{inst:0001},\ref{inst:0389}} \email{chervin.laporte@obspm.fr}
\and A.~Latorre\inst{\ref{inst:0029}} \email{tonilatorre.c@gmail.com}
\and J.-F.~Le Campion\inst{\ref{inst:0026}} \email{jf\_le\_campion@orange.fr}
\and Y.~Lebreton\orcit{0000-0002-4834-2144}\inst{\ref{inst:0001},\ref{inst:0393}} \email{yveline.lebreton@obspm.fr}
\and T.~Lebzelter\orcit{0000-0002-0702-7551}\inst{\ref{inst:0166}} \email{thomas.lebzelter@univie.ac.at}
\and S.~Leccia\orcit{0000-0001-5685-6930}\inst{\ref{inst:0283}} \email{silvio.leccia@inaf.it}
\and N.~Leclerc\orcit{0009-0001-5569-6098}\inst{\ref{inst:0003},\ref{inst:0001}} \email{nicolas.leclerc@obspm.fr}
\and I.~Lecoeur-Taibi\orcit{0000-0003-0029-8575}\inst{\ref{inst:0082}} \email{Isabelle.Taibi@gmail.com}
\and G.~Lecoutre\inst{\ref{inst:0155}} \email{gautier.lecoutre@univ-fcomte.fr}
\and S.~Liao\orcit{0000-0002-9346-0211}\inst{\ref{inst:0056},\ref{inst:0013},\ref{inst:0402}} \email{shilongliao@gmail.com}
\and L.~Liberato\orcit{0000-0003-3433-6269}\inst{\ref{inst:0008}} \email{luana.liberato@oca.eu}
\and E.~Licata\orcit{0000-0002-5203-0135}\inst{\ref{inst:0013}} \email{enrico.licata@inaf.it}
\and T.A.~Lister\orcit{0000-0002-3818-7769}\inst{\ref{inst:0383}} \email{tlister@lcogt.net}
\and Z.~Liu\orcit{0009-0004-6815-5794}\inst{\ref{inst:0094}} \email{ziyu.liu@obspm.fr}
\and J.~L\'{o}pez-Miralles\orcit{0000-0002-6187-2713}\inst{\ref{inst:0238}} \email{jose.lopezmiralles@ext.esa.int}
\and C.~Loup\inst{\ref{inst:0140}} \email{cecile.loup@astro.unistra.fr}
\and M.~Madar\'{a}sz\orcit{0009-0005-4037-5506}\inst{\ref{inst:0165},\ref{inst:0410}} \email{mate.madarasz.01@gmail.com}
\and L.~Mahy\orcit{0000-0003-0688-7987}\inst{\ref{inst:0063}} \email{laurent.mahy@oma.be}
\and K.~Makan\orcit{0000-0003-3157-1191}\inst{\ref{inst:0162}} \email{kmakan@aip.de}
\and H.~Manche\inst{\ref{inst:0094}} \email{herve.manche@obspm.fr}
\and R.~Manick\orcit{0000-0001-7633-7038}\inst{\ref{inst:0003}} \email{rajeevmnck@gmail.com}
\and R.G.~Mann\orcit{0000-0002-0194-325X}\inst{\ref{inst:0111}} \email{rgm@roe.ac.uk}
\and M.~Manteiga\orcit{0000-0002-7711-5581}\inst{\ref{inst:0116},\ref{inst:0117}} \email{manteiga@udc.es}
\and C.P.~Marcellino\orcit{0009-0004-1508-1218}\inst{\ref{inst:0135}} \email{cristina.marcellino@inaf.it}
\and J.M.~Marchant\orcit{0000-0002-3678-3145}\inst{\ref{inst:0419}} \email{j.marchant@ljmu.ac.uk}
\and M.~Marconi\orcit{0000-0002-1330-2927}\inst{\ref{inst:0283}} \email{marcella.marconi@inaf.it}
\and D.~Mar\'{i}n Pina\orcit{0000-0001-6482-1842}\inst{\ref{inst:0029},\ref{inst:0030},\ref{inst:0423}} \email{daniel.marin@uni-heidelberg.de}
\and S.~Marinoni\orcit{0000-0001-7990-6849}\inst{\ref{inst:0074},\ref{inst:0142}} \email{silvia.marinoni@inaf.it}
\and D.J.~Marshall\orcit{0000-0003-3956-3524}\inst{\ref{inst:0426}} \email{douglas.marshall@utoulouse.fr}
\and J.~Mart\'{i}n Lozano\orcit{0009-0001-2435-6680}\inst{\ref{inst:0106}} \email{jaime@findaspacejob.com}
\and L.~Martin Polo\inst{\ref{inst:0106}} \email{Luis.MartinPolo@esa.int}
\and J.M.~Mart\'{i}n-Fleitas\orcit{0000-0002-8594-569X}\inst{\ref{inst:0139}} \email{Juan.Manuel.Martin.Fleitas@ext.esa.int}
\and G.~Marton\orcit{0000-0002-1326-1686}\inst{\ref{inst:0165}} \email{marton.gabor@csfk.org}
\and C.~Mas\inst{\ref{inst:0011}} \email{chloe.mas42@gmail.com}
\and D.~Mascarenhas\orcit{0000-0003-1574-4304}\inst{\ref{inst:0206}} \email{david.mascarenhas.external@cnes.fr}
\and A.~Masip\orcit{0000-0003-1419-0020}\inst{\ref{inst:0064},\ref{inst:0029},\ref{inst:0030}} \email{amasip@fqa.ub.edu}
\and S.~Massalkhi\orcit{0000-0002-7387-9787}\inst{\ref{inst:0436}} \email{sarah.massalkhi@ext.esa.int}
\and T.~Mazeh\orcit{0000-0002-3569-3391}\inst{\ref{inst:0310}} \email{mazeh@tauex.tau.ac.il}
\and P.J.~McMillan\orcit{0000-0002-8861-2620}\inst{\ref{inst:0199}} \email{paul.mcmillan@leicester.ac.uk}
\and J.~Meichsner\orcit{0000-0002-9900-7864}\inst{\ref{inst:0009}} \email{jan.meichsner@tu-dresden.de}
\and J.~Merc\orcit{0000-0001-6355-2468}\inst{\ref{inst:0440},\ref{inst:0357}} \email{jaroslav.merc@matfyz.cuni.cz}
\and S.~Messina\orcit{0000-0002-2851-2468}\inst{\ref{inst:0135}} \email{sergio.messina@inaf.it}
\and Sz.~M\'{e}sz\'{a}ros\orcit{0000-0001-8237-5209}\inst{\ref{inst:0165},\ref{inst:0444}} \email{meszi@gothard.hu}
\and N.R.~Millar\inst{\ref{inst:0027}} \email{nrm@ast.cam.ac.uk}
\and A.~Mints\orcit{0000-0002-8440-1455}\inst{\ref{inst:0162}} \email{amints@aip.de}
\and D.~Mohamed\inst{\ref{inst:0447}} \email{djamil.mohamed.external@cnes.fr}
\and A.~Mohandasan\orcit{0000-0001-5182-0330}\inst{\ref{inst:0155}} \email{anjana.mohandasan@univ-fcomte.fr}
\and D.~Molina\orcit{0000-0003-4814-0275}\inst{\ref{inst:0034},\ref{inst:0029},\ref{inst:0030}} \email{dmolina@fqa.ub.edu}
\and R.~Molinaro\orcit{0000-0003-3055-6002}\inst{\ref{inst:0283}} \email{roberto.molinaro@inaf.it}
\and L.~Moln\'{a}r\orcit{0000-0002-8159-1599}\inst{\ref{inst:0165},\ref{inst:0454}} \email{molnar.laszlo@csfk.org}
\and G.~Monari\orcit{0000-0002-6863-0661}\inst{\ref{inst:0140}} \email{giacomo.monari@astro.unistra.fr}
\and M.~Mongui\'{o}\orcit{0000-0002-4519-6700}\inst{\ref{inst:0029},\ref{inst:0457}} \email{m.monguio@icc.ub.edu}
\and A.~Montero\inst{\ref{inst:0106}} \email{Angel.Montero@ext.esa.int}
\and L.~Monti\orcit{0000-0002-2087-0535}\inst{\ref{inst:0107}} \email{lorenzo.monti@inaf.it}
\and S.~Moreira\orcit{0009-0008-5421-9979}\inst{\ref{inst:0143},\ref{inst:0144}} \email{sandro@sim.ul.pt}
\and D.~Morris\orcit{0000-0002-1952-6251}\inst{\ref{inst:0111}} \email{dave.morris@metagrid.co.uk}
\and N.~Mowlavi\orcit{0000-0003-1578-6993}\inst{\ref{inst:0011}} \email{nami.mowlavi@unige.ch}
\and R.~Mudimadugula\inst{\ref{inst:0162}} \email{mranjith@alumni.iitm.ac.in}
\and T.~Muraveva\orcit{0000-0002-0969-1915}\inst{\ref{inst:0107}} \email{tatiana.muraveva@inaf.it}
\and C.~Murphy\inst{\ref{inst:0018}} \email{cillian.peter.murphy@gmail.com}
\and I.~Musella\orcit{0000-0001-5909-6615}\inst{\ref{inst:0283}} \email{ilaria.musella@inaf.it}
\and Z.~Nagy\orcit{0000-0002-3632-1194}\inst{\ref{inst:0165}} \email{nagy.zsofia@csfk.org}
\and N.~Nardetto\orcit{0000-0002-7399-0231}\inst{\ref{inst:0008}} \email{nicolas.nardetto@oca.eu}
\and C.~Navarrete\orcit{0000-0002-4777-9934}\inst{\ref{inst:0008},\ref{inst:0471}} \email{camila.navarrete@oca.eu}
\and B.~O'Brien\orcit{0009-0004-2026-9952}\inst{\ref{inst:0111}} \email{brendan.obrien@roe.ac.uk}
\and A.~Ogden\inst{\ref{inst:0027}} \email{ogdenalex@pm.me}
\and J.~Oliveira\inst{\ref{inst:0238}} \email{joaquim.oliveira@ext.esa.int}
\and C.~Ordenovic\inst{\ref{inst:0008}} \email{christophe.ordenovic@oca.eu}
\and O.~Orenstein\orcit{0009-0008-5052-6226}\inst{\ref{inst:0310},\ref{inst:0477}} \email{odedorenstein@gmail.com}
\and I.~Ortiz de Landaluce\orcit{0000-0003-4899-1184}\inst{\ref{inst:0043}} \email{inaki.ortiz@ext.esa.int}
\and C.~Pagani\orcit{0000-0001-5477-4720}\inst{\ref{inst:0199}} \email{cp232@leicester.ac.uk}
\and I.~Pagano\orcit{0000-0001-9573-4928}\inst{\ref{inst:0135}} \email{isabella.pagano@inaf.it}
\and J.~Palacios Calatayud\inst{\ref{inst:0106}} \email{javier.palacioscalatayud@ext.esa.int}
\and L.~Palaversa\orcit{0000-0003-3710-0331}\inst{\ref{inst:0312}} \email{lp@irb.hr}
\and P.A.~Palicio\orcit{0000-0002-7432-8709}\inst{\ref{inst:0008},\ref{inst:0357},\ref{inst:0358}} \email{pedro.alonso-palicio@oca.eu}
\and L.~Pallas-Quintela\orcit{0000-0001-9296-3100}\inst{\ref{inst:0116},\ref{inst:0117}} \email{lara.pquintela@udc.es}
\and M.~Pawlak\orcit{0000-0002-5632-9433}\inst{\ref{inst:0007}} \email{michal.pawlak@fysik.lu.se}
\and S.~Payne-Wardenaar\inst{\ref{inst:0024}} \email{stefanpaynewardenaar@gmail.com}
\and S.~Pearson\inst{\ref{inst:0016}} \email{samuelpearsonastro@gmail.com}
\and A.~Penttil\"{a}\orcit{0000-0001-7403-1721}\inst{\ref{inst:0146}} \email{antti.i.penttila@helsinki.fi}
\and X.~P\'{e}rez-Couto\orcit{0000-0001-5797-252X}\inst{\ref{inst:0116},\ref{inst:0117}} \email{xabier.perez.couto@udc.gal}
\and S.~Perina\orcit{0000-0001-6189-3883}\inst{\ref{inst:0013}} \email{sibilla.perina@inaf.it}
\and J.~Phillips\inst{\ref{inst:0027}} \email{JP2098@cam.ac.uk}
\and F.-X.~Pineau\orcit{0000-0002-2335-4499}\inst{\ref{inst:0140}} \email{francois-xavier.pineau@astro.unistra.fr}
\and E.~Plachy\orcit{0000-0002-5481-3352}\inst{\ref{inst:0165}} \email{eplachy@gmail.com}
\and G.~Plum\inst{\ref{inst:0498}} \email{guiplum@gmail.com}
\and E.~Poggio\orcit{0000-0003-3793-8505}\inst{\ref{inst:0013}} \email{poggio@oato.inaf.it}
\and A.~Polidoro\inst{\ref{inst:0206}} \email{aurelien.polidoro.external@cnes.fr}
\and D.~Pourbaix$^\dagger$\orcit{0000-0002-3020-1837}\inst{\ref{inst:0158},\ref{inst:0502}}
\and A.~Pr\v{s}a\orcit{0000-0002-1913-0281}\inst{\ref{inst:0503}} \email{aprsa@villanova.edu}
\and L.~Pulone\orcit{0000-0002-5285-998X}\inst{\ref{inst:0074}} \email{luigi.pulone@inaf.it}
\and M.~Rainer\orcit{0000-0002-8786-2572}\inst{\ref{inst:0505}} \email{monica.rainer@inaf.it}
\and C.M.~Raiteri\orcit{0000-0003-1784-2784}\inst{\ref{inst:0013}} \email{claudia.raiteri@inaf.it}
\and P.~Ramos\orcit{0000-0002-5080-7027}\inst{\ref{inst:0507},\ref{inst:0029},\ref{inst:0030}} \email{pau.ramos@nao.ac.jp}
\and M.~Ramos-Lerate\orcit{0009-0005-4677-8031}\inst{\ref{inst:0043}} \email{Mercedes.Ramos@ext.esa.int}
\and M.~Ratajczak\orcit{0000-0002-3218-2684}\inst{\ref{inst:0384}} \email{milena@astrouw.edu.pl}
\and P.~Re Fiorentin\orcit{0000-0002-4995-0475}\inst{\ref{inst:0013}} \email{paola.refiorentin@inaf.it}
\and C.~Reyl\'{e}\orcit{0000-0003-2258-2403}\inst{\ref{inst:0155}} \email{celine@obs-besancon.fr}
\and L.~Rimoldini\orcit{0000-0002-0306-585X}\inst{\ref{inst:0082}} \email{lorenzo.rimoldini@unige.ch}
\and C.~Rios Diaz\inst{\ref{inst:0115}} \email{carlos.rios@ext.esa.int}
\and V.~Ripepi\orcit{0000-0003-1801-426X}\inst{\ref{inst:0283}} \email{vincenzo.ripepi@inaf.it}
\and A.~Riva\orcit{0000-0002-6928-8589}\inst{\ref{inst:0013}} \email{alberto.riva@inaf.it}
\and H.-W.~Rix\orcit{0000-0003-4996-9069}\inst{\ref{inst:0047}} \email{rix@mpia.de}
\and G.~Rixon\orcit{0000-0003-4399-6568}\inst{\ref{inst:0027}} \email{gtr24@cam.ac.uk}
\and N.~Robichon\orcit{0000-0003-4545-7517}\inst{\ref{inst:0001}} \email{noel.robichon@obspm.fr}
\and C.~Robin\inst{\ref{inst:0206}} \email{clement.robin.external@cnes.fr}
\and M.~Romero-G\'{o}mez\orcit{0000-0003-3936-1025}\inst{\ref{inst:0029},\ref{inst:0034},\ref{inst:0030}} \email{mromero@fqa.ub.edu}
\and N.~Rowell\orcit{0000-0003-3809-1895}\inst{\ref{inst:0111}} \email{nr@roe.ac.uk}
\and D.~Ruz Mieres\orcit{0000-0002-9455-157X}\inst{\ref{inst:0027}} \email{d.ruzmieres@ast.cam.ac.uk}
\and K.A.~Rybicki\orcit{0000-0002-9326-9329}\inst{\ref{inst:0384}} \email{rybicki.kris@gmail.com}
\and G.~Sadowski\orcit{0000-0002-3411-1003}\inst{\ref{inst:0158},\ref{inst:0159}} \email{gilles.sadowski@ulb.be}
\and A.~S\'{a}ez N\'{u}\~{n}ez\orcit{0009-0001-6078-0868}\inst{\ref{inst:0030},\ref{inst:0029},\ref{inst:0034}} \email{asaez@icc.ub.edu}
\and A.~Sagrist\`{a} Sell\'{e}s\orcit{0000-0001-6191-2028}\inst{\ref{inst:0024}} \email{tsagrista@ari.uni-heidelberg.de}
\and L.~Sairam\orcit{0000-0001-8102-3033}\inst{\ref{inst:0027}} \email{lalitha.sairam@ast.cam.ac.uk}
\and J.~Saiz Santos\inst{\ref{inst:0115}} \email{Jaime.Saiz@ext.esa.int}
\and V.~Sanchez Gimenez\orcit{0000-0003-1797-3557}\inst{\ref{inst:0030},\ref{inst:0029},\ref{inst:0034}} \email{visangim@gmail.com}
\and N.~Sanna\orcit{0000-0001-9275-9492}\inst{\ref{inst:0036}} \email{nicoletta.sanna@inaf.it}
\and T.~Santana-Ros\orcit{0000-0002-0143-9440}\inst{\ref{inst:0540},\ref{inst:0029}} \email{tsantanaros@icc.ub.edu}
\and M.~Sarasso\orcit{0000-0001-5121-0727}\inst{\ref{inst:0013}} \email{maria.sarasso@inaf.it}
\and M.~Sch\"{o}lch\orcit{0009-0001-3227-2145}\inst{\ref{inst:0029},\ref{inst:0034},\ref{inst:0030}} \email{marie.schoelch@icc.ub.edu}
\and M.~Schultheis\orcit{0000-0002-6590-1657}\inst{\ref{inst:0008}} \email{mathias.schultheis@oca.eu}
\and E.~Sciacca\orcit{0000-0002-5574-2787}\inst{\ref{inst:0135}} \email{eva.sciacca@inaf.it}
\and M.~Semczuk\orcit{0000-0002-8191-8918}\inst{\ref{inst:0029},\ref{inst:0034},\ref{inst:0030}} \email{msemczuk@fqa.ub.edu}
\and E.~Serpell\orcit{0009-0005-2537-1793}\inst{\ref{inst:0551}} \email{edmund.serpell@ext.esa.int}
\and S.~Shahaf\orcit{0000-0001-9298-8068}\inst{\ref{inst:0552}} \email{sahar.shahaf@gmail.com}
\and A.~Siebert\orcit{0000-0001-8059-2840}\inst{\ref{inst:0140},\ref{inst:0554}} \email{arnaud.siebert@astro.unistra.fr}
\and L.~Siltala\orcit{0000-0002-6938-794X}\inst{\ref{inst:0146},\ref{inst:0556}} \email{lauri.siltala@iki.fi}
\and E.~Slezak\inst{\ref{inst:0008}} \email{eric.slezak@oca.eu}
\and R.L.~Smart\orcit{0000-0002-4424-4766}\inst{\ref{inst:0013},\ref{inst:0188}} \email{richard.smart@inaf.it}
\and O.N.~Snaith\orcit{0000-0003-1414-1296}\inst{\ref{inst:0498},\ref{inst:0561},\ref{inst:0562}} \email{owain.snaith@newcastle.ac.uk}
\and E.~Solano\orcit{0000-0003-1885-5130}\inst{\ref{inst:0353}} \email{esm@cab.inta-csic.es}
\and T.~Soler-Terricabras\orcit{0009-0004-1989-9754}\inst{\ref{inst:0029},\ref{inst:0034},\ref{inst:0030}} \email{tsoler@ub.edu}
\and F.~Solitro\inst{\ref{inst:0080}} \email{filomena.solitro@altecspace.it}
\and D.~Souami\orcit{0000-0003-4058-0815}\inst{\ref{inst:0001},\ref{inst:0569}} \email{damya.souami@obspm.fr}
\and F.~Spoto\orcit{0000-0001-7319-5847}\inst{\ref{inst:0570}} \email{federica.spoto@cfa.harvard.edu}
\and L.A.~Squillante\orcit{0009-0007-6460-9279}\inst{\ref{inst:0080}} \email{luigi.squillante@altecspace.it}
\and I.A.~Steele\orcit{0000-0001-8397-5759}\inst{\ref{inst:0419}} \email{i.a.steele@ljmu.ac.uk}
\and H.~Steidelm\"{u}ller\inst{\ref{inst:0009}} \email{hagen.steidelmueller@tu-dresden.de}
\and M.~Stuhlinger\inst{\ref{inst:0106}} \email{Martin.Stuhlinger@ext.esa.int}
\and L.~Szabados\orcit{0000-0002-2046-4131}\inst{\ref{inst:0165}} \email{szabados@konkoly.hu}
\and M.~Szil\'{a}gyi\orcit{0000-0002-3648-433X}\inst{\ref{inst:0165}} \email{szilagyi.mate@csfk.org}
\and F.~Taris\inst{\ref{inst:0094}} \email{francois.taris@obspm.fr}
\and M.B.~Taylor\orcit{0000-0002-4209-1479}\inst{\ref{inst:0578}} \email{m.b.taylor@bristol.ac.uk}
\and R.~Teixeira\orcit{0000-0002-6806-6626}\inst{\ref{inst:0285}} \email{teixeira@astro.iag.usp.br}
\and T.~Tepper-Garcia\orcit{0000-0002-1081-883X}\inst{\ref{inst:0220}} \email{thorsten.teppergarcia@sydney.edu.au}
\and W.~Thuillot\orcit{0000-0002-5203-6932}\inst{\ref{inst:0094}} \email{william.thuillot@imcce.fr}
\and L.~Tolomei\orcit{0000-0002-3541-3230}\inst{\ref{inst:0080}} \email{leonardo.tolomei@altecspace.it}
\and N.~Tonello\orcit{0000-0003-0550-1667}\inst{\ref{inst:0339}} \email{nadia.tonello@bsc.es}
\and F.~Torra\orcit{0000-0002-8429-299X}\inst{\ref{inst:0115},\ref{inst:0029},\ref{inst:0030}} \email{ferran.torra@ext.esa.int}
\and G.~Torralba Elipe\orcit{0000-0001-8738-194X}\inst{\ref{inst:0116},\ref{inst:0588},\ref{inst:0117}} \email{guitoel@gmail.com}
\and M.~Trabucchi\orcit{0000-0002-1429-2388}\inst{\ref{inst:0196},\ref{inst:0017},\ref{inst:0011}} \email{michele.trabucchi@unipd.it}
\and E.~Trentin\orcit{0000-0002-3899-566X}\inst{\ref{inst:0283}} \email{erasmo.trentin@inaf.it}
\and M.~Tsantaki\orcit{0000-0002-0552-2313}\inst{\ref{inst:0036}} \email{mtsantaki.astro@gmail.com}
\and C.~Turon\orcit{0000-0003-1236-5157}\inst{\ref{inst:0001}} \email{catherine.turon@obspm.fr}
\and A.~Ulla\orcit{0000-0001-6424-5005}\inst{\ref{inst:0596},\ref{inst:0597}} \email{ULLA@UVIGO.ES}
\and N.~Unger\orcit{0000-0003-3993-7127}\inst{\ref{inst:0011}} \email{nicounger@proton.me}
\and M.~van Leeuwen\orcit{0000-0001-9698-2392}\inst{\ref{inst:0027}} \email{m.vanleeuwen@ntlworld.com}
\and O.~Vanel\orcit{0000-0002-7898-0454}\inst{\ref{inst:0003},\ref{inst:0001}} \email{olivier.vanel@obspm.fr}
\and A.~Vecchiato\orcit{0000-0003-1399-5556}\inst{\ref{inst:0013}} \email{alberto.vecchiato@inaf.it}
\and M.~Dirk\orcit{0009-0000-5181-7924}\inst{\ref{inst:0603},\ref{inst:0013}} \email{m.vega-aguilera@herts.ac.uk}
\and D.~Vicente\orcit{0000-0002-1584-1182}\inst{\ref{inst:0339}} \email{david.vicente@bsc.es}
\and E.~Villar\orcit{0009-0004-9526-4224}\inst{\ref{inst:0119},\ref{inst:0029},\ref{inst:0030}} \email{elia.villar@ext.esa.int}
\and S.~Voutsinas\inst{\ref{inst:0111}} \email{svoutsinas@lsst.org}
\and M.~Weiler\inst{\ref{inst:0030},\ref{inst:0029},\ref{inst:0034}} \email{mweiler@fqa.ub.edu}
\and M.~Wicker\orcit{0009-0006-7642-0943}\inst{\ref{inst:0384}} \email{mwicker@astrouw.edu.pl}
\and \L{}.~Wyrzykowski\orcit{0000-0002-9658-6151}\inst{\ref{inst:0384},\ref{inst:0615}} \email{lw@astrouw.edu.pl}
\and A.~Yoldas\inst{\ref{inst:0027}} \email{yoldas@hotmail.com}
\and J.~Zorec\orcit{0000-0003-1257-6915}\inst{\ref{inst:0617}} \email{zorec@iap.fr}
\and S.~Zucker\orcit{0000-0003-3173-3138}\inst{\ref{inst:0618},\ref{inst:0310}} \email{shayz@tauex.tau.ac.il}
\and A.~\v{Z}upi\'{c}\orcit{0009-0002-0811-2931}\inst{\ref{inst:0116},\ref{inst:0117}} \email{andrija.zupic@udc.es}
}
\institute{
LIRA, Observatoire de Paris, Universit\'{e} PSL, Sorbonne Universit\'{e}, Universit\'{e} Paris Cit\'{e}, CY Cergy Paris Universit\'{e}, CNRS, 5 Place Jules Janssen, 92190 Meudon, France\label{inst:0001}
\and French-Chilean Laboratory for Astronomy, IRL 3386, CNRS and U. de Chile, Casilla 36-D, Santiago, Chile\label{inst:0002}
\and UNIDIA, Observatoire de Paris, Universit\'{e} PSL, CNRS, 5 Place Jules Janssen, 92190 Meudon, France\label{inst:0003}
\and Lund Observatory, Division of Astrophysics, Department of Physics, Lund University, Box 118, 22100 Lund, Sweden\label{inst:0007}
\and Universit\'{e} C\^{o}te d'Azur, Observatoire de la C\^{o}te d'Azur, CNRS, Laboratoire Lagrange, Bd de l'Observatoire, CS 34229, 06304 Nice Cedex 4, France\label{inst:0008}
\and Lohrmann Observatory, Technische Universit\"{a}t Dresden, Mommsenstra{\ss}e 13, 01062 Dresden, Germany\label{inst:0009}
\and Univ. Grenoble Alpes, CNRS, IPAG, 38000 Grenoble, France\label{inst:0010}
\and Department of Astronomy, University of Geneva, Chemin Pegasi 51, 1290 Versoix, Switzerland\label{inst:0011}
\and INAF - Osservatorio Astrofisico di Torino, via Osservatorio 20, 10025 Pino Torinese (TO), Italy\label{inst:0013}
\and Leiden Observatory, Leiden University, Einsteinweg 55, 2333 CC Leiden, The Netherlands\label{inst:0016}
\and INAF - Osservatorio astronomico di Padova, Vicolo Osservatorio 5, 35122 Padova, Italy\label{inst:0017}
\and European Space Agency (ESA), European Space Astronomy Centre (ESAC), Camino bajo del Castillo, s/n, 28692 Villanueva de la Ca\~{n}ada, 28692 Madrid, Spain\label{inst:0018}
\and European Space Agency (ESA), European Space Research and Technology Centre (ESTEC), Keplerlaan 1, 2201AZ Noordwijk, The Netherlands\label{inst:0019}
\and Department of Theoretical Physics and Astrophysics, Faculty of Science, Masaryk University, Kotl\'{a}\v{r}sk\'{a} 2, 611 37 Brno, Czechia\label{inst:0020}
\and CNES Centre Spatial de Toulouse, 18 avenue Edouard Belin, 31401 Toulouse Cedex 9, France\label{inst:0023}
\and Astronomisches Rechen-Institut, Zentrum f\"{u}r Astronomie der Universit\"{a}t Heidelberg, M\"{o}nchhofstr. 12-14, 69120 Heidelberg, Germany\label{inst:0024}
\and Laboratoire d'astrophysique de Bordeaux, Univ. Bordeaux, CNRS, B18N, all{\'e}e Geoffroy Saint-Hilaire, 33615 Pessac, France\label{inst:0026}
\and Institute of Astronomy, University of Cambridge, Madingley Road, Cambridge CB3 0HA, United Kingdom\label{inst:0027}
\and Institut de Ci\`{e}ncies del Cosmos (ICCUB), Universitat  de  Barcelona  (UB), Mart\'{i} i  Franqu\`{e}s  1, 08028 Barcelona, Spain\label{inst:0029}
\and Institut d'Estudis Espacials de Catalunya (IEEC), c. Esteve Terradas 1, 08860 Castelldefels (Barcelona), Spain\label{inst:0030}
\and Institut d'Estudis Catalans (IEC), c. del Carme 47, 08001 Barcelona, Spain\label{inst:0031}
\and Departament de F\'{i}sica Qu\`{a}ntica i Astrof\'{i}sica (FQA), Universitat de Barcelona (UB), c. Mart\'{i} i Franqu\`{e}s 1, 08028 Barcelona, Spain\label{inst:0034}
\and INAF - Osservatorio Astrofisico di Arcetri, Largo Enrico Fermi 5, 50125 Firenze, Italy\label{inst:0036}
\and Nicolaus Copernicus Astronomical Center, Polish Academy of Sciences, ul. Bartycka 18, 00-716 Warsaw, Poland\label{inst:0039}
\and Telespazio UK S.L. for European Space Agency (ESA), European Space Astronomy Centre (ESAC), Camino bajo del Castillo, s/n, 28692 Villanueva de la Ca\~{n}ada, 28692 Madrid, Spain\label{inst:0043}
\and Institute of Astronomy, KU Leuven, Celestijnenlaan 200D, 3001 Leuven, Belgium\label{inst:0045}
\and Department of Astrophysics/IMAPP, Radboud University, P.O.Box 9010, 6500 GL Nijmegen, The Netherlands\label{inst:0046}
\and Max Planck Institute for Astronomy, K\"{o}nigstuhl 17, 69117 Heidelberg, Germany\label{inst:0047}
\and Mullard Space Science Laboratory, University College London, Holmbury St Mary, Dorking, Surrey RH5 6NT, United Kingdom\label{inst:0050}
\and European Space Agency (ESA, retired), European Space Research and Technology Centre (ESTEC), Keplerlaan 1, 2201AZ Noordwijk, The Netherlands\label{inst:0053}
\and Shanghai Astronomical Observatory, Chinese Academy of Sciences, 80 Nandan Road, Shanghai 200030, People's Republic of China\label{inst:0056}
\and Deutsches Zentrum f\"{u}r Astrophysik, Postplatz 1, 02826 G\"{o}rlitz, Germany\label{inst:0061}
\and Royal Observatory of Belgium, Ringlaan 3, 1180 Brussels, Belgium\label{inst:0063}
\and DAPCOM Data Services, Vilabella, 5-7, 08500 Vic, Barcelona, Spain\label{inst:0064}
\and INAF - Osservatorio Astronomico di Roma, Via Frascati 33, 00078 Monte Porzio Catone (Roma), Italy\label{inst:0074}
\and Observational Astrophysics, Division of Astronomy and Space Physics, Department of Physics and Astronomy, Uppsala University, Box 524, 751 20 Uppsala, Sweden\label{inst:0076}
\and ALTEC S.p.a, Corso Marche, 79,10146 Torino, Italy\label{inst:0080}
\and Sednai S\`{a}rl, Geneva, Switzerland\label{inst:0081}
\and Department of Astronomy, University of Geneva, Chemin d'Ecogia 16, 1290 Versoix, Switzerland\label{inst:0082}
\and Gaia DPAC Project Office, ESAC, Camino bajo del Castillo, s/n, Urbanizaci\'{o}n Villafranca del Castillo, Villanueva de la Ca\~{n}ada, 28692 Madrid, Spain\label{inst:0087}
\and LTE, Observatoire de Paris, Universit\'{e} PSL, Sorbonne Universit\'{e}, Universit\'{e} de Lille, LNE, CNRS, 61 avenue de l'Observatoire, Paris, 75014, France\label{inst:0094}
\and Serco Gesti\'{o}n de Negocios for European Space Agency (ESA), European Space Astronomy Centre (ESAC), Camino bajo del Castillo, s/n, 28692 Villanueva de la Ca\~{n}ada, 28692 Madrid, Spain\label{inst:0106}
\and INAF - Osservatorio di Astrofisica e Scienza dello Spazio di Bologna, via Piero Gobetti 93/3, 40129 Bologna, Italy\label{inst:0107}
\and CRAAG - Centre de Recherche en Astronomie, Astrophysique et G\'{e}ophysique, Route de l'Observatoire Bp 63 Bouzareah 16340 Algiers, Algeria\label{inst:0108}
\and Institut d'Astrophysique et de G\'{e}ophysique, Universit\'{e} de Li\`{e}ge, 19c, All\'{e}e du 6 Ao\^{u}t, B-4000 Li\`{e}ge, Belgium\label{inst:0109}
\and Research Center in Applied Mathematics, CRMA. Sidi Abdellah Scientific and Technological Hub, Algeria\label{inst:0110}
\and Institute for Astronomy, University of Edinburgh, Royal Observatory, Blackford Hill, Edinburgh EH9 3HJ, United Kingdom\label{inst:0111}
\and Starion for European Space Agency (ESA), European Space Astronomy Centre (ESAC), Camino bajo del Castillo, s/n, 28692 Villanueva de la Ca\~{n}ada, 28692 Madrid, Spain\label{inst:0115}
\and Universidade da Coru\~{n}a (UDC), Department of Computer Science and Information Technologies, Campus de Elvi\~{n}a s/n, 15071, A Coru\~{n}a, Galicia, Spain\label{inst:0116}
\and CIGUS CITIC, Centre for Information and Communications Technologies Research, Universidade da Coru\~{n}a, Campus de Elvi\~{n}a s/n, 15071 A Coru\~{n}a, Galicia, Spain\label{inst:0117}
\and ATG Europe for European Space Agency (ESA), European Space Astronomy Centre (ESAC), Camino bajo del Castillo, s/n, 28692 Villanueva de la Ca\~{n}ada, 28692 Madrid, Spain\label{inst:0119}
\and Department of Physics, Section of Astrophysics, Astronomy and Mechanics, National and Kapodistrian University of Athens, University Campus Zografos, GR 15784, Athens, Greece\label{inst:0125}
\and Donald Bren School of Information and Computer Sciences, University of California, Irvine, CA 92697, USA\label{inst:0133}
\and Instituto de Astrof\'{i}sica e Ci\^{e}ncias do Espa\c{c}o, Faculdade de Ci\^{e}ncias, Universidade de Lisboa, Campo Grande, 1749-016 Lisboa, Portugal\label{inst:0134}
\and INAF - Osservatorio Astrofisico di Catania, via S. Sofia 78, 95123 Catania, Italy\label{inst:0135}
\and Dipartimento di Fisica e Astronomia "Ettore Majorana", Universit\`{a} di Catania, Via S. Sofia 64, 95123 Catania, Italy\label{inst:0136}
\and Aurora Technology for European Space Agency (ESA), European Space Astronomy Centre (ESAC), Camino bajo del Castillo, s/n, 28692 Villanueva de la Ca\~{n}ada, 28692 Madrid, Spain\label{inst:0139}
\and Universit\'{e} de Strasbourg, CNRS, Observatoire astronomique de Strasbourg, UMR 7550,  11 rue de l'Universit\'{e}, 67000 Strasbourg, France\label{inst:0140}
\and Space Science Data Center - ASI, Via del Politecnico SNC, 00133 Roma, Italy\label{inst:0142}
\and Universidade de Lisboa - Faculdade de Ci\^{e}ncias, Campo Grande, 1749-016 Lisboa, Portugal\label{inst:0143}
\and LIP, Laboratory for Instrumentation and Experimental Particle Physics, Av. Prof. Gama Pinto 2, Lisbon 1649-003, Portugal\label{inst:0144}
\and Department of Physics, University of Helsinki, P.O. Box 64, 00014 Helsinki, Finland\label{inst:0146}
\and Finnish Geospatial Research Institute FGI, Vuorimiehentie 5, 02150 Espoo, Finland\label{inst:0147}
\and Universit\'{e} Marie et Louis Pasteur, CNRS, Observatoire des Sciences de l’Univers THETA Franche-Comt\'{e} Bourgogne, Institut UTINAM, Observatoire de Besan\c{c}on, BP~1615, 25010 Besan\c{c}on Cedex, France\label{inst:0155}
\and HE Space Operations BV for European Space Agency (ESA), European Space Research and Technology Centre (ESTEC), Keplerlaan 1, 2201AZ Noordwijk, The Netherlands\label{inst:0156}
\and Dpto. de Inteligencia Artificial, UNED, c/ Juan del Rosal 16, 28040 Madrid, Spain\label{inst:0157}
\and Institut d'Astronomie et d'Astrophysique, Universit\'{e} Libre de Bruxelles CP 226, Avenue Franklin Roosevelt 50, 1050 Brussels, Belgium\label{inst:0158}
\and Brussels Laboratory of the Universe (BLU-ULB), Universit\'{e} libre de Bruxelles, Brussels, Belgium\label{inst:0159}
\and Aurora Technology for European Space Agency (ESA), European Space Astronomy Centre (ESAC), Camino bajo del Castillo, s/n, 28692 Villanueva de la Ca\~{n}ada, 28692 Madrid, Spain\label{inst:0161}
\and Leibniz Institute for Astrophysics Potsdam (AIP), An der Sternwarte 16, 14482 Potsdam, Germany\label{inst:0162}
\and Institute of Astronomy and Physics, Inner Mongolia University, Hohhot 010021, People's Republic of China\label{inst:0163}
\and Konkoly Observatory, HUN-REN Research Centre for Astronomy and Earth Sciences, MTA Centre of Excellence, H-1121, Konkoly Thege Mikl\'os \'ut 15-17, Budapest, Hungary\label{inst:0165}
\and University of Vienna, Department of Astrophysics, T\"{u}rkenschanzstra{\ss}e 17, A1180 Vienna, Austria\label{inst:0166}
\and Universidad Complutense de Madrid, Av. Complutense, s/n, Moncloa - Aravaca, 28040 Madrid, Spain\label{inst:0167}
\and Main Astronomical Observatory, National  Academy of Sciences of Ukraine, 27 Akademika Zabolotnoho St, 03143 Kyiv, Ukraine\label{inst:0170}
\and Institute of Astronomy, V.N.Karazin Kharkiv National University, Svobody sq. 4, 61022, Kharkiv, Ukraine\label{inst:0171}
\and CENTRA - Centro de Astrof\'{i}sica e Gravita\c{c}\~{a}o, IST, Universidade de Lisboa, 1049-001 Lisboa, Portugal\label{inst:0175}
\and Institut f\"ur Astrophysik und Geophysik, Georg-August-Universit\"at G\"ottingen, Friedrich-Hund-Platz 1, 37077 G\"ottingen, Germany\label{inst:0183}
\and Centre for Astrophysics Research, University of Hertfordshire, College Lane, AL10 9AB, Hatfield, United Kingdom\label{inst:0188}
\and Department of Physics and Astronomy G. Galilei, University of Padova, Vicolo dell'Osservatorio 3, 35122, Padova, Italy\label{inst:0196}
\and School of Physics and Astronomy, University of Leicester, University Road, Leicester LE1 7RH, United Kingdom\label{inst:0199}
\and Astrophysics Group, Cavendish Laboratory, University of Cambridge, JJ Thomson Avenue, Cambridge CB3 0HE, United Kingdom\label{inst:0203}
\and Department of Physics, Bar-Ilan University, Ramat Gan 5290002, Israel\label{inst:0204}
\and Thales Services for CNES Centre Spatial de Toulouse, 18 avenue Edouard Belin, 31401 Toulouse Cedex 9, France\label{inst:0206}
\and Telespazio for CNES Centre Spatial de Toulouse, 18 avenue Edouard Belin, 31401 Toulouse Cedex 9, France\label{inst:0207}
\and University of Turin, Department of Physics, Via Pietro Giuria 1, 10125 Torino, Italy\label{inst:0211}
\and University of Maryland, College Park, MD, USA\label{inst:0217}
\and EURIX S.r.l., Corso Vittorio Emanuele II 61, 10128, Torino, Italy\label{inst:0218}
\and Institute of Physics, Ecole Polytechnique F\'ed\'erale de Lausanne (EPFL), Observatoire de Sauverny, 1290 Versoix, Switzerland\label{inst:0219}
\and Sydney Institute for Astronomy, School of Physics, University of Sydney, NSW 2006, Australia\label{inst:0220}
\and bombrunbecker GmbH, Bergstr. 6, 69120 Heidelberg, Germany\label{inst:0226}
\and SSC Space for European Space Agency (ESA), European Space Astronomy Centre (ESAC), Camino bajo del Castillo, s/n, 28692 Villanueva de la Ca\~{n}ada, 28692 Madrid, Spain\label{inst:0238}
\and University of Turin, Department of Computer Sciences, Corso Svizzera 185, 10149 Torino, Italy\label{inst:0241}
\and Dpto. de Matem\'{a}tica Aplicada y Ciencias de la Computaci\'{o}n, Univ. de Cantabria, ETS Ingenieros de Caminos, Canales y Puertos, Avda. de los Castros s/n, 39005 Santander, Spain\label{inst:0245}
\and Monash University, 10 College Walk, Monash University, Clayton, VIC 3800, Australia\label{inst:0248}
\and Center for Computational Astrophysics, Flatiron Institute, 162 Fifth Ave, New York, NY 10010, USA\label{inst:0249}
\and IRA, Medicina Radio Astronomical Station, INAF, Via Fiorentina 3513, 40059, Medicina (BO), Italy\label{inst:0254}
\and Universidad Andres Bello, Facultad de Ciencias Exactas, Departamento de Ciencias F\'{\i}sicas - Instituto de Astrof\'{\i}sica, Fernandez Concha 700, Las Condes, Santiago, Chile\label{inst:0258}
\and Centre d’Etudes et de Recherche de Grasse (CERGA), ACRI-ST, Avenue Nicolas Copernic, Grasse, 06130, Provence-Alpes-C\^{o}te-d’Azur, France\label{inst:0271}
\and University of Turin, Mathematical Department "G.Peano", Via Carlo Alberto 10, 10123 Torino, Italy\label{inst:0273}
\and HE Space Operations BV for European Space Agency (ESA), European Space Astronomy Centre (ESAC), Camino bajo del Castillo, s/n, 28692 Villanueva de la Ca\~{n}ada, 28692 Madrid, Spain\label{inst:0274}
\and Department of Physics and Astronomy, Johns Hopkins University, Baltimore, MD 21218, USA\label{inst:0275}
\and University of Antwerp, Onderzoeksgroep Toegepaste Wiskunde, Middelheimlaan 1, 2020 Antwerp, Belgium\label{inst:0279}
\and INAF - Osservatorio Astronomico di Capodimonte, Via Moiariello 16, 80131, Napoli, Italy\label{inst:0283}
\and Istituto Nazionale di Fisica Nucleare (INFN) -- Sezione di Napoli, Complesso Universitario di Monte Sant'Angelo, Edificio G, Via Cinthia, 80126 Napoli, Italy\label{inst:0284}
\and Instituto de Astronomia, Geof\`{i}sica e Ci\^{e}ncias Atmosf\'{e}ricas, Universidade de S\~{a}o Paulo, Rua do Mat\~{a}o, 1226, Cidade Universitaria, 05508-900 S\~{a}o Paulo, SP, Brazil\label{inst:0285}
\and State Secretariat for Education, Research and Innovation (SERI), Switzerland\label{inst:0296}
\and Department of Astronomy, California Institute of Technology, 1200 E. California Blvd., Pasadena, CA 91125, USA\label{inst:0302}
\and School of Physics and Astronomy, Tel Aviv University, Tel Aviv 6997801, Israel\label{inst:0310}
\and Dipartimento di Fisica "Ettore Pancini'', Universit\`{a} di Napoli Federico II, Via Cintia 80126, Naples, Italy\label{inst:0311}
\and Ru{\dj}er Bo\v{s}kovi\'{c} Institute, Bijeni\v{c}ka cesta 54, 10000 Zagreb, Croatia\label{inst:0312}
\and Finnish Centre for Astronomy with ESO, University of Turku, FI-20014 Turku, Finland\label{inst:0314}
\and Universit\'{e} C\^{o}te d'Azur, Observatoire de la C\^{o}te d'Azur, CNRS, Laboratoire G\'{e}oazur, Bd de l'Observatoire, CS 34229, 06304 Nice Cedex 4, France\label{inst:0318}
\and IMCCE, Observatoire de Paris, Universit\'{e} PSL, CNRS, Sorbonne Universit{\'e}, Univ. Lille, 77 av. Denfert-Rochereau, 75014 Paris, France\label{inst:0319}
\and Forest, Nature and Landscape Unit, KU Leuven, Celestijnenlaan 200E, 3001 Leuven-Heverlee, Belgium\label{inst:0328}
\and Istituto di Astrofisica e Planetologia Spaziali, Istituto Nazionale di Astrofisica, via del Fosso del Cavaliere, 100, Rome, Italy\label{inst:0329}
\and Institute of Astrophysics, FORTH, Crete, Greece\label{inst:0338}
\and Barcelona Supercomputing Center (BSC), Pla\c{c}a Eusebi G\"{u}ell 1-3, 08034-Barcelona, Spain\label{inst:0339}
\and Center for Astrophysics and Cosmology, University of Nova Gorica, Vipavska 13, 5000 Nova Gorica, Slovenia\label{inst:0341}
\and Escola de Enxe\~{n}ar\'{i}a de Telecomunicaci\'{o}n, Universidade de Vigo, Campus Lagoas-Marcosende, 36310 Vigo, Galicia, Spain\label{inst:0344}
\and Asteroid Engineering Laboratory, Lule\aa{} University of Technology, Box 848, 981 28 Kiruna, Sweden\label{inst:0347}
\and Departamento de Astrof\'{i}sica, Centro de Astrobiolog\'{i}a (CSIC-INTA), ESA-ESAC. Camino Bajo del Castillo s/n. 28692 Villanueva de la Ca\~{n}ada, Madrid, Spain\label{inst:0353}
\and Kapteyn Astronomical Institute, University of Groningen, Landleven 12, 9747 AD Groningen, The Netherlands\label{inst:0356}
\and IAC - Instituto de Astrofisica de Canarias, Via L\'{a}ctea s/n, 38200 La Laguna S.C., Tenerife, Spain\label{inst:0357}
\and Department of Astrophysics, University of La Laguna, Via L\'{a}ctea s/n, 38200 La Laguna S.C., Tenerife, Spain\label{inst:0358}
\and Millennium Institute of Astrophysics, Nuncio Monse\~{n}or Sotero Sanz 100, Of. 104, Providencia, Santiago, Chile\label{inst:0364}
\and Las Cumbres Observatory, 6740 Cortona Drive Suite 102, Goleta, CA 93117, USA\label{inst:0383}
\and Astronomical Observatory, University of Warsaw, Al. Ujazdowskie 4, 00-478 Warszawa, Poland\label{inst:0384}
\and SYRTE, Observatoire de Paris, Universit\'{e} PSL, CNRS, Sorbonne Universit\'{e}, LNE, 61 avenue de l'Observatoire 75014 Paris, France\label{inst:0386}
\and Kavli IPMU (WPI), UTIAS, The University of Tokyo, Kashiwa, Chiba 277-8583, Japan\label{inst:0389}
\and Universit\'{e} Rennes, CNRS, IPR (Institut de Physique de Rennes) - UMR 6251, 35000 Rennes, France\label{inst:0393}
\and University of Chinese Academy of Sciences, No.19(A) Yuquan Road, Shijingshan District, Beijing 100049, People's Republic of China\label{inst:0402}
\and Department of Experimental Physics, Institute of Physics, University of Szeged, D\'{o}m t\'{e}r 9, 6720 Szeged, Hungary\label{inst:0410}
\and Astrophysics Research Institute, Liverpool John Moores University, 146 Brownlow Hill, Liverpool L3 5RF, United Kingdom\label{inst:0419}
\and Institut f\"{u}r Theoretische Astrophysik, Zentrum f\"{u}r Astronomie der Universit\"{a}t Heidelberg, M\"{o}nchhofstr. 12-14, 69120 Heidelberg, Germany\label{inst:0423}
\and Institut de Recherche en Astrophysique et Plan\'{e}tologie (IRAP), CNRS, CNES, Universit\'{e} de Toulouse, France\label{inst:0426}
\and Quasar Science Resources, S.L. for European Space Agency (ESA), European Space Astronomy Centre (ESAC), Camino bajo del Castillo, s/n, 28692 Villanueva de la Ca\~{n}ada, 28692 Madrid, Spain\label{inst:0436}
\and Astronomical Institute, Faculty of Mathematics and Physics, Charles University, V Hole\v{s}ovi\v{c}k{\'a}ch 2, 180 00 Prague, Czech Republic\label{inst:0440}
\and ELTE E\"{o}tv\"{o}s Lor\'and University, Gothard Astrophysical Observatory, 9700, Szombathely, Szent Imre H. st. 112, Hungary\label{inst:0444}
\and SII for CNES Centre Spatial de Toulouse, 18 avenue Edouard Belin, 31401 Toulouse Cedex 9, France\label{inst:0447}
\and Institute of Physics and Astronomy, ELTE E\"{o}tv\"{o}s Lor\'and University, H-1117, P\'azm\'any P\'eter s\'et\'any 1A, Budapest, Hungary\label{inst:0454}
\and Dribia Data Research S.L., Pg. de Gr\`acia, 55, 3r 4a, 08007 Barcelona\label{inst:0457}
\and Departamento de F\'{i}sica, Universidad T\'{e}cnica Federico Santa Mar\'{i}a, Vicu\~{n}a Mackenna 3939, San Joaqu\'{i}n, Santiago de Chile, Chile\label{inst:0471}
\and Department of Computer Science and Applied Mathematics, Weizmann Institute of Science, Rehovot 7610001, Israel\label{inst:0477}
\and GEPI, Observatoire de Paris, Universit\'{e} PSL, CNRS, 5 Place Jules Janssen, 92190 Meudon, France\label{inst:0498}
\and F.R.S.-FNRS, Rue d'Egmont 5, 1000 Brussels, Belgium\label{inst:0502}
\and Villanova University, Department of Astrophysics and Planetary Science, 800 E Lancaster Avenue, Villanova PA 19085, USA\label{inst:0503}
\and INAF - Osservatorio Astronomico di Brera, via E. Bianchi, 46, 23807 Merate (LC), Italy\label{inst:0505}
\and National Astronomical Observatory of Japan, 2-21-1 Osawa, Mitaka, Tokyo 181-8588, Japan\label{inst:0507}
\and Departamento de F\'{\i}sica, Ingenier\'{\i}a de Sistemas y Teor\'{\i}a de la Se\~{n}al, Universidad de Alicante, Carr. San Vicente del Raspeig, s/n, 03690 San Vicente del Raspeig, Alicante, Spain\label{inst:0540}
\and Telespazio Germany for European Space Agency (ESA), European Space Operations Centre (ESOC), Robert-Bosch Strasse 5, 64293 Darmstadt, Germany\label{inst:0551}
\and Department of Particle Physics and Astrophysics, Weizmann Institute of Science, Rehovot 7610001, Israel\label{inst:0552}
\and Centre de Donn\'{e}es Astronomique de Strasbourg, Strasbourg, France\label{inst:0554}
\and Department of Systems Innovation, University of Tokyo, Tokyo, 113-8656, Japan\label{inst:0556}
\and Research Software Engineering, Newcastle University, Newcastle upon Tyne,  NE4 5TG, England, United Kingdom\label{inst:0561}
\and Astrophysics Group, Department of Physics and Astronomy, University of Exeter, Exeter EX4 4QL, United Kingdom\label{inst:0562}
\and naXys, Department of Mathematics, University of Namur, Rue de Bruxelles 61, 5000 Namur, Belgium\label{inst:0569}
\and Harvard-Smithsonian Center for Astrophysics, 60 Garden St., MS 15, Cambridge, MA 02138, USA\label{inst:0570}
\and H H Wills Physics Laboratory, University of Bristol, Tyndall Avenue, Bristol BS8 1TL, United Kingdom\label{inst:0578}
\and Escuela Superior de Ingenier\'{i}a y Tecnolog\'{i}a - Universidad Internacional de la Rioja, Spain\label{inst:0588}
\and Applied Physics Department, Universidade de Vigo, 36310 Vigo, Spain\label{inst:0596}
\and Centro de Investigaci\~{o}n Mari\~{n}a, Universidade de Vigo, CIM/GEOMA, 36310 Vigo, Galicia, Spain\label{inst:0597}
\and University of Hertfordshire, Hertfordshire, United Kingdom\label{inst:0603}
\and Astrophysics Division, National Centre for Nuclear Research, Pasteura 7, 02-093, Warsaw, Poland\label{inst:0615}
\and Sorbonne Universit\'{e}, CNRS, UMR7095, Institut d'Astrophysique de Paris, 98bis bd. Arago, 75014 Paris, France\label{inst:0617}
\and Department of Earth and Planetary Sciences, Tel Aviv University, Tel Aviv 6997801, Israel\label{inst:0618}
}
\vfill

   \date{Received 30 August 2026 / Accepted 25 November 2026}
 
  \abstract
   {\textit{Gaia} DR4 epoch astrometry of the nearest stars offers the opportunity to determine extremely accurate astrometric parameters and study their dynamics (space and orbital motion, presence of exoplanets, etc.) in exquisite detail.}
   {We present a study of the astrometric properties of the stellar population within 10\,pc of the Sun. Our goal is to highlight the potential of \textit{Gaia} DR4 for studying single stars and multiple stellar systems as well as for the detection and characterisation of exoplanets.} 
   {We determined the astrometric parameters while accounting for second-order effects and incorporating the \textsc{Hipparcos} position when available.
 We fitted three displacement models to individual stars: linear uniform motion, constant acceleration, and jerk (variable acceleration).
 We also applied Keplerian orbital models to spatially resolved binary and triple systems.}
   {The determined astrometric parameters of the nearest stars exhibit an outstanding accuracy, including for faint stars (brown dwarfs) and multiple stars.
   As an illustration, the tangential velocity of Proxima Centauri was determined to within $\pm 33$\,cm\,s$^{-1}$.
   We determined model-independent mass ratios of resolved binary systems down to sub-percent accuracy.
   Photocentric orbital motion compatible with the presence of an exoplanet was detected in 18 single stars of the sample, including Proxima, $\epsilon$~Eri, TZ Ari, GJ~832, IL~Aqr, and GJ~3512.
   Indications of long-period orbital perturbations were found for four additional single stars.}
   {The very high accuracy and broad time coverage of the \textit{Gaia} DR4 epoch astrometry combined with the proximity of the studied stars resulted in very tight constraints on their space motion. We detected the presence of orbital perturbations in several cases, and we show that the interpretation of the data sometimes depends on the inclusion of usually subtle effects, such as light travel time.}

   \keywords{stars: kinematics and dynamics -- stars: binaries -- astrometry -- celestial mechanics -- parallaxes -- proper motions}

   \maketitle
\nolinenumbers

\begingroup
\renewcommand\thefootnote{}%
\footnotetext{$^\star$ Corresponding author: \texttt{pierre.kervella@obspm.fr}.}%
\endgroup

\section{Introduction}

The space within a radius of 10 parsecs (32.6 light-years) from the Sun represents our immediate stellar neighbourhood.
According to the census of nearby stars by \citetads{2021A&A...650A.201R}, this volume contains 373 stellar components,\footnote{\url{https://gruze.org/10pc/resources/}}
including well-known systems such as Proxima Centauri, $\alpha$ Centauri, Barnard's star, Lalande 21185, and Sirius.
The stellar population is dominated by low-mass M dwarfs and a smaller number of white
dwarfs and brown dwarfs. Owing to their proximity, these objects constitute fundamental benchmarks for
stellar astrophysics, stellar multiplicity, and exoplanet detection.
They are particularly suitable for extremely high-accuracy astrometric measurements.
Taking advantage of the \textit{Gaia} Data Release 4 (\textit{Gaia} DR4; \citeads{DR4-DPACP-297}), we have developed a dedicated processing pipeline that we applied to 359 sources, of which 352 have a parallax larger than 100\,mas, and seven have a distance that was eventually found to be larger than 10\,pc.
In addition, seven stars are too bright to be observed reliably by \textit{Gaia} (\citeads{DR4-DPACP-268}), and the other objects missing from our catalogue are too faint at \textit{Gaia}'s observing wavelength.
The sample that we processed comprises approximately 60 known binary systems and four known triple systems.
We used the \textit{Gaia} DR4 epoch astrometry to derive stellar acceleration and jerk (time derivative of acceleration) in order to model the orbital motion of a selection of binary and triple systems and to perform photocentric orbital fitting to identify exoplanetary companions.
This article illustrates one of the new opportunities for scientific exploitation offered by \textit{Gaia}'s epoch astrometry data. Through the examples that we present, our objective is to showcase the reliability of epoch astrometry applied to various types of objects.
We present an astrometric model that accounts for second-order effects that are significant for the nearest stars, such as perspective acceleration, light travel time (LTT), radial velocity convective shift (CS), and gravitational shift (GS).

The paper is organised as follows. Section~\ref{sect:sample_data} presents the sample of nearby stars and the data sources. Section~\ref{sect:individual} provides illustrative examples of individual sources. In Section~\ref{sect:resolved} we discuss resolved stellar systems, while in Sect.~\ref{sect:exoplanets} we examine photocentric orbital motion and the evidence of exoplanets. Finally, Sect.~\ref{sect:conclusion} provides a summary of the main conclusions of this performance study of the stars within 10\,pc from the Sun.

\section{Nearest stars sample and ancillary data\label{sect:sample_data}}

Following the sample defined by \citetads{2021A&A...650A.201R, 2022csss.confE.218R} (also discussed in \citeads{2021A&A...649A...6G}, \citeads{2023A&A...670A..19G}, \citeads{2024ApJS..271...55K}, and \citeads{2024ARA&A..62..593H}),
we address here the stars within 10\,pc from the Sun.
Five very bright stars within 10\,pc are listed in the bright-source epoch astrometry table reported in \citetads{DR4-DPACP-268}:
$\alpha$\,CMa A (\object{Sirius} A), $\alpha$\,CMi A (\object{Procyon} A), $\alpha$\,Aql (\object{Altair}), $\alpha$\,PsA (\object{Fomalhaut} A), and $\alpha$\,Lyr (\object{Vega}).
We do not discuss these five sources in the present work, as the analysis of their epoch astrometry requires a specialised methodology, whereas we adopted here a uniform processing approach for the 10\,pc sample.
The two solar-type stars $\alpha$\,Cen  A and B are absent from the DR4 global astrometric solution due to their combination of extreme apparent brightness and binarity.

\subsection{Astrometry}

We collected the \textit{Gaia} DR4 epoch astrometry of the sources in the 10\,pc sample, focusing our analysis on the individual CCD transits \citepads{DR4-DPACP-208}. The quantities that we employed in order to constrain the astrometric models are the following:
\begin{itemize}
\item the reference position $(\alpha_\mathrm{ref}, \delta_\mathrm{ref})$ at the reference epoch of \textit{Gaia} DR4, i.e. J2017.5 \textit{Temps-Coordonnée Barycentrique} (TCB);
\item the transit time $t_i$, corrected for the barycentric time offset through 
$t_i = \mathrm{\texttt{obs\_time\_tcb}}_i + \mathrm{\texttt{obs\_time\_bary\_corr}}$;
\item the along-scan centroid position offset $w(t_i)$ and its uncertainty;
\item the parallax factor $f_w(t_i)$;
\item the scan position angle $\theta(t_i)$;
\item the colour factor in the along-scan direction $C_w = \mathrm{d}w/\mathrm{d}\nu_\mathrm{eff}$; and
\item the effective wavenumber used for the astrometry $\nu_\mathrm{eff}$.
\end{itemize}
The along-scan colour factor $C_w$ is needed to estimate the pseudocolour in the six-parameter solutions. It is derived from the calibration of the empirical line spread function and point spread function (ELSF and PSF; \citeads{DR4-DPACP-208}) and is provided in the \textit{Gaia} DR4 for each measurement epoch.
We rejected the CCD transits that are flagged as blended, and those whose individual uncertainty exceeds the standard deviation of the corresponding field-of-view transit over all nine CCDs by a factor larger than five.
The transits preceding the date of 11 October 2014 at 02:54 UTC (JD 2456941.621855) were also removed, as this date marks the end of the fourth decontamination of \textit{Gaia}. This is also the starting date adopted for the global astrometric processing (astrometric global iterative solution, or AGIS; \citeads{DR4-DPACP-208}).
We retrieved the parallax bias $\Delta \varpi$ (\texttt{tentative\_parallax\_bias}) from the main DR4 astrometry catalogue (\texttt{all\_source\_astrometry}, or ASA; \citeads{DR4-DPACP-297, DR4-DPACP-208}).
The parallax bias is defined as the measured parallax minus the true parallax, and it must therefore be subtracted from the measured parallaxes.
It exhibits a complex dependence on magnitude, colour, position, and local environment of the source \citepads{DR4-DPACP-207}.
The bias is negative for all stars in our sample; hence, its correction always increases the parallax value.
It is typically $\Delta \varpi \approx -60\,\mu$as, with values ranging between $-75$ and $-18\,\mu$as.
We included this correction at the level of the epoch astrometry data through
\begin{equation}
w_\mathrm{corr}(t_i) = w(t_i) - f_w(t_i)\,\Delta \varpi.
\end{equation}
The uncertainty on the parallax bias was taken from Sect.~6.3 of \citetads{DR4-DPACP-207}, and is between 2 and $4.8\,\mu$as depending on the ecliptic latitude.

We integrated into our dataset the \textsc{Hipparcos} positions from \citetads{2007ASSL..350.....V} at epoch J1991.25 for 131 sources ($37\%$ of the sample), which we corrected for the difference between the \textsc{Hipparcos} and \textit{Gaia} DR4 reference frames using the relations given by \citetads{DR4-DPACP-215} (also \citeads{2021A&A...652A..45L}):
\begin{equation}
\Delta_{H-G} = \textbf{M} \epsilon,
\end{equation}
where \textbf{M} and $\epsilon$ are defined as
\begin{equation}
\textbf{M} = \begin{bmatrix}
-\sin\delta\cos\alpha & -\sin\delta\sin\alpha & \cos\delta \\
\sin\alpha & -\cos\alpha & 0
\end{bmatrix}
\end{equation}
and%
\begin{equation}
\epsilon=(-0.401,-1.138,+0.335) \pm 0.004\ \mathrm{mas}.
\end{equation}
We rejected the \textsc{Hipparcos} positions for which the solution type in the catalogue by \citeads{2007ASSL..350.....V} is not a regular five-parameter solution ($\texttt{Sn}=5$).
We encountered problems with binary stars for the other solution types. In many cases, either the \textsc{Hipparcos} position corresponds to a poorly defined mean position of unresolved pairs, or it corresponds to one of the stars but is biased by flux leakage from the other star. The robust \textsc{Hipparcos} positions remain highly valuable, as they are good tracers of proper motion anomaly. However, in most cases, they do not influence significantly the fitted parameters compared to \textit{Gaia} only.
We also disregarded the \textsc{Hipparcos} proper motions and parallaxes, as their uncertainties are too large for them to have a significant weight in the model fit.
The \textsc{Hipparcos} intermediate astrometric data (IAD), which are comparable in nature to the \textit{Gaia} epoch astrometry, could in principle bring an advantage in specific cases.
However, the \textit{Gaia} epoch astrometry strongly dominates the fit due to its much higher precision, and we therefore did not include the IAD in our analysis.

\subsection{Physical parameters}

An object's mass and radius play a role in the astrometric fit, as their combination determines the gravitational redshift (Sect.~\ref{subsubsect:gravshift}), and the convective blueshift is determined from the effective temperature $T_\mathrm{eff}$ for dwarf stars (Sect.~\ref{convshift}). These two shifts must be subtracted from the spectroscopic radial velocities to determine the kinematic radial velocities. The stellar mass is also required for the determination of the exoplanet companion masses based on their orbital period (Sect.~\ref{sect:exoplanets}).
Following the methodology employed by \citetads{2019A&A...623A..72K, 2022A&A...657A...7K}, we estimated the parameters of the regular main-sequence stars of our sample from their absolute magnitudes in the infrared $K_s$ band. We collected their infrared magnitudes from the 2MASS catalogue \citepads{2006AJ....131.1163S}, and we applied the mass-luminosity and mass-radius relations calibrated by \citetads{2015ApJ...804...64M}.
The effective temperature was deduced from the \textit{Gaia} $G_{BP}-G_{RP}$ colour of the star using the polynomial calibration in Table 2 of \citetads{2015ApJ...804...64M}, adopting a uniform uncertainty of $\pm 60$\,K.
For the stars without 2MASS infrared magnitudes, we determined the mass and radius from the absolute \textit{Gaia} $G$-band magnitude using the tables by \citetads{2013ApJS..208....9P}, with a relative uncertainty of $\pm 3$\% on the mass and radius, and $\pm 50$\,K on the effective temperature.
Note that a new calibration of the $G$-band-to-stellar-mass relation is presented by \citetads{DR4-DPACP-234}.
For the special case of white dwarfs and brown dwarfs, the masses and radii are listed in Tables~\ref{table:wd} and \ref{table:bd}, respectively. They were taken from the literature whenever possible, or approximated analytically from their spectral type for brown dwarfs.

\subsection{Radial velocities\label{subsect:radvel}}

As the third component of space velocity, kinematic radial velocity must be measured accurately to correctly account for perspective acceleration (also known as secular acceleration) and LTT effects.

\subsubsection{Data sources}

We collected the available \textit{Gaia} DR4 Radial Velocity Spectrograph (RVS) epoch radial velocities \citepads{DR4-DPACP-241} for the 10\,pc sample.
We also queried the Data \& Analysis Center for Exoplanets (DACE)\footnote{\url{https://dace.unige.ch/}} database, maintained at the University of Geneva (Switzerland), using the \texttt{dace-query} Python application programming interface.
The spectroscopic velocity values compiled in DACE originate from more than a dozen different spectrographs. Each instrument has an intrinsic instrumental velocity shift (the `zero point'), and some of the measurements are even provided as differential values. In the latter case, the velocities are close to zero.
When possible, we referenced all radial velocity measurements to HARPS \citepads{pepe2002,2006SPIE.6269E..0PL} in its 2003 version, that is, before the change of its optical fibres in 2015 \citepads{2015Msngr.162....9L}. \citetads{2020A&A...636A..74T} and \citetads{2015Msngr.162....9L} estimated the HARPS velocity jump in 2015 due to this change to be only $-5$ to $+20$\,m\,s$^{-1}$ depending on the spectral type. We did not correct for this jump in radial velocity compared to HARPS 2003, as it has a negligible impact on our astrometric models. Note that the HARPS radial velocity measurements are also available from the ESO HARPS Radial Velocity Catalog \citepads{2023arXiv231206586B}.
The HARPS radial velocities determined by cross-correlation with a spectral mask were calibrated on the Sun \citepads{2016A&A...587A.103L, 2016MNRAS.457.3637H}. For the Sun, we adopted a convective blueshift uncertainty of $\pm 60$\,m\,s$^{-1}$ (Sect.~\ref{convshift}) which is reflected in the error bars of all the determined spectroscopic radial velocities.
In addition, we included systematic uncertainties in the mutual velocity calibration of the high-dispersion spectrographs: $\pm 50$\,m\,s$^{-1}$ for ESPRESSO (2018 and 2019 calibrations; \citeads{2021A&A...645A..96P}), $\pm 80$\,m\,s$^{-1}$ for SOPHIE \citepads{2009A&A...505..853B, 2017A&A...601A...9R}, $\pm 150$\,m\,s$^{-1}$ for \textit{Gaia} RVS \citepads{DR4-DPACP-241,DR4-DPACP-240,DR4-DPACP-243}, and $\pm 250$\,m\,s$^{-1}$ for the other instruments (HIRES, \citeads{1994SPIE.2198..362V}; HAMILTON, \citeads{1987PASP...99.1214V}; APF, \citeads{2014PASP..126..359V}; CDES-TS2, \citeads{1995PASP..107..251T}; ESO CES, \citeads{2000A&A...362..585E}).
These somewhat arbitrary uncertainties are intended to account for the methodological differences (calibration, spectral resolution, line masks, etc.) between the various instruments and data processing pipelines. When no HARPS velocity was available to act as a reference for a given star, we added this uncertainty in quadrature to the radial velocity error bar at the \textit{Gaia} epoch.
For the astrometric modelling of the 10\,pc star sample, the accuracy of the derived parameters is, with very rare exceptions, not limited by the uncertainties of the spectroscopic radial velocity values.
When no radial velocity data were present in the DACE database or in the \textit{Gaia} RVS data, we adopted the radial velocity value compiled by \citetads{2021A&A...650A.201R} from the literature, if available.

The radial velocity of white dwarfs is particularly difficult to determine, due to the scarcity of suitable lines in their spectra and their extreme pressure broadening. For brown dwarfs, the high density of molecular lines and the faintness of these objects at visible wavelengths also make the measurement of their velocity very difficult. For these two types of objects, we collected existing radial velocity estimates from the literature, mainly based on the velocity of their stellar companions. The parameters are listed in Tables~\ref{table:wd} and \ref{table:bd} for white dwarfs and brown dwarfs, respectively.
Overall, the radial velocities that we employed for the astrometric fits come from RVS+DACE for 62\% of the sources, from \citetads{2021A&A...650A.201R} for 25\% of the sources, while 13\% of the sample do not have radial velocity estimates (6\% are very-low-mass M dwarfs, 5\% are white dwarfs, and 2\% are brown dwarfs).

\subsubsection{Gravitational redshift\label{subsubsect:gravshift}}

The measured spectroscopic radial velocity of a star contains contributions from both the star's line-of-sight
motion and intrinsic shifts of the spectral lines. The two dominant intrinsic effects are the gravitational shift
(GS) and the convective shift (CS). Gravitational shifts arise because photons lose energy
while escaping the stellar gravitational potential, producing a positive velocity shift that can be approximated by
\begin{equation}
v_{\rm grav}=\frac{GM}{Rc},
\end{equation}
where $M$ and $R$ are the stellar mass and radius. Convective shifts originate
from the asymmetry of granulation in the stellar photosphere. The brighter, rising hot gas dominates over
the cooler descending gas, generally producing a net blueshift whose amplitude depends on the stellar effective
temperature, surface gravity, metallicity, and on the spectral lines used (\citeads{2018A&A...611A..11C} for the RVS spectral range).
Convective shifts are usually estimated from three-dimensional hydrodynamical atmosphere models or from empirical calibrations.
In principle, the kinematic radial velocity ($v_\mathrm{kin}$) is obtained by removing these intrinsic contributions:
\begin{equation}
v_{\rm kin}=v_{\rm obs}-v_{\rm grav}-v_{\rm conv}.
\end{equation}
We assumed that the velocity extraction procedure has not already absorbed part or all of these effects.
Care must therefore be taken with the adopted sign convention since CSs are generally negative.
For the Sun, the gravitational redshift is $v_{\mathrm{grav},\odot} = +636$~m\,s$^{-1}$,
while the convective blueshift is typically a few hundred meters per second, depending on the spectral lines considered.
In practice, however, it is often unclear whether published ground-based radial velocities correspond to purely
spectroscopic measurements or to kinematic velocities (i.e. corrected for GS and CS).
Most radial-velocity catalogues are built from heterogeneous
observations obtained with different instruments, wavelength regions, masks, and reduction procedures.
Consequently, the treatment of GS and CS is not uniform and is rarely documented in
sufficient detail. Applying these corrections to published radial velocities may therefore
introduce biases or even amount to correcting the same effect twice.

The situation is similar for the \textit{Gaia} RVS catalogue. The \textit{Gaia} RVS is a slitless spectrograph and therefore has
no internal laboratory wavelength reference \citepads{2019A&A...622A.205K, DR4-DPACP-249, DR4-DPACP-240, DR4-DPACP-241}.
The \textit{Gaia} radial-velocity zero point is established by calibrating
all RVS measurements onto a system of radial-velocity standard stars whose velocities are determined from
ground-based observations. These standard-star velocities originate from heterogeneous sources and are
not placed on a reference frame in which GS and CS have been consistently removed.
As a consequence, the \textit{Gaia} RVS radial velocities inherit the zero point of the standard-star system, which
already contains an unknown mixture of GS and CS. Individual corrections therefore cannot be rigorously applied
to \textit{Gaia} RVS radial velocities without redefining the calibration zero point.
Because the standard-star sample includes stars spanning a range of spectral types and luminosity
classes, these intrinsic shifts are largely absorbed into the adopted zero point, leaving a residual systematic
uncertainty that is expected to be below $\sim 0.5$~km\,s$^{-1}$.

As an example application, the barycentric radial velocity of Proxima determined from HARPS observations by \citetads{2017A&A...598L...7K} and obtained from calcium and sodium emission lines is $v_\mathrm{obs} = -21.700 \pm 0.011_\mathrm{rand} \pm 0.025_\mathrm{syst}$\,km\,s$^{-1}$.
After correcting for the GS, these authors derived a kinematic radial velocity of $v_\mathrm{kin} = -22.204 \pm 0.032$\,km\,s$^{-1}$, at a mean epoch of 2012.5.
The correction for the perspective acceleration of $\gamma_\mathrm{persp} = +0.445713 \pm 0.000007$\,m\,s$^{-1}$\,a$^{-1}$ between the mean epoch 2012.5 and the \textit{Gaia} reference epoch of 2017.5 is negligible\footnote{We abbreviate the word “year” as “a” from the Latin “annum” following the recommendation of the IAU (\citeads{1990IAUTB..20S....W}, \url{https://exoterrae.eu/annus.html}).}.
From the fit of the DACE database radial velocities (based on the classical cross-correlation approach), anchored to the HARPS03 radial velocities, we obtained $v_\mathrm{kin} = -22.285 \pm 0.065$\,km\,s$^{-1}$, within $1.1\sigma$ of the value determined by \citetads{2017A&A...598L...7K}.

\subsubsection{Convective shift\label{convshift}}

The CS is defined essentially by the properties of the surface convection. It is primarily a function of the effective temperature and effective gravity at the photospheric level, which determine the structure of the convective cells. A higher surface gravity leads to smaller convective cells and more balanced contributions of the emerging flux of the upward-moving hot gas and the downward-moving cooler component. The CS is also affected by the metallicity, the level of magnetic activity, and convection quenching in stellar spots. For dwarf stars, there is a tight correlation between effective gravity and effective temperature, and the CS is therefore essentially a function of $T_\mathrm{eff}$. 
We adopted $v_{\mathrm{conv},\odot} = -250 \pm 60$\,m\,s$^{-1}$ for the solar CS from \citetads{2024A&A...687A.303M}, who propose two possible values of $-267$ and $-222$\,m\,s$^{-1}$. We chose to adopt a relatively conservative uncertainty to account for possible systematics in the experimental determination of this value. Based on the solar CS, we determined the CS for each star of our sample from its effective temperature. For this purpose, we employed the `refined lines' scaling relation established by \citetads{2021A&A...654A.168L}:
\begin{equation}
v_\mathrm{conv} = \left[ 0.258 \left(\frac{T_\mathrm{eff} - 4400\,\mathrm{K}}{1000\,\mathrm{K}}\right)^3 + 0.233\right] \times v_{\mathrm{conv},\odot}.
\end{equation}
For the stars with $T_\mathrm{eff} < 4000\,\mathrm{K}$, we assumed a zero CS, and for temperatures between 4000 and $4100\,\mathrm{K}$ we interpolated linearly between 0 and $v_\mathrm{conv}(4100\,\mathrm{K})$, based on the measurement distribution in Fig.\,6 of \citetads{2021A&A...654A.168L}. We set the minimum uncertainty on the CS value to $\sigma = \pm 10$\,m\,s$^{-1}$.
Most of the stars in the 10\,pc sample are very-low-mass red dwarfs, for which the convective cells are of very small physical size, and the CS is therefore mostly negligible.
The highest CS in our sample is $v_{\rm conv} = -1.3 \pm 0.3$~km\,s$^{-1}$ for $\gamma$\,Pav, an F-type star hotter than the Sun.
Overall, $82\%$ of the 10\,pc sample has a CS consistent with zero, and only $10\%$ have $v_{\rm conv} > 100$~m\,s$^{-1}$.

\subsubsection{Kinematic radial velocity at the \textit{Gaia} epoch}

\begin{figure*}
     \centering
         \includegraphics[width=0.95\hsize,page=4]{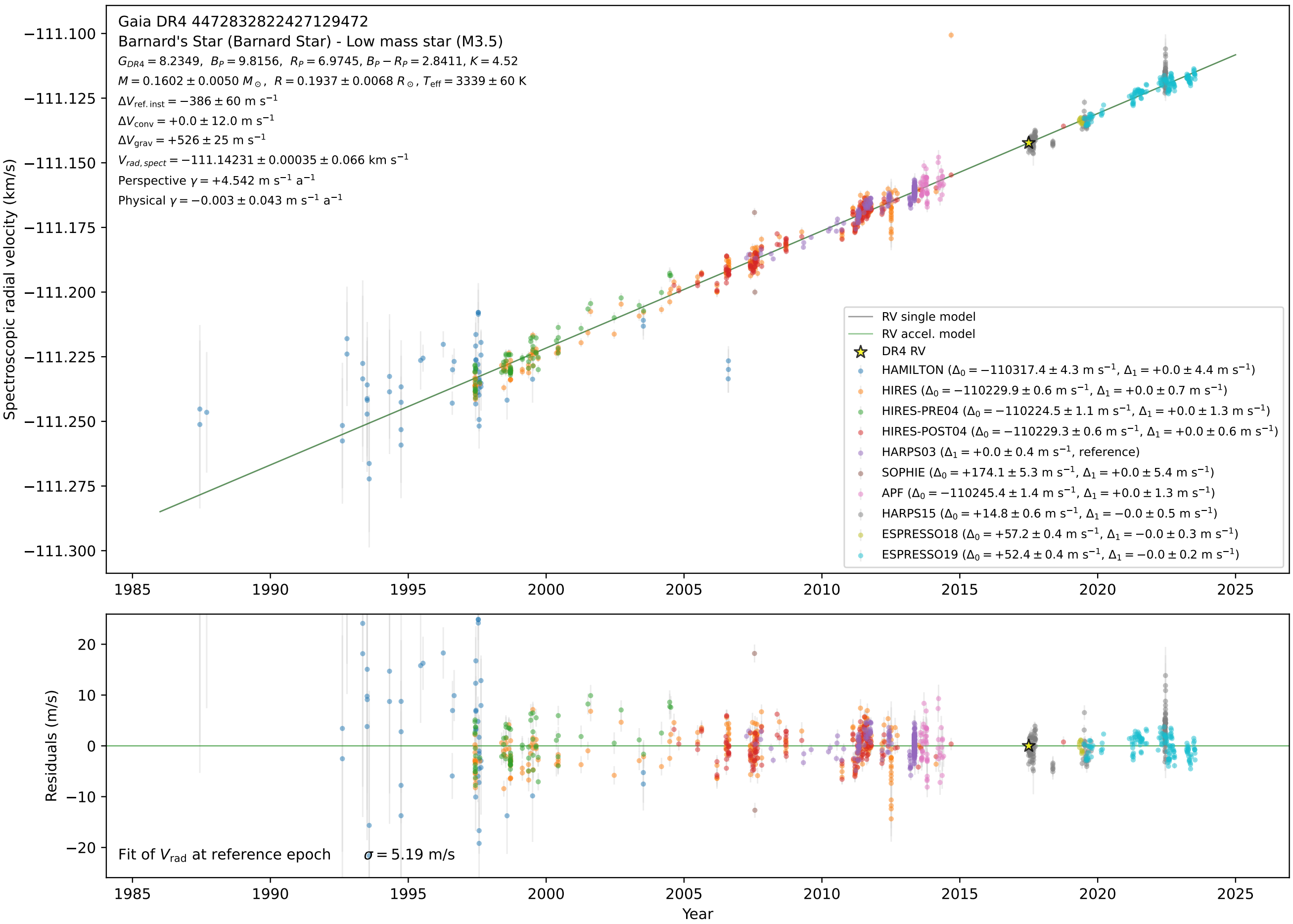}
     \caption{Radial velocity model of Barnard's star. \textit{Top panel:} Spectroscopic radial velocities from the DACE database. The star symbol at epoch J2017.5 marks the radial velocity value adopted in the displacement models. The zero point of each spectrograph is listed in the legend. \textit{Bottom panel:} Residuals compared to the astrometric model.}\label{fig:BarnardVel}
\end{figure*}

We chose the 2003 version of HARPS as the reference spectrograph whenever possible and fitted the zero-point offsets between all spectrographs.
The value of the kinematic radial velocity at the \textit{Gaia} epoch is an important parameter of the astrometric model.
Based on the time series of spectroscopic radial velocity measurements collected from the DACE database, we determined the value of the kinematic radial velocity at the \textit{Gaia} DR4 reference epoch.

The fit to the radial velocity dataset was performed in two steps: first, the $\Delta v_\mathrm{spect}$ instrumental offsets were computed for each instrument separately through a classical $\chi^2$ minimisation.
The fitted velocity curve took into account the perspective acceleration $\gamma_\mathrm{persp}$ along the radial direction, that is, the change in radial velocity as a function of time (which is very close to linear) due to the evolving distance of the star and the angle between the line of sight and its space velocity vector.
This geometrical perspective acceleration should not be confused with the astrophysical acceleration (also noted $\gamma$ in the following) induced, for instance, by orbital motion.
The radial velocity value at the reference epoch was determined in this first step.
In a second step, the radial velocity at the \textit{Gaia} epoch was set as a fixed point, and an astrophysical radial acceleration and small-amplitude instrumental velocity offsets were jointly fitted to minimise the scatter of the full velocity time series.

To determine the perspective acceleration, we only need the absolute radial velocity at the \textit{Gaia} DR4 reference epoch.
The benefit of considering all the available spectrographs is to estimate the astrophysical acceleration, for which a broad time coverage is necessary.
We therefore collected all the available data from the DACE database, including both absolute and relative radial velocities.
The tentative astrophysical radial accelerations that we determined (Sect.~\ref{models}) are listed in our main data table, which is described in Table~\ref{table:dataformat}.
In some cases, the derived values are very precise (e.g. for Barnard’s Star, Fig.~\ref{fig:BarnardVel}), but in other cases they are uncertain and could be biased.

\section{Astrometric models for individual sources\label{sect:individual}}

\subsection{Linear, acceleration, and jerk models \label{models}}

The three displacement models that we adopted for individual sources are the following:
\begin{itemize}
\item Linear uniform motion with constant $\vec{\mu_0} = [\mu_\alpha, \mu_\delta, v_\mathrm{rad}]$:
\begin{equation} \label{eq:lin}
\vec{r}(t) = \vec{r_0} + \vec{\mu_0} (\Delta t + \delta t_\mathrm{lin})
.\end{equation}
In the present work, we refer to the proper motion in right ascension $\mu_\alpha \cos \delta$ as $\mu_\alpha$ for simplicity.
\item Constant acceleration $\gamma_0 = (\gamma_\alpha, \gamma_\delta, \gamma_\mathrm{rad})$:
\begin{equation} \label{eq:acc}
\vec{r}(t) = \vec{r_0} + \vec{\mu_0} (\Delta t + \delta t_\mathrm{acc} ) + \frac{1}{2} \vec{\gamma_0} (\Delta t  + \delta t_\mathrm{acc})^2.
\end{equation}
\item Acceleration and jerk $J_0 = (J_\alpha, J_\delta, J_\mathrm{rad})$:
\begin{equation} \label{eq:jerk}
\begin{split}
\vec{r}(t) = \vec{r_0} + \vec{\mu_0} (\Delta t  + \delta t_\mathrm{jerk})
+ \frac{1}{2} \vec{\gamma_0} (\Delta t + \delta t_\mathrm{jerk})^2 \\
+ \frac{1}{6} \vec{J_0} (\Delta t  + \delta t_\mathrm{jerk})^3
\end{split},
\end{equation}
\end{itemize}
where $\Delta t = t  - t_0$, with $t$ as the barycentric time TCB and $t_0$ as \textit{Gaia}'s reference epoch; $\vec{r}(t) = [\alpha(t),\delta(t),d(t)]$ is the barycentric three-dimensional source position as a function of time $t$; $d$ is the distance; and $\vec{r_0} = \vec{r}(t_0) = [\alpha_0, \delta_0, d_0 ]$ is the source position at \textit{Gaia}'s reference epoch (as observed from the Solar System barycentre, disregarding the many years of LTT from the source to the observer).
The time delay $\Delta t$ can also be seen as the TCB time interval as observed by a fictitious observer at the barycentre of the Solar System.
The term `jerk' (also known as `jolt') refers to the third time derivative of the position, that is, the rate of change of the acceleration.
This parametrisation through a Taylor expansion differs from the approaches adopted in the non-single stars (NSS) and AGIS pipelines (Sect.~\ref{comparison-nss}).

In all three models, the propagation in time of the source position is computed in three-dimensional Cartesian coordinates to properly account for the perspective acceleration effects \citepads{1981ASSL...85.....V, 2012A&A...546A..61D, 2014A&A...570A..62B}. These effects are significant for the nearest stars, but their importance decreases rapidly with distance and they can usually be neglected (except for extremely fast velocities) for distances larger than 10\,pc.
The $\delta t$ terms represent the light time propagation delay induced by the non-zero astrometric radial velocity and by perspective effects.
These time offsets slightly depend on the choice of the displacement model, but they are very close to the simple expression
\begin{equation}
\delta t =  \frac{v_\mathrm{rad,0}}{c} \times (t - t_0), \label{eq:delay}
\end{equation}
where $v_\mathrm{rad,0}$ is the astrometric radial velocity at the reference epoch $t_0$.
Here, we neglected the astrophysical radial acceleration $\gamma_\mathrm{rad}$ and radial jerk $J_\mathrm{rad}$ of the sources.
However, we provide in the catalogue tables a value of the mean astrophysical radial acceleration term (excluding the perspective acceleration) that we derived from the available spectroscopic radial velocity time series.

The radial velocity can be adjusted as a free parameter in the global fit to the astrometric data to obtain the so-called astrometric radial velocity, which is constrained essentially by the perspective acceleration of the source.
However, the accuracy of such a determination is reasonably good only for the nearest targets with fast proper motions. For this reason, we adopted the radial velocity measured by spectroscopy, corrected for the GS and CS, when fitting the displacement models.

The predicted barycentric position $\vec{r}(t) = \left[\alpha(t), \delta(t), d(t) \right]$ from the chosen displacement model is converted into \textit{Gaia} along-scan offset positions $w$ using the expression
\begin{equation}
\begin{split}
w(t) = \Delta\alpha(t) \sin\left[\theta(t)\right] + \Delta\delta(t) \cos\left[\theta(t)\right] + C_w (\nu_\mathrm{eff}-\hat{\nu})  + \\
f_w(t)\,\varpi(t),
\end{split}
\end{equation}
with $\Delta\alpha(t) = (\alpha(t)-\alpha_\mathrm{ref}) \cos \delta_\mathrm{ref}$ and $\Delta\delta(t) = \delta(t)-\delta_\mathrm{ref}$. The reference position $(\alpha_\mathrm{ref}, \delta_\mathrm{ref})$ is listed with the epoch astrometry data.
It represents an approximation of the absolute position of the object from the global \textit{Gaia} astrometric solution.
The scan angle of \textit{Gaia} $\theta$ and the parallax factor $f_w$ are provided with each \textit{Gaia} epoch measurement.
We note that the LTT delay is included as the $\delta t$ term (defined in Eq.~\ref{eq:delay}) directly in the displacement model $\vec{r}(t)$ (Eqs.~\ref{eq:lin}, \ref{eq:acc}, and \ref{eq:jerk}) that incorporates the change in distance of the source.
The colour of the source affects the measurement of its position by \textit{Gaia} \citep{2021A&A...649A...2L}, and the along-scan chromaticity factor $C_w$ is provided in the epoch astrometry as well as the pseudocolour $\nu_\mathrm{eff}$ used in the astrometric pipeline. The resulting correction on the along-scan offset is therefore included in the fit as an additional free parameter, the pseudocolour $\hat{\nu}$.

For one of the objects of our sample (\object{GJ 338} B), the source is present in ASA with two different \texttt{source\_id} values (1022456104850892928 and 1022456173572112512) and therefore two different sets of epoch astrometry records and reference positions $(\alpha_\mathrm{ref}, \delta_\mathrm{ref})$.
In such a rare situation, the two sources may be identified as `duplicate sources' in the ASA catalogue, but this is not always the case.
The epoch astrometry analysis requires merging their records.
In the present study, we simultaneously fitted the epoch astrometry datasets of GJ 338 B with the same astrometric displacement model (linear uniform, accelerated, or jerk) parametrised using a single set of astrometric quantities (with no additional free parameter compared to the regular processing).
The model positions were projected on the respective epoch astrometry data (reference positions, along-scan offsets, scan angle, chromatic factor, parallax factor) for each of the two records, and the residuals were jointly included in the $\chi^2$ minimisation process.
An alternative approach for the processing of duplicate sources is presented in Appendix D.2 of \citetads{DR4-DPACP-208}, and other examples of duplicate sources are discussed in \citetads{DR4-DPACP-211}.

\subsection{Model-fitting procedure}

The linear uniform displacement model has a total of six parameters that are adjusted to the epoch astrometry measurements: $\Delta \alpha$, $\Delta \delta$, $\mu_{0,\alpha}$, $\mu_{0,\delta}$, $\varpi$, and $\hat{\nu}$, plus optionally the radial velocity $v_\mathrm{rad}$ when determining the astrometric radial velocity (Sect.~\ref{astrom_radvel}). For the constant-acceleration model, two parameters are added ($\gamma_{0,\alpha} = \dot{\mu_{0,\alpha}}$ and $\gamma_{0,\delta} = \dot{\mu_{0,\delta}}$) and two more for the jerk model ($J_{0,\alpha}$ and $J_{0,\delta}$).
The convergence to the optimal parameters was achieved using a classical Levenberg-Marquardt least-squares minimisation algorithm on the epoch astrometry dataset.
We employed the \texttt{scipy.optimize.leastsq} function of the \texttt{SciPy}\footnote{\url{https://scipy.org}} library \citepads{scipy}, which computes the uncertainties on the parameters and the correlations between them.
The uncertainties were inflated so that the minimum $\chi^2_{\rm red}$ value of the fit was equal to one, ensuring that the error bars of the parameters were not underestimated and properly represented the agreement between the model and the data.
In the $\chi^2$ minimisation process, we introduced a jitter term $\eta_\mathrm{jit}$, an angular quantity expressed in milliarcseconds. It represents the systematic scatter of the \textit{Gaia} along-scan offsets that is not taken into account in the statistical uncertainties. It was added in quadrature to the formal uncertainties (with a maximum value of $\eta_\mathrm{jit}=1.5$\,mas), and its role in the fit is to balance the weight of each data point and reduce the potential bias introduced by individual biased points. Although this term improves the stability of the convergence of the $\chi^2$ minimisation, for the stars considered in the present work, it does not significantly affect the best-fit parameters or their associated uncertainties.

As a first step, we computed a linear uniform model fit with the astrometric radial velocity $v_\mathrm{astrom}$ as a free parameter (Sect.~\ref{astrom_radvel}).
We determined the astrometric parameters for the linear uniform displacement model through the following steps:
\begin{enumerate}
\item We set the radial velocity $v_\mathrm{rad}$ to the spectroscopic value $v_\mathrm{spect}$ (Sect.~\ref{subsect:radvel}) at \textit{Gaia}'s reference epoch and minimised the $\chi^2$ (six free parameters) to derive a first set of best-fit astrometric parameter values and the minimum $\chi^2$ value.
\item The jitter term $\eta_\mathrm{jit}$ was derived from the minimum $\chi^2$ value of the preceding fit, and it was added in quadrature to the uncertainties of the astrometric along-scan residuals.
\item The epochs that deviated from the best-fit model by more than three times the standard deviation of the full residual vector were removed from the data (typically $< 1\%$ of the data).
\item The final astrometric parameters were determined from a last $\chi^2$ minimisation on the remaining data points.
\end{enumerate}
The fitting procedures for the constant-acceleration and jerk models are similar, with two (acceleration) or four (jerk) additional free parameters. This approach ensures that statistical outliers do not eventually bias the astrometric parameters. Alternative approaches could potentially improve the removal of outliers, such as through a Bayesian mixture model \citepads{2010arXiv1008.4686H}.

\subsection{Astrometric radial velocities \label{astrom_radvel}}

\begin{figure}
     \centering
         \includegraphics[width=\hsize]{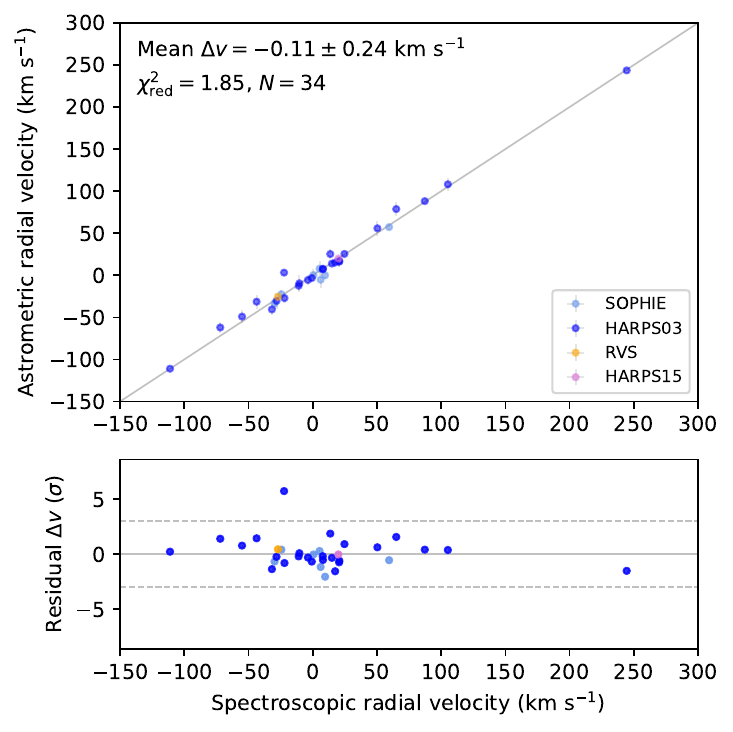}
     \caption{Comparison of spectroscopic and astrometric radial velocities of a sample of 34 stars without significant acceleration (top panel) and the resulting differences expressed in units of the combined uncertainties (bottom panel).
     The spectrographs that define the radial velocity value are represented with different colours.
     The dashed lines mark the $\pm 3\,\sigma$ domain.}\label{fig:RV_astrom}
\end{figure}

A thorough discussion of the concepts associated with radial velocity can be found in \citetads{2003A&A...401.1185L}.
The radial component of the space velocity of stars is most commonly determined by spectroscopy from spectral lines whose wavelength is shifted by the Doppler effect.
However, the associated spectroscopic velocity $v_\mathrm{spect}$ is in general not the same as the kinematic radial velocity, that is, the line-of-sight component of the space velocity.
The wavelength shift of spectral lines is affected by the properties of the photosphere and line-forming region of the star (in particular convection, which is affected by spots and magnetic fields), its gravitational field, and also stellar variability.
The astrometric radial velocity $v_\mathrm{astrom}$ of an individual star is determined geometrically from the measurement of the evolution of its tangential velocity. It is constrained primarily by its perspective acceleration, and marginally by the changing amplitude of its parallactic ellipse.
As a result, good accuracy can be obtained only for the nearest stars that exhibit a fast space velocity, as the perspective acceleration is proportional to the product of the parallax, proper motion, and radial velocity.
We determined $v_\mathrm{astrom}$ by fitting the linear uniform model to the \textit{Gaia} epoch astrometry with all seven free parameters including the radial velocity (Sect.~\ref{models}).
The astrometric radial velocity values that we obtained are generally in good agreement with those determined by \citetads{2021A&A...652A..45L} from \textsc{Hipparcos} and \textit{Gaia} DR3.
The unbiased measurement of the perspective acceleration is in principle only feasible for single stars, as the components of binaries or multiple systems exhibit an additional orbital acceleration that affects the measurement.
We show in Fig.~\ref{fig:RV_astrom} a comparison of the spectroscopic and astrometric radial velocities of 34 stars of the full sample.
These stars were selected using the following criteria: they must have both astrometric and spectroscopic radial velocity estimates, the uncertainty on their $v_\mathrm{astrom}$ must be smaller than 10\,km\,s$^{-1}$, and they must not exhibit an \textsc{Hipparcos}-\textit{Gaia} DR4 proper motion anomaly \citepads{2019A&A...623A..72K,2022A&A...657A...7K} with a signal-to-noise ratio $S/N>5$ or a tangential acceleration with $S/N>5$ from the fit of the constant acceleration astrometric model. The last two criteria ensure that their space motion is not perturbed by binary interactions and is therefore close to linear uniform.
The mean difference between the astrometric and spectroscopic radial velocities of the 34 stars is $\Delta v = v_\mathrm{astrom} - v_\mathrm{spect} = -0.11 \pm 0.24$ km\,s$^{-1}$ with $\chi^2_\mathrm{red} = 1.85$.
The star with the highest velocity ($v_\mathrm{rad} = +244$\,km\,s$^{-1}$) in the top panel of Fig.~\ref{fig:RV_astrom} is Kapteyn's Star, and the one with the lowest velocity ($v_\mathrm{rad} = -111$\,km\,s$^{-1}$) is Barnard's star. Both stars show an excellent agreement of their spectroscopic and astrometric radial velocities at levels of $0.37\%$ and $0.08\%$, respectively.

We also observed a relatively good agreement between the astrometric ($v_\mathrm{astrom} = -63.40 \pm 0.72$ km\,s$^{-1}$) and spectroscopic ($v_\mathrm{spect} = -65.83 \pm 0.14$ km\,s$^{-1}$) radial velocities for the barycentre of the binary system \object{61 Cyg} AB (Sect.~\ref{sect:61Cyg}). This is expected because the motion of the centre of mass is linear and uniform in space, which makes the system suitable for the measurement of its astrometric radial velocity.

\subsection{\textsc{Hipparcos}-\textit{Gaia} DR4 proper motion anomaly\label{sect:pma}}

\begin{figure}
     \centering
         \includegraphics[width=\hsize]{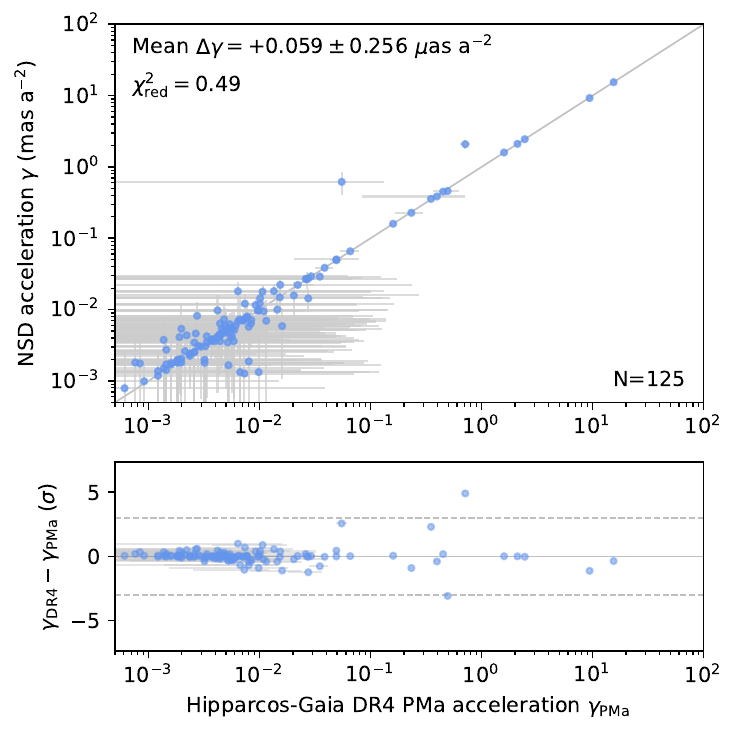}
     \caption{Comparison of the angular acceleration norm derived from the acceleration displacement model and the \textsc{Hipparcos}-\textit{Gaia} proper motion anomaly (top panel) and the resulting differences expressed in units of the combined uncertainties (bottom panel). The proper motion anomaly was normalised according to Eq.~\ref{accpma} to determine the acceleration, $\gamma_\mathrm{PMa}$.
     The dashed lines mark the $\pm 3\,\sigma$ domain.}\label{fig:PMa_acc}
\end{figure}

We computed the \textsc{Hipparcos}-\textit{Gaia} DR4 proper motion anomaly (PMa; \citeads{2019A&A...623A..72K,2022A&A...657A...7K, 2018ApJS..239...31B,2021ApJS..254...42B,2018NatAs...2..883S,1999A&A...346..675W, 2026AJ....172...53T}) for the sources with measured positions in the \textsc{Hipparcos} reprocessed catalogue by \citetads{2007ASSL..350.....V}.
The principle of the PMa approach is to compute the long-term proper motion from the positions measured at the \textsc{Hipparcos} epoch (J1991.25) and \textit{Gaia} DR4 epoch (J2017.5). The 26.25-year time baseline results in a good accuracy on the determined mean proper motion vector. This long-term vector is then subtracted from the \textit{Gaia} proper motion vector at the DR4 reference epoch.
We derived the PMa for the three basic displacement models (linear uniform, acceleration, jerk), taking into account only the position and proper motion terms of the acceleration and jerk models.
The PMa was computed for 125 stars of our 10\,pc sample (36\%) and is provided in the NSD catalogue (Sect.~\ref{sect:datatable}).
Out of these, 36 sources (29\%) exhibit a significant PMa $(S/N>3)$.
A comparison of the acceleration derived from the PMa and the acceleration term from the acceleration displacement model fit is shown in Fig.~\ref{fig:PMa_acc}. From the PMa, the mean acceleration $\gamma_\mathrm{PMa}$ over the \textsc{Hipparcos}-\textit{Gaia} DR4 time baseline is derived through
\begin{equation}
\gamma_\mathrm{PMa}\,[\mathrm{mas}\,\mathrm{a}^{-2}] = \frac{2 \times \mathrm{PMa}}{t_\mathrm{DR4} - t_\mathrm{Hip}} = \frac{\mathrm{PMa} \,[\mathrm{mas}\,\mathrm{a}^{-1}]}{13.125\,[\mathrm{a}]}. \label{accpma}
\end{equation}
We observed an excellent consistency between the acceleration from the accelerated displacement model and the value determined from the PMa.
A few points deviate from the 1:1 line in Fig.~\ref{fig:PMa_acc}. They correspond to stars with significant jerk, for instance \object{BD-18 359}\,A at a level of $\gamma_\mathrm{DR4} - \gamma_\mathrm{PMa} = 4.9\sigma$; this star exhibits a very strong jerk ($S/N=153$).
The PMa signal-to-noise ratio is an indicator of whether the motion of a star is linear and uniform over long time intervals. It therefore provides complementary information in addition to the \textit{Gaia} DR4 data alone, with a sensitivity to long-period orbits thanks to the extended time baseline.

\subsection{Galactic coordinates}

In the Nearest Stars Dynamics (NSD) catalogue (Sect.~\ref{sect:datatable}), we provide the Cartesian Galactic coordinates $(u,v,w)$ (\texttt{Astropy Galactic} frame with \texttt{representation\_type = 'cartesian'}) and velocities $(U,V,W)$ for the three astrometric models of each individual source. However, we do not list the Galactic acceleration and jerk because we do not have the radial acceleration and jerk components. The Galactic coordinate system as implemented in \texttt{Astropy}\footnote{\url{https://www.astropy.org}} corresponds to the IAU 1958 definition \citepads{1960MNRAS.121..123B} and to Section 1.5.3, Vol.~1 of ESA’s \textsc{Hipparcos} volumes \citepads{1997yCat.1239....0E}.
The origin of the Galactic frame is the Solar System barycentre.
The positive $u$ direction points to the centre of the Milky Way (ICRS $\alpha = 17:45:37.1972$, $\delta = -28:56:10.240$) and the $w$-axis points towards the North Galactic Pole (ICRS $\alpha = 12:51:26.2747$, $\delta = +27:07:41.709$). As it is a right-handed coordinate system and the Milky Way is rotating clockwise when observed from above its North pole, the positive $v$ points in the direction of rotation of the Galaxy.
 
\subsection{The Nearest Stars Dynamics catalogue\label{sect:datatable}}

The results of the astrometric displacement model fits for all the individual sources of our sample are summarised in the NSD catalogue, which is available from the \textit{Gaia} archive hosted at ESA.
The columns of this catalogue are described in Table~\ref{table:dataformat}.
In total, the NSD catalogue contains 1074 lines, one for each of the three base models (linear uniform, accelerated, jerk) of the 358 individual sources (of which 351 are actually closer than 10\,pc). 

 \subsection{Comparison with NSS and DR4 main catalogues\label{comparison-nss}}
 
\begin{figure*}[h]
     \centering
         \includegraphics[width=\hsize]{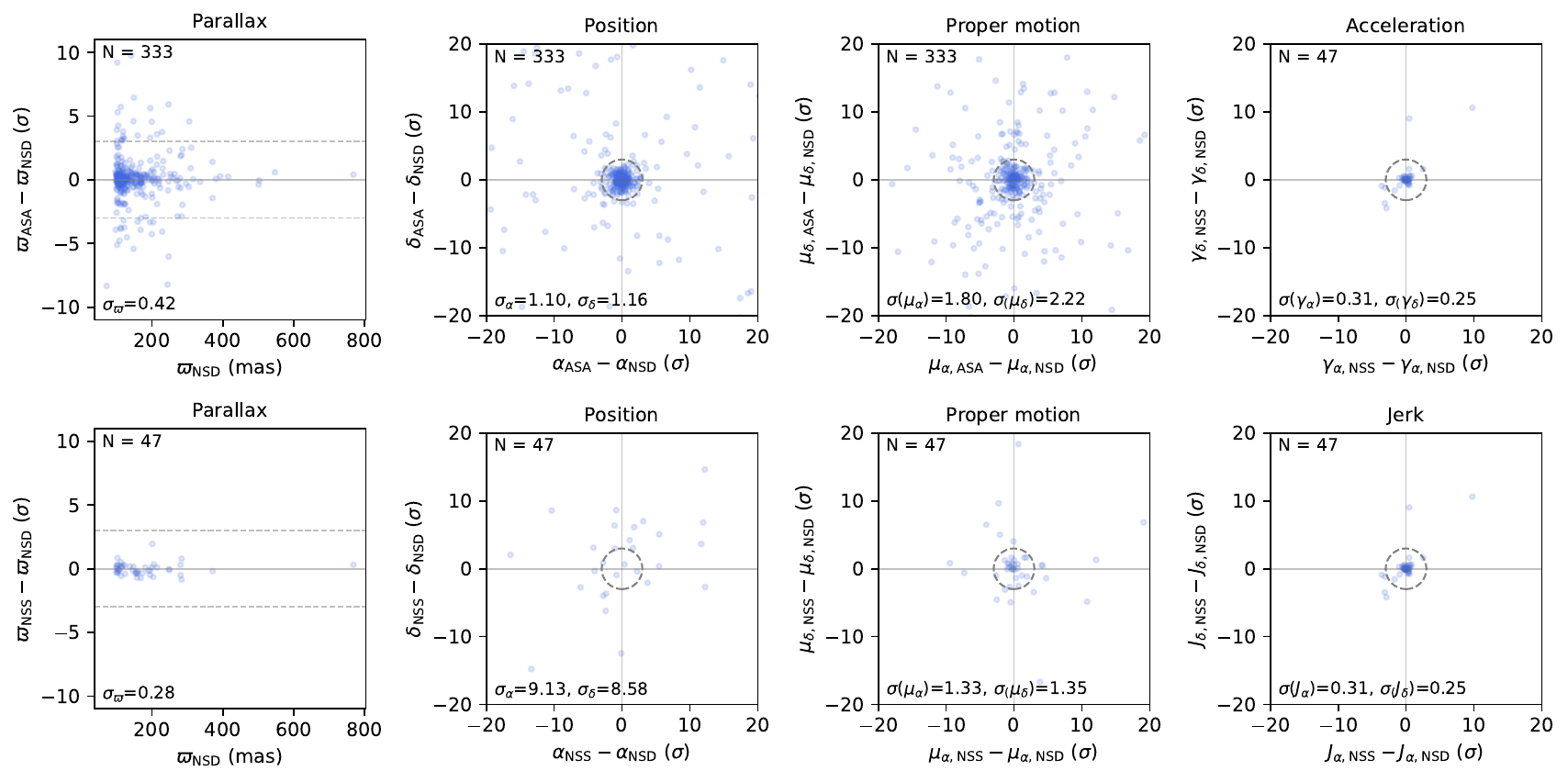}
     \caption{Comparison of the astrometric parameters of the DR4 ASA, NSS (jerk solutions), and NSD (jerk solutions) catalogues. The median difference is indicated in the bottom-left corner of each plot, expressed in units of the combined standard deviation $\sigma$ of the two catalogues. The number of compared stars is given in the top-left corner. The dashed lines and circles mark a difference of $3\sigma$.
     The acceleration and jerk are not available in ASA, and the comparison is between NSS and NSD.
     The ASA and NSS parallaxes were corrected for the bias (matching the NSD definition).}\label{fig:ASA_NSS_NSD}
\end{figure*}
 
 The astrometric models that we adjusted to the DR4 epoch astrometry are similar to the ones used for the main DR4 catalogue ASA table and the NSS \texttt{acceleration\_astro} table (\citeads{2026dr4.reptE...4H}, Sect. 4.4.9; \citeads{DR4-DPACP-216}).
 There are a few differences, however, between these models and the NSD catalogue:
 \begin{enumerate}
 \item The light time propagation delay (Eq.~\ref{eq:delay}) is taken into account in the NSD parameters, while it is not included in the DR4 and NSS catalogues.
 This affects essentially the proper motion and acceleration vectors due to perspective.
 \item The \textsc{Hipparcos} $(\alpha, \delta)$ position is included in the astrometric fits, when available. While its effective weight is limited, it extends the time baseline, which is valuable for detecting long-term acceleration or jerk terms. 
 \item The definition of the position and proper motion is slightly different for the acceleration and jerk models: in the NSD, all the fitted astrometric parameters are defined precisely at the \textit{Gaia} DR4 reference epoch J2017.5.
 \item The parallax bias correction \citepads{DR4-DPACP-207} is included in the listed parallax value in the NSD catalogue, while it is not included in the ASA and NSS parallaxes.
 \end{enumerate}
A comparison of the astrometric parameters from the ASA, NSS, and NSD catalogues is presented in Fig.~\ref{fig:ASA_NSS_NSD}.
The level of agreement between ASA and NSD for the 333 stars they have in common (top line, first three plots from the left) is overall excellent for the parallax $\varpi$, good for the position $(\alpha,\delta)$, and relatively poor for the proper motion $(\mu_\alpha,\mu_\delta)$. The median differences are $0.4\sigma$, $1.2\sigma$ and $2.2\sigma$, respectively. The larger difference in proper motion is explained by the fact that a majority of stars (57\%) have an acceleration component with $S/N>3$. A small number of stars even exhibit a very large position and proper motion offset ($10\sigma$ or more), which can be attributed to components of binaries or multiple stars whose trajectories deviate significantly from the linear uniform astrometric model adopted in ASA. The parallax is a particularly robust signal in the astrometric fit, due to its very precise period of one year.
The comparison between the NSS and NSD catalogues (47 stars with jerk solutions) shows an excellent agreement for the parallaxes ($0.3\sigma$), but considerable differences in the positions ($9\sigma$).
These differences are explained by the different choices of displacement model parametrisation between the NSD and NSS catalogues.
In the NSS, the position and proper motion for acceleration or jerk models are mean values over the DR4 time interval (\citeads{2026dr4.reptE...4H}, Sect. 4.1.6; \citeads{1997yCat.1239....0E}, Vol. 1, Sect. 2.3.3). This choice of parameters decreases the correlation between the position/proper motions and the acceleration/jerk terms.
For the DR4, two epochs are chosen (J2016.0 and J2019.0) at which the acceleration term is exactly zero, while the jerk term is zero at epochs J2015.5, J2017.5, and J2019.5.
In the NSD, we chose to define the astrometric parameters so that they are precisely the values for the star on its sky trajectory at epoch J2017.5 (enabling the computation of the PMa; Sect.~\ref{sect:pma}), while this is not the case in the NSS. This comes at the cost of an increased correlation between parameters (the correlation matrix is provided in the NSD catalogue).
As a result, the median formal precision of the position and proper motion parameters of the jerk solutions is lower in the NSD ($12\,\mu$as and $13\,\mu$as\,a$^{-1}$, respectively) than in the NSS ($7.6\,\mu$as and $5.1\,\mu$as\,a$^{-1}$) for the stars in common between the two catalogues. The acceleration and jerk terms have a similar precision in both catalogues.

\subsection{Proxima Centauri \label{proxCen_individual}}

\begin{figure*}
     \centering
         \includegraphics[width=0.95\hsize,page=1]{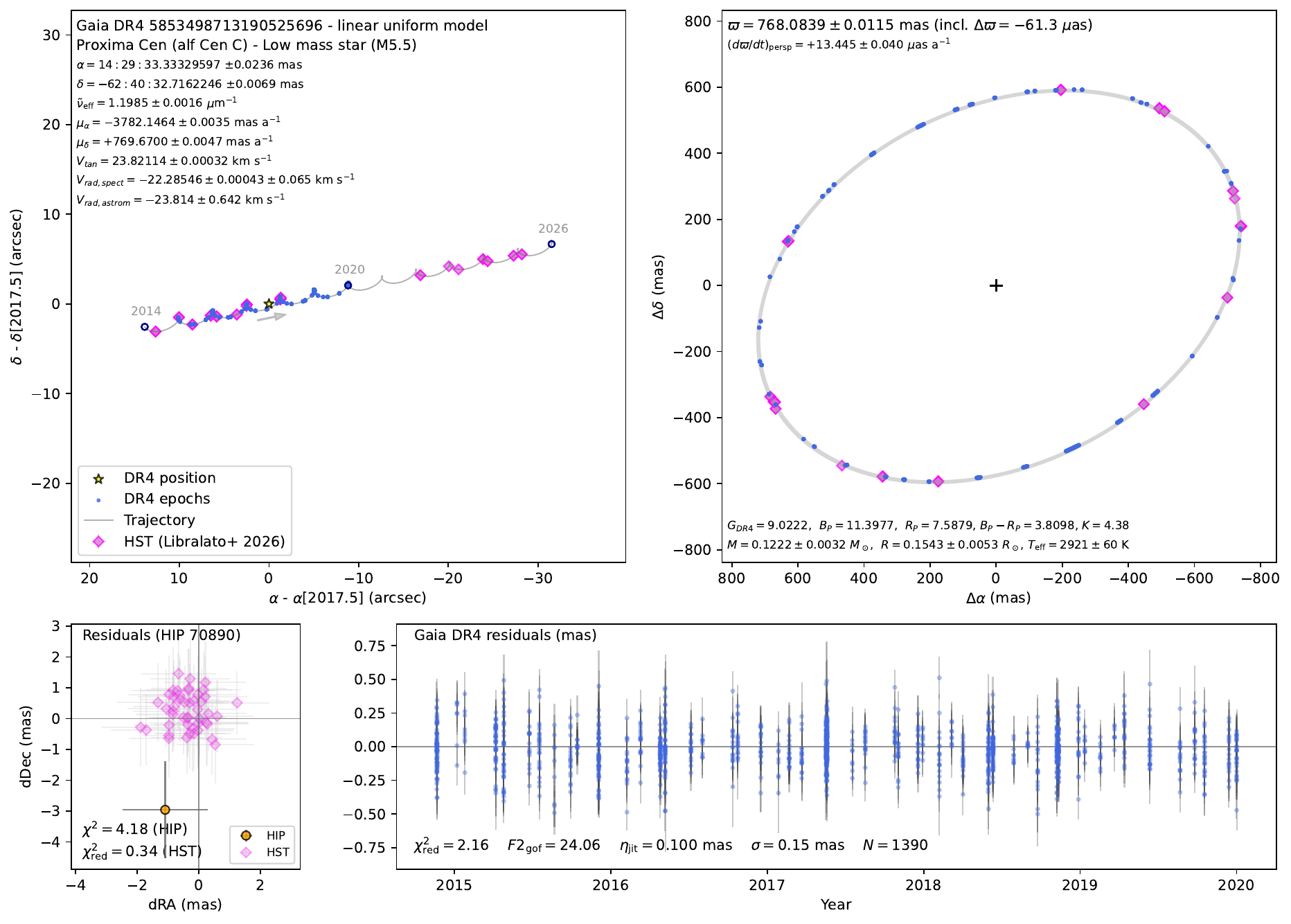}
     \caption{Linear uniform displacement model of Proxima. \textit{Top left:} Sky trajectory including the parallactic wobble (as seen from the Earth). The HST data by \citetads{2026A&A...706A.112L} are shown as pink diamonds. \textit{Top right:} Parallactic ellipse with the \textit{Gaia} and HST epochs. \textit{Bottom left:} \textsc{Hipparcos} and HST residuals compared to the linear uniform astrometric model prediction.  \textit{Bottom right:} Residuals of the \textit{Gaia} epoch astrometry. }\label{fig:ProximaLinHST}
\end{figure*}

\object{Proxima Centauri} (\object{GJ 551}, \object{HIP 70890}) is the closest star to the Sun, at a distance of 1.302\,pc (4.24 light-years).
This very-low-mass red dwarf discovered by \citetads{1915CiUO...30..235I} belongs to the $\alpha$\,Cen triple system \citepads{2017A&A...598L...7K}.
We specifically discuss the case of Proxima's exoplanet system in Sect.~\ref{proxcen_planets}.
High-precision differential astrometric observations of Proxima were obtained by \citetads{2026A&A...706A.112L} (hereafter L26) using the \textit{Hubble} Space Telescope (HST) WFC3/UVIS camera. The astrometric referencing of the position of Proxima was anchored to a network of field stars surrounding Proxima, whose positions are known from \textit{Gaia} DR3. The 47 HST measurements have a median accuracy of $\pm 1.2$\,mas in right ascension and declination. The best-fit linear uniform astrometric model for the combined dataset of \textit{Gaia} DR4 and L26 is presented in Fig.~\ref{fig:ProximaLinHST}.
There is excellent agreement between the L26 astrometric parameters and those we derived using a linear uniform astrometric model based solely on \textit{Gaia} DR4 data (Table~\ref{table:proxima_comparison}).
The positions from the combined fit \textit{Gaia}+HST have slightly larger error bars than those from \textit{Gaia} data alone.
This larger uncertainty is due to a shift of the mean HST position compared to \textit{Gaia} DR4 by $(\Delta \alpha, \Delta \delta) = (-0.36, +0.24)$\,mas.
The amplitude of this shift is small compared to the uncertainties of the individual measurements derived from the HST/WFC3 images, but it slightly increases the global $\chi^2_{\rm red}$ of the combined fit and the error bars.
The offset is visible in the bottom left panel of Fig.~\ref{fig:ProximaLinHST} as a shift of the data points relative to zero.
It is slightly reduced for the jerk displacement model to $(\Delta \alpha, \Delta \delta) = (-0.24, +0.22)$\,mas.
In the jerk model of Proxima, a tangential acceleration term is present at $S/N=3.8\sigma$, and a tangential jerk at $2.6\sigma$.
This model matches the \textsc{Hipparcos} position very well ($\chi^2_\mathrm{Hip} =0.1$) while the linear uniform or constant acceleration models give higher $\chi^2_\mathrm{Hip}$ values of 4.2 and 2.5, respectively. This may be an indication of the presence of a secondary object orbiting Proxima on a long-period orbit (Sect.~\ref{proxcen_planets}).

\begin{table*}
 \caption{Proxima's parameters from a linear uniform model based on \textit{Gaia} DR4 and the HST observations by \citetads{2026A&A...706A.112L}.}
 \label{table:proxima_comparison}
 \centering
 \small
  \begin{tabular}{llcccc}
  \hline
  \hline
         Parameter (J2016.0)  & Unit  & \textit{Gaia} DR4 only & Libralato et al. (2026) & $\Delta_\mathrm{L-G}$ ($\sigma$) & Combined fit \\ 
  \hline  \noalign{\smallskip}
Right ascension $\alpha$ & $\deg \pm \mathrm{mas}$ & $217.3923215549_{\pm 0.024}$ & $217.392321386_{-0.39}^{+0.42}$ & $-0.279\  (-0.72\sigma)$ & $217.3923215550_{\pm 0.033}$ \\
\noalign{\smallskip}
Declination $\delta$  & $\deg \pm \mathrm{mas}$ & $-62.676075128_{\pm 0.007}$ & $-62.676075116_{-0.19}^{+0.19}$ & $+0.044\  (+0.24\sigma)$ & $-62.676075128_{\pm 0.010}$ \\
\noalign{\smallskip}
Proper motion in RA $\mu_\alpha$  &mas\,a$^{-1}$ & $-3781.9886_{\pm 0.0036}$ & $-3782.041^{+0.045}_{-0.050}$ (a) & $-0.052\  (-1.05\sigma)$ & $-3781.9887_{\pm 0.0036}$ \\
\noalign{\smallskip}
Proper motion in Dec $\mu_\delta$  &mas\,a$^{-1}$ & $+769.4278_{\pm 0.0048}$ & $+769.401^{+0.048}_{-0.047}$ (a) & $-0.027\ (-0.57\sigma)$ & $+769.4283_{\pm 0.0047}$ \\
\noalign{\smallskip}
Parallax $\varpi$  & mas & $768.063_{\pm 0.012}$ & $768.37_{-0.16}^{+0.19}$ & $+0.309\ (+1.90\sigma)$ & $768.064_{\pm 0.012}$ \\
\noalign{\smallskip} \hline
\end{tabular}
\tablefoot{(a) The \citetads{2026A&A...706A.112L} proper motion components were corrected for the light time propagation delay.}
\end{table*}

\subsection{Barnard's star}

\begin{figure*}
     \centering
         \includegraphics[width=0.95\hsize,page=1]{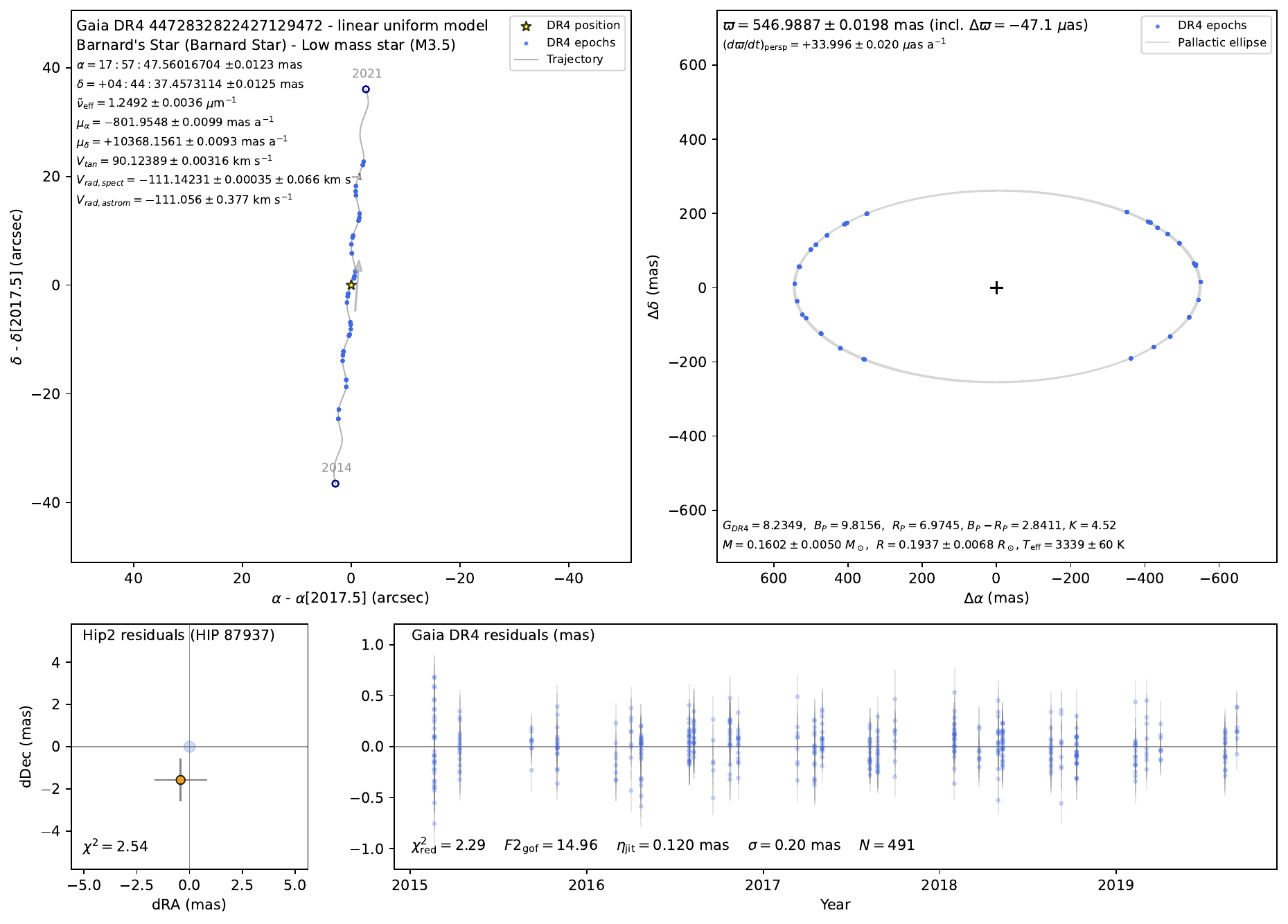}
     \caption{Same as Fig.~\ref{fig:ProximaLinHST} but for Barnard's star.}\label{fig:BarnardLin}
\end{figure*}

Barnard's star (\object{GJ 699}, \object{HIP 87937}) is the second nearest star to the Sun after the $\alpha$\,Cen system, and it exhibits the fastest known proper motion.
A linear uniform model gives a very good match to the DR4 epoch astrometry (Fig.~\ref{fig:BarnardLin}). This displacement model also reproduces the perspective acceleration ($\gamma_\mathrm{persp} = +4.54204 \pm 0.00017$\,m\,s$^{-1}$\,a$^{-1}$) that is well visible in the radial velocity time series (Fig.~\ref{fig:BarnardVel}).
No additional long-term radial acceleration is present at a level of $\pm 4.3$ cm\,s$^{-1}$\,a$^{-1}$.

\section{Spatially resolved stellar systems \label{sect:resolved}}

\subsection{Keplerian astrometric model}

To determine the orbit of the resolved binary stars, we adopted a Keplerian model based on the seven classical orbital elements:
\begin{itemize}
\item $a$: Angular semi-major axis, expressed in arcseconds.
\item $i$: Inclination. For $i$ between 0 and $90\deg$, the orbit is prograde (counter-clockwise on the sky), and for $90\deg < i < 180\deg$, the orbit is retrograde (clockwise on the sky).
\item $e$: Eccentricity; $e=0$ for a circular orbit.
\item $P$: Orbital period expressed in days.
\item $T_0$: Time of periastron passage, expressed as a Julian date.
\item $\Omega$: Longitude of the ascending node, between 0 and $360\deg$.
\item $\omega$: Argument of periastron, between 0 and $360\deg$.
\end{itemize}
These seven parameters uniquely define the separation vector $\vec{r}_{AB}$ between the two stars A and B at any given time $t$.
To these seven orbital parameters, we added the five parameters at \textit{Gaia}'s reference epoch corresponding to the linear uniform motion of the centre of mass $G$ of the system (Sect.~\ref{models}): the position $(\alpha_G, \delta_G)$, proper motion $(\mu_{\alpha,G}, \mu_{\delta,G})$, and parallax $\varpi_G$. The pseudocolour terms $\hat{\nu_A}$ and $\hat{\nu_B}$ are accounted for separately for each star A and B in the model, as their colour may differ significantly.
The positions of the two stars relative to the centre of mass $G$ are given by $\vec{r}_{GA} = (q-1)\,\vec{r}_{AB}$ and $\vec{r}_{GB} = q\,\vec{r}_{AB}$, where $q = m_A / (m_A + m_B)$ is the fractional mass of star $A$. We therefore added $q$ as the final parameter to the orbital model.
In practice, this approach is equivalent to fitting the mass of one of the two stars, as the total mass is a function of the period and semi-major axis according to Kepler's third law.
In summary, the orbital model for the two stars is defined by seven orbital elements, five barycentric astrometric parameters, two pseudocolours, and the mass ratio, for a total of 15 parameters.
Based on these parameters, the space positions (with respect to the Solar System barycentre) of the two stars $\vec{r_A}(t) = [\alpha_A, \delta_A, d_A](t)$ and $\vec{r_B}(t)$ are uniquely defined at any observing time. The derived mass ratio $q$ is completely model-independent.
The model along-scan offsets ($w_A$) that are compared to the \textit{Gaia} data at each observing epoch ($t$) are
\begin{equation}
\begin{split}
w_A(t) = \Delta\alpha_A(t) \sin(\theta) + \Delta\delta_A(t) \cos(\theta) + C_{w,A} (\nu_\mathrm{eff,A}-\hat{\nu_A}) \\
 + f_w\,\varpi_A(t)
\end{split}
,\end{equation}
with a similar expression for $w_B(t)$.
In our binary orbital model, the observed parallactic motion of stars A and B were used to jointly constrain the barycentre parallax $\varpi_G$.
Although we did not fit separately the individual parallaxes of the two stars, they were derived from their three-dimensional orbital motion around their barycentre.
Because of perspective effects, the observed parallactic motion may appear different for each individual star \citepads{2021AJ....162...12V}.
Note that this approach does not change the total number of fitted model parameters. The radial separation of the binaries of our sample is usually very small compared to their distance to the Sun, but for some long-period orbits the individual parallaxes of the two stars can be slightly different. For instance, the parallaxes of \object{GJ~412} from the individual jerk solutions are $\varpi_A = 203.981 \pm 0.013$\,mas and $\varpi_B = 203.956 \pm 0.011$\,mas, that is, a difference of $1.5\sigma$.
We accounted for the LTT delay to the barycentre rather than separately for the two stars. As for individual stars, this delay is included in the displacement models of the two stars. The differential delay may affect the apparent positions of the two stars if their distances to the observer are significantly different. However, this only becomes significant for extremely large radial separations, such as in the triple system of $\alpha$\,Cen and Proxima \citepads{2017A&A...598L...7K}.

For the hierarchical triple stellar systems of our sample that are organised as A(BC), we built the astrometric model following the same principle as for binaries. The secondary star of the binary model was simply replaced by the barycentre of the secondary binary BC, and a second Keplerian orbital model was added to predict the positions of stars B and C.
This approach therefore uses the Jacobi coordinates (expressed with respect to the coordinates of the barycentres), and we ignored the influence of the main component A on the orbital parameters of the secondary pair BC. We thus assumed that the orbital separation of BC is small with respect to that of A(BC).
Recent examples of this hierarchical approximate approach can be found in \citetads{2016Ap&SS.361...46D}, \citetads{2021A&A...654L...2L}, \citetads{2026A&A...709A.145M}, and \citetads{2026A&A...714A.247L}.
The total number of model parameters increases to 24: five astrometric parameters for the barycentre of ABC, three pseudocolour terms, seven orbital parameters for the A(BC) orbit, and seven parameters for the BC orbit, plus two mass ratios $q_1 = m_A/(m_A+m_B+m_C)$ and $q_2 = m_B/(m_B+m_C)$ for the A(BC) and BC orbits, respectively.
For any set of parameters and observing time, this model gives the positions of the three stars, from which the \textit{Gaia} along-scan offset values $w_A$, $w_B$, and $w_C$ are deduced and subsequently compared to the observations.
As for the individual star fits, we adopted a $\chi^2$ minimisation through the \texttt{scipy.optimize.leastsq} function.

For 32 out of the 60 binary systems that we considered and three out of the five resolved triple systems, we could not obtain satisfactory orbital solutions.
Approximately half of these binary systems include at least one additional component that is unresolved or partially resolved by \textit{Gaia} (e.g. \object{GJ~644}, \object{GJ~105}, \object{$\xi$~UMa}, \object{GJ~508}, \object{GJ~569}).
The computation of an orbital solution for such configurations remains possible, but it would require a specific methodology and ideally the inclusion of radial velocity time series, which is beyond the scope of the present work. A thorough discussion of the multiplicity of the 10\,pc sample is presented by \citetads{2026MNRAS.549ag838G}.
We also did not obtain orbital elements for the widely separated systems with extremely long orbital periods (e.g. \object{GJ~752}, \object{$\alpha$\,PsA~BC}, \object{GJ~745}, \object{GJ~283}, \object{GJ~442}, \object{20~Crt}). The astrometry of these systems is better described by an accelerated or jerk displacement model.
Conversely, we also did not derive orbital parameters for the tight systems that are only partially resolved by \textit{Gaia} (e.g. G~158-50, GJ~747).
We also did not obtain reliable orbital solutions for the triple systems \object{$\mu$~Her} \citepads{2026A&A...709A.145M} and \object{GJ~22}.
The latter is composed of two low mass red dwarfs Aa ($0.38~M_\odot$) and Ab ($0.14~M_\odot$) on a tight orbit (semi-major axis $a=0.5$\,arcsec) and a wider component B ($0.18~M_\odot$; $a=3.3$\,arcsec), which hosts a $15~M_\mathrm{Jup}$ brown dwarf candidate (\citeads{2008A&A...478..187D} and references therein). The complexity of this very interesting system requires a dedicated analysis.

The source identifiers, barycentric parallaxes, and photometric mass estimates of the binary systems for which we derived orbital solutions are listed in Table~\ref{table:bary}.
The best-fit orbital elements are listed in Table~\ref{table:orbits}. The corresponding tables for the two triple systems (\object{GJ 1245} and \object{BD-17 588}) are provided in Tables~\ref{table:bary_triples} and \ref{table:orbits_triples}.

\subsection{Luhman\,16 AB\label{sect:Luh16}}

\begin{figure*}
     \centering
         \includegraphics[width=\hsize]{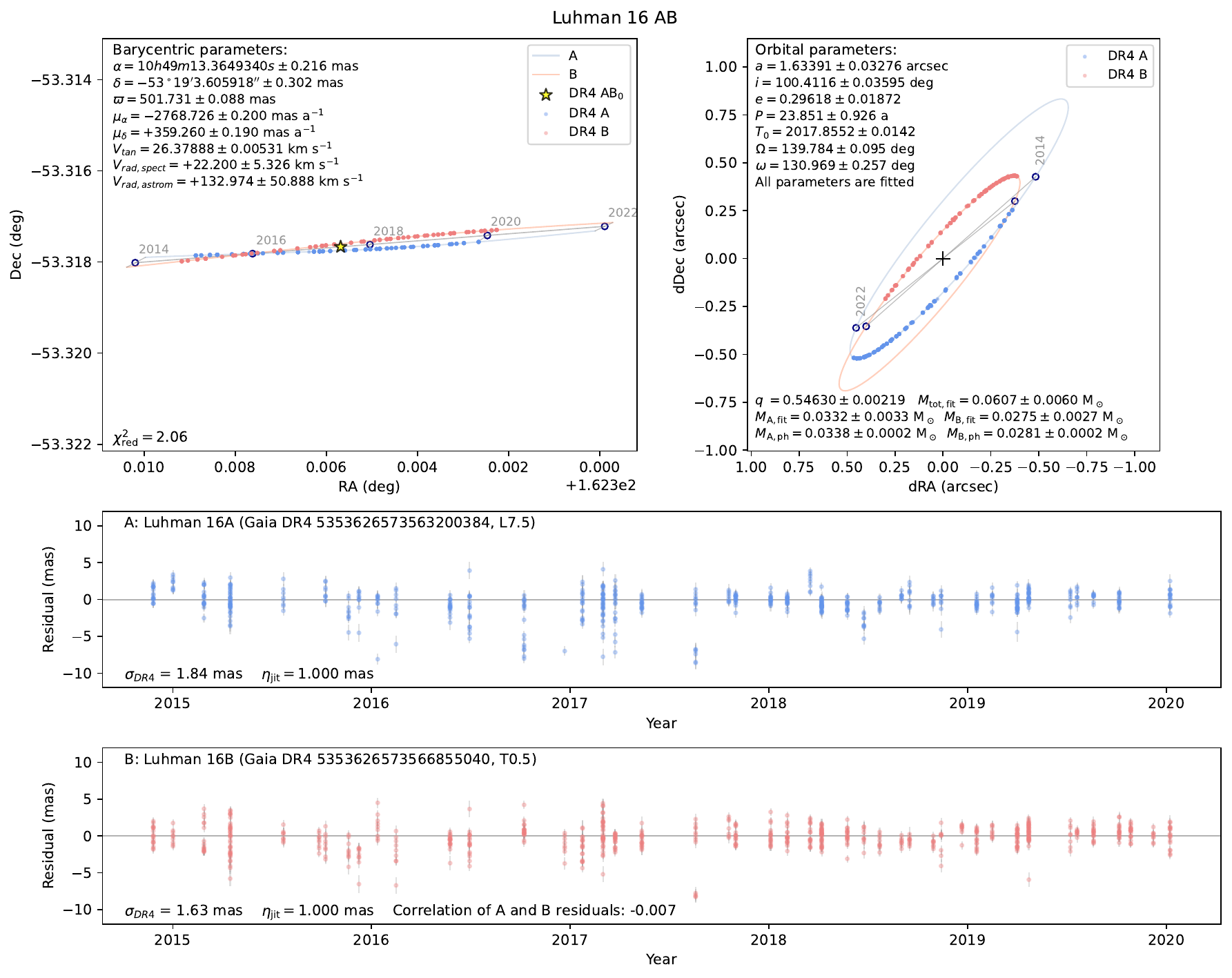}
     \caption{Astrometric model of the brown dwarf binary system Luhman 16 AB. \textit{Top left:} Sky trajectory of the pair represented as seen from the Solar System barycentre (i.e. without the parallactic wobble). \textit{Top right:} Orbital trajectories of A and B around their centre of mass. \textit{Bottom panels:} Residuals of the astrometric fit for the two sources.}\label{fig:Luh16}
\end{figure*}

\object{Luhman 16} AB, discovered in 2013 \citepads{2014ApJ...786L..18L}, is a nearby and well-studied brown dwarf system. Luhman 16A is an L7.5 brown dwarf, while Luhman 16B is a cooler T0.5 brown dwarf \citepads{2025MNRAS.539.1088I}.
Their changing brightness helps to study atmospheric weather and cloud patterns, including a detailed weather map of a brown dwarf \citepads{2014Natur.505..654C,2020ApJ...894...42M,2021ApJ...906...64A,2021ApJ...920..108H,2021ApJ...923..113M,2022ApJ...933..163P,2024ApJ...965..182F}.
A possible third companion with a mass lower than Neptune was proposed by \citetads{2014A&A...561L...4B} but has not been confirmed by subsequent studies (\citeads{2015MNRAS.453L.103S, 2017MNRAS.470.1140B, 2024AN....34530158B, 2025ApJ...992L..16H}).
In Fig.~\ref{fig:Luh16} we present the best-fit orbital model of this system. Despite the relative faintness of the two objects in the \textit{Gaia} $G$ band and their small angular separation of a few $0.1$\,arcsec, high-quality astrometric measurements have been collected by \textit{Gaia}.
The masses derived for the two brown dwarfs agree well with the predicted values.
The orbital parameters are generally in satisfactory agreement with previously published values \citepads{2017ApJ...846...97G, 2017A&A...606A..90L, 2017MNRAS.470.1140B, 2018A&A...618A.111L, 2024AN....34530158B} as well as with the \textit{Gaia} DR4 analysis by \citetads{DR4-DPACP-234}.

\subsection{GJ\,65 AB\label{sect:gj65}}

At a parallax of $\varpi = 370.771 \pm 0.011$\,mas, the low-mass system \object{GJ 65} AB (\object{Luyten 726-8} AB, \object{BL Cet}+\object{UV Cet}) is one of the closest binaries to the Sun. It is composed of two active late M-type red dwarfs with an orbital period of 26\,years \citepads{2016A&A...593A.127K}.
Its close orbit and the strong magnetic activity of the two stars make it an important target for studies of the fundamental parameters of low-mass stars and stellar flares.

GJ\,65 has been extensively observed by \citetads{2024A&A...685L...9G} using the GRAVITY beam combiner \citepads{2017A&A...602A..94G} of ESO's Very Large Telescope Interferometer (VLTI; \citeads{2014SPIE.9146E..0JM, 2018SPIE10701E..03W, 2020SPIE11446E..06H, 2022SPIE12183E..06H}).
The observations covered the period between 2017 and 2023, overlapping the \textit{Gaia} DR4 data acquisition window.\footnote{The GRAVITY astrometric measurements of GJ\,65 are publicly available from \url{https://doi.org/10.5281/zenodo.22101617}} Over this period, GRAVITY measured the relative position of the two stars to an accuracy of 50 to $80\,\mu$as, comparable to the \textit{Gaia} astrometric accuracy for one field-of-view transit.
From the residuals in differential astrometry of the orbital fit of the two-star system, a candidate planet was detected by \citetads{2024A&A...685L...9G} with an orbital period $P=136 \pm 1$\,days and a mass $M_2 = 36 \pm 7~M_\oplus$. As GRAVITY measured the differential position of stars A and B, there is however an ambiguity as to which of the two stars hosts the planet. 

\begin{figure*}
     \centering
         \includegraphics[width=\hsize]{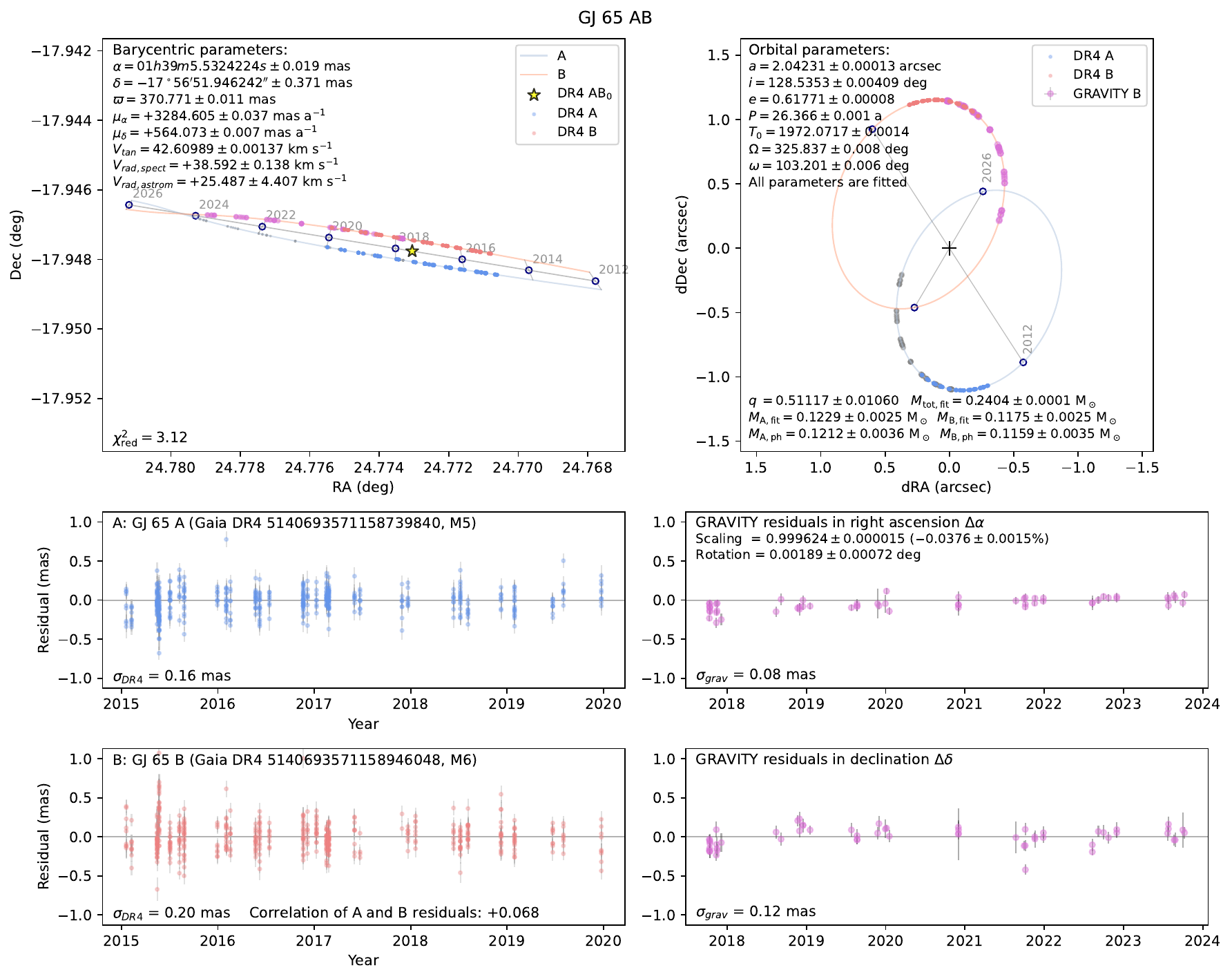}
     \caption{Astrometric model of the low-mass binary GJ\,65 AB. The \textit{Gaia} measurements are represented in blue (star A) and red (star B).
     The GRAVITY differential astrometry is shown in pink on the trajectory of star B, and the corresponding epochs are displayed in grey on the path of star A.
     \textit{Top left:} Sky trajectory of the GJ\,65 system.
     \textit{Bottom left panels:} Residuals of the \textit{Gaia} DR4 epoch astrometry with respect to the best-fit model.
     \textit{Top right:} Orbit of the pair, with the best-fit orbital parameters and the determined masses (the photometric mass estimates are also provided for comparison).
     The grey points represent the computed positions of A at the GRAVITY epochs.
     \textit{Bottom right panels:} Residuals of the GRAVITY differential AB astrometry in right ascension and declination (the vertical scale is the same as the \textit{Gaia} DR4 residuals).}
     \label{fig:GJ65_GRAVITY}
\end{figure*}

The result of the simultaneous fit of both GRAVITY differential astrometry and \textit{Gaia} DR4 epoch astrometry is presented in Fig.~\ref{fig:GJ65_GRAVITY}. Thanks to the better orbital phase coverage, the accuracy of all the derived orbital parameters is excellent.
We observed a slightly higher scatter of the residuals of GJ 65\,B ($0.20$\,mas) compared to A ($0.16$\,mas), which is a weak indication that star B could be the host of the planet candidate proposed by \citetads{2024A&A...685L...9G}. A discussion on possible exoplanet signatures in the \textit{Gaia} DR4 epoch astrometry of GJ\,65 can be found in \citetads{DR4-DPACP-292}.
There is a very good agreement between the determined masses of the two stars and the estimates from photometry, as well as independently determined values \citepads{DR4-DPACP-234,2024A&A...685L...9G}.
The agreement between the \textit{Gaia} DR4 and GRAVITY astrometry is overall very good. However, the introduction of a dimensional scaling factor as a free parameter in the fit is necessary to obtain a perfect match of the separation of the two stars. We obtained a small but significant scaling of $-0.0376 \pm 0.0015$\% of GRAVITY's angular separation compared to \textit{Gaia}. This difference possibly comes from an offset in the wavelength calibration of the GRAVITY spectrometer for these two very red objects.
We also detected a marginally significant offset in position angle with respect to \textit{Gaia} at a level of $+0.00189 \pm 0.00072$\,deg (from north to east).

\subsection{61\,Cyg AB \label{sect:61Cyg}}

\begin{figure*}
     \centering
         \includegraphics[width=1\hsize]{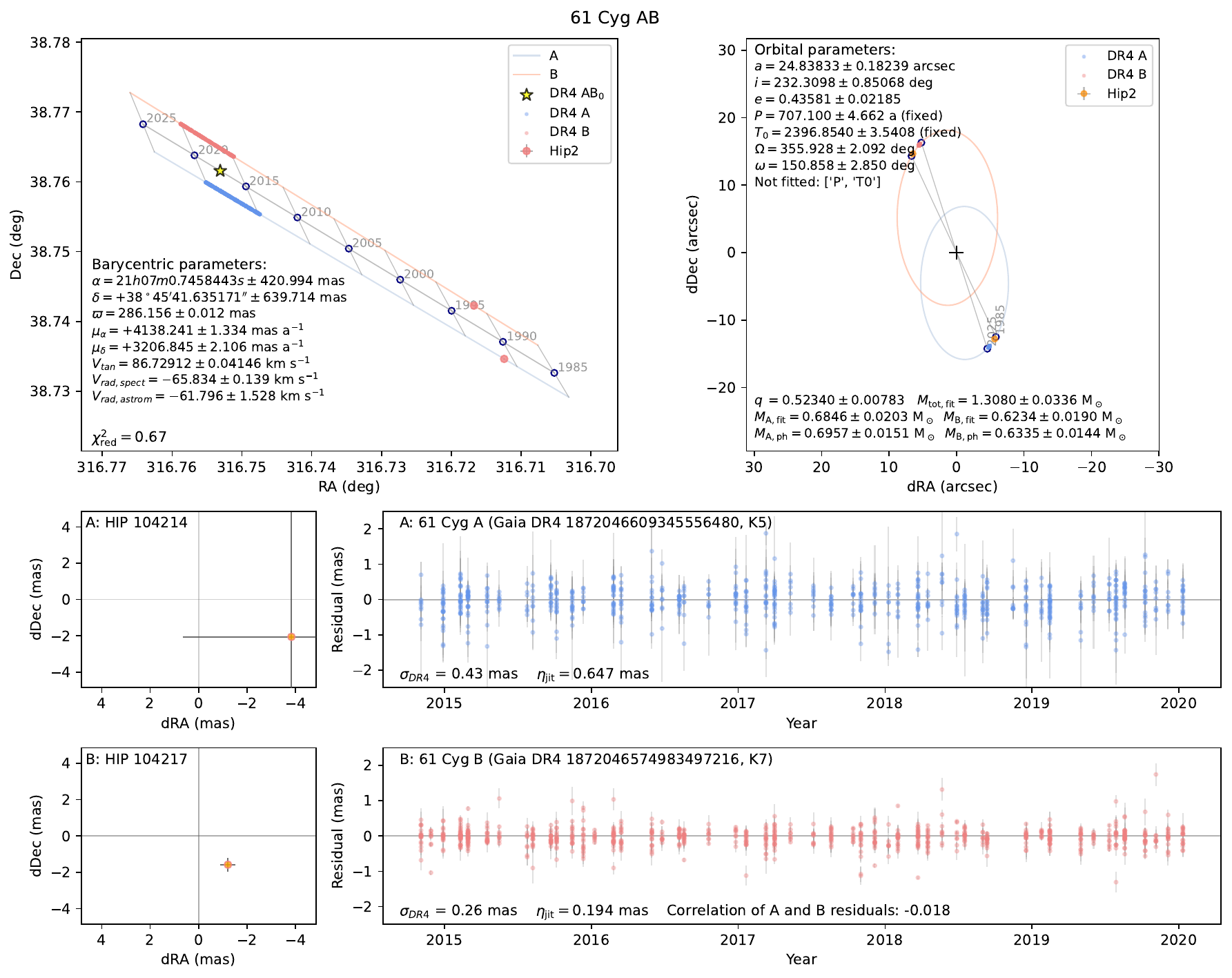}
     \caption{Same as Fig.~\ref{fig:Luh16} but for 61\,Cyg AB and with the addition of the \textsc{Hipparcos} residuals (shown in the bottom-left panels).}\label{fig:61Cyg}
\end{figure*}

\object{61 Cygni} AB (\object{GJ 820}, \object{HIP 104214}+\object{HIP 104217}) is a nearby binary system at a distance of 3.5\,pc.
It consists of two K-type main-sequence stars (K5V and K7V) in a wide orbit. Owing to its proximity and well-determined orbital properties with a long orbital period close to 700 years, 61 Cyg AB is an important benchmark system for studies of stellar evolution and binary dynamics.
We present in Fig.~\ref{fig:61Cyg} the binary displacement model adjusted to the \textit{Gaia} DR4 and \textsc{Hipparcos} astrometric data. The orbital period $P$ and epoch of periastron passage $T_0$ were fixed and taken from \citetads{2025AJ....170...52G} (these properties are also discussed in \citeads{2012A&A...546A..69M,2017Ap.....60..507S}).
We fixed these two parameters because we used only the DR4 epoch astrometry to constrain the orbital parameters (no other archival astrometric measurements or radial velocity time series).
It is therefore not possible to constrain the very long orbital period of the system and the epoch of periastron sufficiently well.
Thanks to the availability of \textsc{Hipparcos} positions for the two stars, this system is an example of the joint use of \textit{Gaia} DR4 and \textsc{Hipparcos} measurements for the characterisation of a binary system. The dynamically determined masses ($M_A = 0.68 \pm 0.02~M_\odot$ and $M_B = 0.62 \pm 0.02~M_\odot$) are in very good agreement with the photometric predictions.
A differential tangential velocity anomaly was identified by \citetads{2019A&A...623A..72K,2022A&A...657A...7K}, pointing to the possible presence of a massive exoplanet orbiting one of the two components at $\sim$10--20\,au. 
A residual offset is observed between the best-fit trajectory and the \textsc{Hipparcos} position of 61\,Cyg~B (bottom left panel in Fig.~\ref{fig:61Cyg}), which may be caused by an imprecise value of the period or epoch of periastron passage.
The larger dispersion of the residuals of the \textit{Gaia} epoch astrometry found for component A ($0.43$\,mas) compared to B ($0.26$\,mas) is a weak indication that star A could be the host of the putative exoplanet suspected from the tangential velocity anomaly.

\subsection{70\,Oph AB \label{sect:70Oph}}

\begin{figure*}
     \centering
         \includegraphics[width=1\hsize]{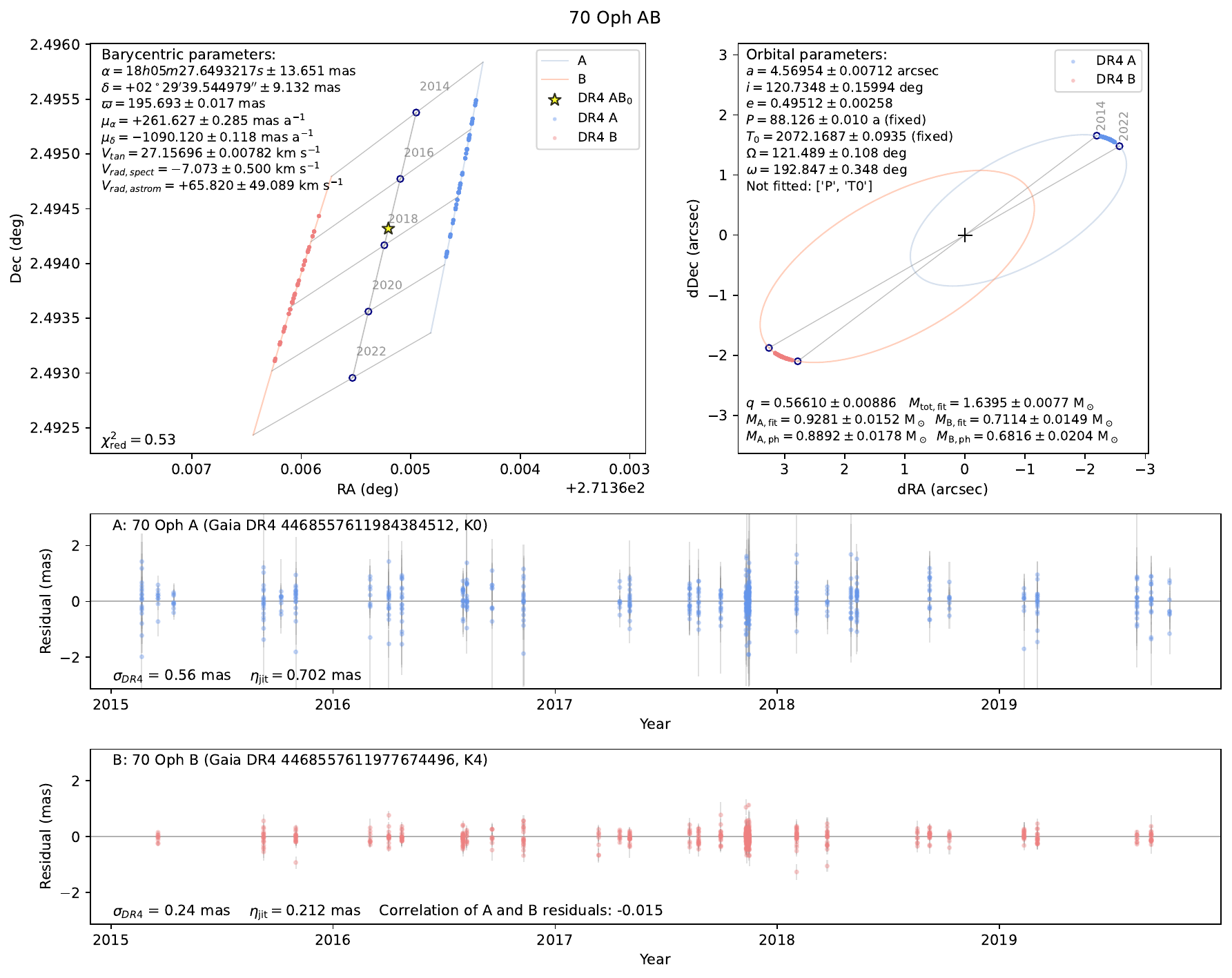}
     \caption{Same as Fig.~\ref{fig:Luh16} but for 70\,Oph AB.}\label{fig:70Oph}
\end{figure*}

The K-type binary 70 Ophiuchi AB (\object{GJ 702}, \object{HIP 88601}), which is located 5.1\,pc from the Sun, has recently been the subject of a detailed study by \citetads{2026ApJ..1009..199L} based on an extensive astrometric and radial velocity dataset. The result of our astrometric analysis of the system (without radial velocity time series) is presented in Fig.~\ref{fig:70Oph}. For this model fit, we adopted the period and epoch of periastron passage determined by \citetads{2026ApJ..1009..199L} as fixed parameters (with their associated uncertainties), as the orbital period is too long for the time baseline of \textit{Gaia} DR4 (\citeads{2019AstL...45...30I}). The orbital elements that we derived are generally in good agreement with the values by \citetads{2026ApJ..1009..199L}, although we obtained a slightly higher mass for component A (we found $M_A = 0.928 \pm 0.015~M_\odot$, vs. $M_A = 0.883 \pm 0.004~M_\odot$) and a slightly lower mass for B ($M_B = 0.711 \pm 0.015~M_\odot$, vs. $M_B = 0.732 \pm 0.003~M_\odot$). The parallax was estimated at $\varpi = 195.693 \pm 0.017$\,mas, in excellent agreement with the \citetads{2026ApJ..1009..199L} value of $\varpi = 195.56 \pm 0.19$\,mas.

\subsection{GJ\,1245  B(AC) \label{sect:gj1245}}

\begin{figure*}
     \centering
         \includegraphics[width=1\hsize]{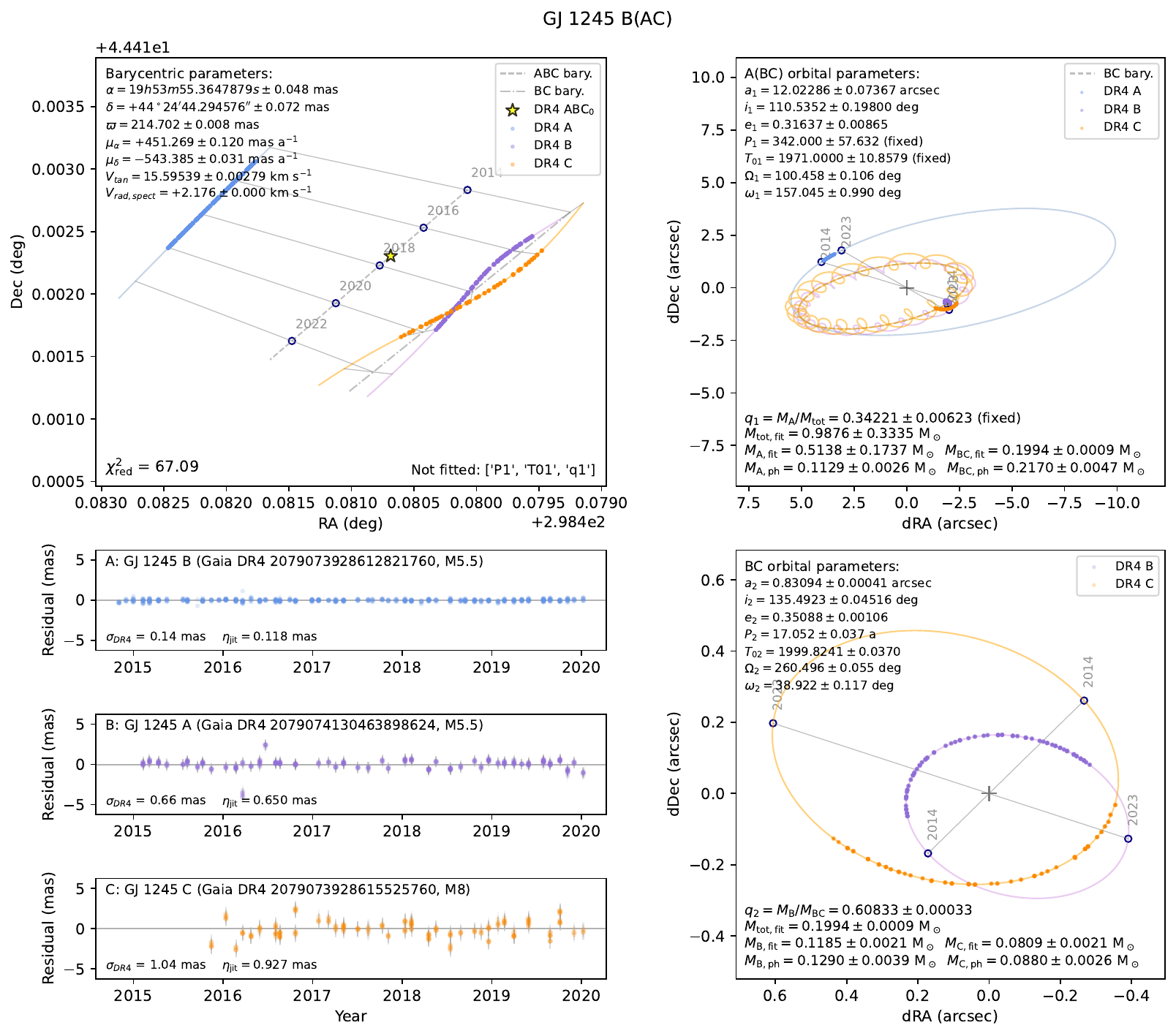}
     \caption{Astrometric model of the low-mass triple system GJ 1245 B(AC). \textit{Top left:} Sky trajectory of the system (as observed from the Solar System barycentre).
     \textit{Bottom left:} Residuals of the epoch astrometry with respect to the best-fit model.
     \textit{Top right:} Orbit of component GJ 1245 B and the GJ 1245 AC pair. \textit{Bottom right:} Orbit of components GJ 1245 A and C.}
     \label{fig:GJ1245}
\end{figure*}

\object{GJ 1245} comprises three very-low-mass M dwarfs with spectral types between M5.5 and M9 \citepads{2026MNRAS.549ag838G}. Its orbital model is presented in Fig.~\ref{fig:GJ1245}.
Because of the long period of the B(AC) orbit ($P_1 \approx 340$\,a), the \textit{Gaia} time window is too short to constrain $P_1$, $T_{01}$, and the mass ratio $q_1$ of B and (AC).
For this reason, we fixed $q_1$ using the photometric mass estimates, and we adopted the period and time of periastron from \citetads{2026MNRAS.549ag838G}, with uncertainties set to the mean of their asymmetric error bars.
The other parameters are well constrained and the masses derived for components B and C are accurate and close to the predicted values from photometry. The orbital parameters and masses of the AC system are in very good agreement with the values determined by \citetads{2021AJ....161..172D} from HST astrometry (\citeads{2024ApJS..271...55K}).

\section{Photocentric orbital motion and exoplanets\label{sect:exoplanets}}

\subsection{Photocentric orbital model\label{sect:photmodel}}

In the case of an isolated star (that is, not part of a resolved binary or multiple stellar system), the presence of an orbiting companion is detectable as a periodic deviation of its space motion from a linear uniform trajectory.
Similarly, for binary stellar systems, the signature of an S-type planet (orbiting one of the two stars) is detectable as a deviation from the two-body orbital trajectory of its parent star.
Here, we present the results of fitting a linear uniform barycentric displacement model on top of which a circular Keplerian orbit is superimposed.
This model was applied to the sources in the 10\,pc sample that are not known to be members of binary or triple systems.
 We also studied Proxima, as its large separation from $\alpha$\,Cen results in a very weak gravitational perturbation that does not significantly affect its space trajectory.
When available, we included in the fit the \textsc{Hipparcos} position, which helps in constraining the long-term proper motion.
The presented selection of candidates is not intended to be exhaustive, but to showcase the application of the DR4 epoch astrometry to the search for exoplanet companions (the selection criteria that we applied are described hereafter).
We chose not to include time series of spectroscopic radial velocity measurements in the model fitting, focusing only on the analysis of the \textit{Gaia} astrometry time series.
A study of exoplanet candidates including radial velocities is presented in another \textit{Gaia} DR4 paper \citepads{DR4-DPACP-293}, and the dedicated \textit{Gaia} processing pipeline for exoplanets is presented by \citetads{DR4-DPACP-223}.

The inclusion of the acceleration and especially jerk parameters in the barycentric displacement model underlying the Keplerian orbit can absorb part of the companion-induced wobble of the photocentre.
Conversely, this relation between the orbital motion and the jerk indicates that the signature of long-period planets orbiting single stars is detectable in this parameter, which is an efficient indicator of the presence of a substellar companion. However, in resolved binary stellar systems, the jerk induced by the stellar companion usually dominates, making this quantity unreliable for detecting additional low-mass companions.
For a circular orbit, the orbital period can be roughly deduced from the ratio $P = 2\pi \gamma / J$, with $\gamma$ the total acceleration and $J$ the jerk.
From the \textit{Gaia} data alone, we do not have access to the radial component of $\gamma$ and $J$. However, we can already obtain an approximation of the orbital period by considering the tangential quantities derived from the astrometry.

Based on the photocentric orbit model, we searched for periodic signals using the following two-step approach. First we computed a periodogram by fitting a circular orbit superimposed on a linear uniform displacement model for a grid of test periods between 10 and 10\,000 days. The upper limit of this range was set to approximately five times the duration of the \textit{Gaia} DR4 time window (2005\,days), in order to cover the detectable orbital periods with a sufficient margin \citepads{2026arXiv261106915Y}. For a median star of our sample with a mass of $0.3~M_\odot$ and a distance of 8\,pc, a hot Jupiter on a 10-days orbit induces an astrometric wobble with a semi-amplitude of only $25\,\mu$as. We therefore considered that 10\,days is a lower limit for our purely astrometric exoplanet search, although shorter period companions are in principle detectable if their mass is sufficiently high.
Apart from the pseudocolour and reference position that were fixed to their pre-determined values and the eccentricity set to zero, the other astrometric and orbital parameters were all adjusted simultaneously.
Second, starting from the parameters for which the $\chi^2$ was the lowest in the periodogram, we conducted a more refined astrometric fit of a circular orbit. All parameters (astrometric and orbital) were adjusted, apart from the pseudocolour.

We chose to limit our model fitting to circular orbits, as the eccentricity $e$, the argument of periastron $\omega$, and the time of periastron passage $T_0$ are poorly constrained for some of the low-amplitude candidates, and we preferred to apply the same approach to all stars.
As we are considering a circular orbit, $\omega$ is defined here as the mean argument of latitude relative to the ascending node at the reference \textit{Gaia} epoch (J2017.5).
This choice may result in biases in the determined parameters if the true orbits have high eccentricity. The solutions presented in the present work are not intended to be final, but rather to provide a starting point for more refined analyses that include additional astrometric data and time series of radial velocity measurements.

From the periodogram, we determined the contrast between the maximum $\chi^2_\mathrm{max}$ value and its value $\chi^2(P)$ for a given orbital period $P$:
\begin{equation}\label{eq:cchi2}
C_{\chi^2}(P) = \frac{\chi^2_\mathrm{max}}{\chi^2(P)} - 1.
\end{equation}
In practice, the estimate of $\chi^2_\mathrm{max}$ is noisy, and we adopted instead the 95th percentile value. If $C_{\chi^2}(P)> 2\%$, then the peak is considered potentially significant.
We dedined this $2\%$ threshold empirically based on the standard deviation of $C_{\chi^2}(P)$ for the 201 stars of the 10-pc sample with no known stellar companion. We determined that their median `periodogram background noise' is $\sigma(C_{\chi^2}) = 0.38\%$. The chosen 2\% threshold therefore corresponds to a peak emerging at least $5\sigma$ above this background. 
We also considered as an additional indicator the $S/N$ ratio of the main peak in the periodogram, defined as the ratio of the peak height to the standard deviation of the periodogram.
A minimum $S/N$ of 3 is required to consider the peak as potentially significant.

We subsequently examined the periodograms and residuals of each candidate, rejecting those for which the periodogram peak corresponded to a peak in the \textit{Gaia} DR4 window function.
We also flagged as dubious the stars whose periods are between 310 and 410\,days, a range where the parallactic ellipse may affect the fitted photocentric orbit.
This crosstalk may occur if there is an asymmetry in the image measured by \textit{Gaia}.
Such an effect has been observed through a comparison of the AGIS and NSS solutions, as detailed by \citetads{2026gdr4.reptE..11A} (their Fig. 11.9).
This crosstalk may be induced by the difficulty of calibrating the core saturation for such very bright stars ($G < 6$), or the presence of a partially resolved secondary star elongating the image on \textit{Gaia}'s detectors.
The short distance of the stars of the 10-pc sample limits the possible perturbation by partially resolved pairs with an orbital period close to one year, as the angular resolution of \textit{Gaia} can separately measure each component  (e.g. Fig.~\ref{fig:Luh16}) down to 1--2\,au separations at 10\,pc. This perturbation, however, is not excluded in certain cases.
The presence of core saturation is most probable for five very bright stars ($\tau$\,Ceti, $\delta$\,Pav, $\beta$\,Hyi, Tabit, and Rana) for which we found photocentric periods close to one year.
As an additional indication, we observed specifically for these stars a high degree of correlation between the parallax and the orbital semi-major axis.
The photocentric orbital parameters for these five stars are flagged as `spurious' at the end of Table~\ref{table:photorbits}.

Although we interpret the detected astrometric photocentre displacement in terms of exoplanetary companions in what follows, we emphasize that alternative interpretations are possible. In particular, we did not simultaneously fit the radial velocity time series, which would provide important complementary evidence regarding the origin of the periodicity of the detected wobble.
We also included only a single orbital perturbation in the fitted model, which may cause biases in the determined parameters for multiple exoplanet systems.

\subsection{Proxima Centauri \label{proxcen_planets}}

\begin{figure*}
     \centering
         \includegraphics[width=0.9\hsize,page=5]{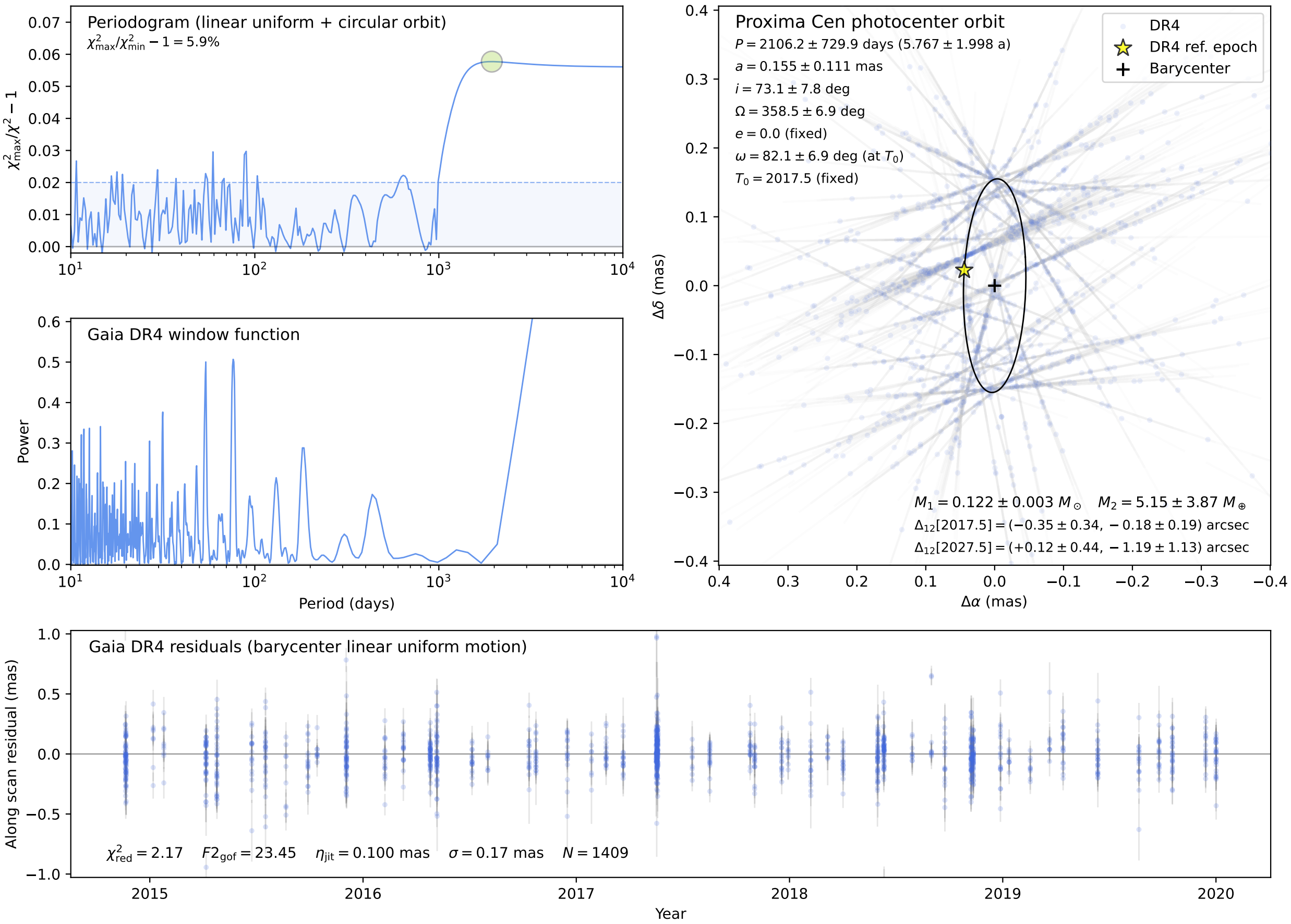}
     \caption{Photocentric orbital model of Proxima. \textit{Top-left panel:} Periodogram of the $\chi^2$ contrast for a circular face-on orbital fit. \textit{Centre-left panel:} Window function of the epoch astrometry. \textit{Top-right panel:} Best-fit model of a circular orbit of the photocentre. The star symbol marks its position at epoch J2017.5. \textit{Bottom panel:} Residuals of the epoch astrometry with respect to the best-fit model. }
     \label{fig:Proxima_photocenter}
\end{figure*}

We detected a periodic signal in the photocentric motion of Proxima (\object{GJ 551}, \object{HIP 70890}) with a period of $P=2106 \pm 730$\,days ($5.8 \pm 2.0$\,a). Figure~\ref{fig:Proxima_photocenter} shows the initial periodogram to search for the period, the best-fit circular orbit, and the epoch astrometry residuals. We found an intermediate inclination of $i=73 \pm 8$\,deg. The semi-amplitude of the orbital signal is $a=155 \pm 111$\,$\mu$as, which translates into a mass for the orbiting secondary of $M_2 = 5.2 \pm 3.9~M_\oplus$.
The best-fit orbital parameters are listed in Table~\ref{table:photorbits}, in which the orbit is always assumed to be circular ($e=0$).
An analysis of Proxima's astrometry for exoplanet detection based on a different method and including radial velocities is presented by \citetads{DR4-DPACP-292}. This study also identifies  a long-term perturbation of the sky trajectory of Proxima. Their `RvConstrained' orbital solution gives a semi-major axis $a=161^{+27}_{-11}\,\mu$as, orbital inclination $i=70 \pm 2\,\deg$, and companion mass $M_2 \approx 6~M_\oplus$ which are in good agreement with the present work. Their solution including radial velocities has an eccentricity $e=0.5 \pm 0.3$.

Proxima is a flare star \citepads{2018ApJ...855L...2M, 2018ApJ...860L..30H, 2022ApJ...938..103H} with potentially large flaring amplitudes in the visible. Considering its angular diameter of $\theta \sim 1$\,mas \citepads{2003A&A...397L...5S, 2009A&A...505..205D, 2026AJ....172..332A}, we investigated whether the flares could affect the position of the photocentre when a bright and compact magnetic eruption occurs. We searched for a correlation between the amplitude of the astrometric residuals of \textit{Gaia}'s epoch astrometry with respect to the linear uniform model and the epoch photometry measured by \textit{Gaia} in the $G$ band. We did not find any such correlation, and we conclude that the flares do not significantly affect the position of the photocentre of Proxima.
A dust ring was observed by \citetads{2017ApJ...850L...6A} using ALMA at a position angle of $\sim 140\,\deg$ and an inclination of $\sim 45\,\deg$. However, this dust ring candidate detection was attributed by \citetads{2018ApJ...855L...2M} to a strong flare that explains the observations without the need for circumstellar dust. \citetads{Chittidi_2026} also conclude that no dust emission is detected with ALMA around Proxima.

\begin{figure}
     \includegraphics[width=\hsize]{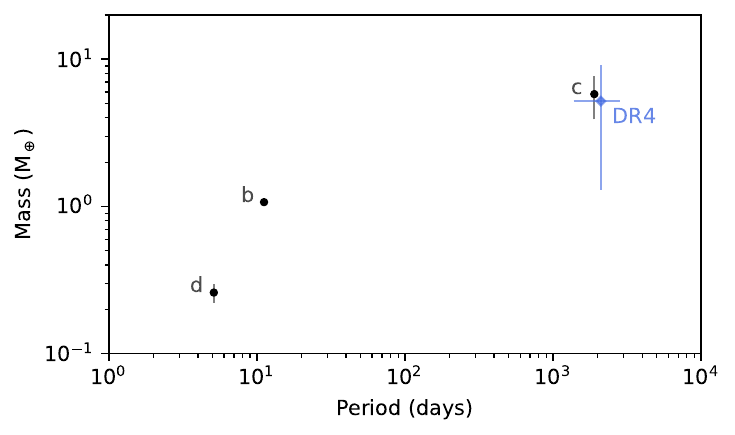}
     \caption{Planetary system of Proxima with the confirmed planets b and d, the candidate planet c, and the candidate from the present work (marked as DR4).}
     \label{fig:Proxima_system}
\end{figure}

The inclination of the rotation axis of Proxima to the line of sight was found to be $i_\mathrm{rot} = 47 \pm 7$\,deg by \citetads{2021MNRAS.500.1844K} from spectropolarimetry and Zeeman-Doppler imaging. This inclination is within $2.4\sigma$ of the value of $i=73 \pm 8$\,deg that we derived for the candidate companion's orbital plane.
Proxima has two well-established planets discovered using the radial velocity technique: Proxima b \citepads{2016Natur.536..437A} and d \citepads{2022A&A...658A.115F}.
The expected semi-amplitude of the astrometric wobble induced by Proxima b on its parent star is below $1\,\mu$as, which is too small to be detected by \textit{Gaia}. This amplitude is even smaller for Proxima d.
A third candidate exoplanet, Proxima c, was proposed by \citetads{2020SciA....6.7467D} with a longer period of $P=5.21^{+0.26}_{-0.22}$\,a and a mass of $M_2 = 5.8 \pm 1.9~M_\oplus$.
These two parameters are in good agreement with the ones determined astrometrically in the present work within their error bars (Fig.~\ref{fig:Proxima_system}).
Proxima c, however, was not confirmed by radial velocity measurements by \citetads{2022AJ....164...84A}, and the signal was attributed to a systematic effect in the radial velocity extraction method. \citetads{2020A&A...639A..77S} also did not confirm the radial velocity signal at a period of 5.2\,a from measurements in the near-infrared with the NIRPS spectrograph.
The HST/WFC3 astrometry by \citetads{2026A&A...706A.112L} led to an upper limit of $M_2 = 3.4^{+5.2}_{-3.4}~M_\oplus$.
Before that, from a series of astrometric observations with the HST Fine Guidance Sensor (FGS), \citetads{1999AJ....118.1086B} had established for Proxima~c an upper limit of $0.8~M_\mathrm{Jup}$ up to an orbital period of 1000\,days.
\citetads{2020A&A...635L..14K} attempted to constrain the orbit of Proxima~c using the \textsc{Hipparcos}-\textit{Gaia} DR3 proper motion anomaly approach, based on the orbital period from \citetads{2020SciA....6.7467D}.
\citetads{2020RNAAS...4...46B} used HST/FGS astrometry to derive a semi-amplitude of $a=0.5 \pm 0.1$\,mas, resulting in a planet mass of $M_2 = 18 \pm 5~M_\oplus$.
Direct imaging searches for planetary companions of Proxima have not resulted in any confirmed detection to date (e.g. \citeads{2017MNRAS.466L.118M, 2020A&A...638A.120G}).
As a side note, Proxima is gravitationally bound to $\alpha$\,Cen~AB \citepads{1917MNRAS..77..650V, 2006AJ....132.1995W, 2009A&A...507..251C, 2017A&A...598L...7K} but the corresponding acceleration $(\gamma_\alpha, \gamma_\delta, \gamma_\mathrm{rad}) = [+1.28, +1.94, +1.40] \times 10^{-3}$\,m\,s$^{-1}$\,a$^{-1}$ from the AB pair is very weak and negligible compared to the \textit{Gaia}-measured tangential acceleration.
Proxima's orbit also has an extremely long period, which makes it equivalent in practice to a constant acceleration. It could eventually provide a valuable test of Newtonian gravity in the very-weak-field regime \citepads{2011Ap&SS.333..419B, 2018MNRAS.480.2660B} although \textit{Gaia}'s accuracy is not yet sufficient ($\sim 0.02$\,m\,s$^{-1}$\,a$^{-1}$).

The present analysis of \textit{Gaia} DR4 epoch astrometry resulted in the tentative detection of an astrometric orbital motion of Proxima with a period of $5.8 \pm 2.0$\,a. If real and interpreted as the signature of a planet, the observed signal would imply a planet mass of $5.2 \pm 3.9~M_\oplus$. These parameters are compatible with the candidate planet Proxima c presented by \citetads{2020SciA....6.7467D}.

\subsection{$\epsilon$ Eridani\label{epseri_planet}}

\begin{figure*}
     \centering
         \includegraphics[width=0.9\hsize,page=5]{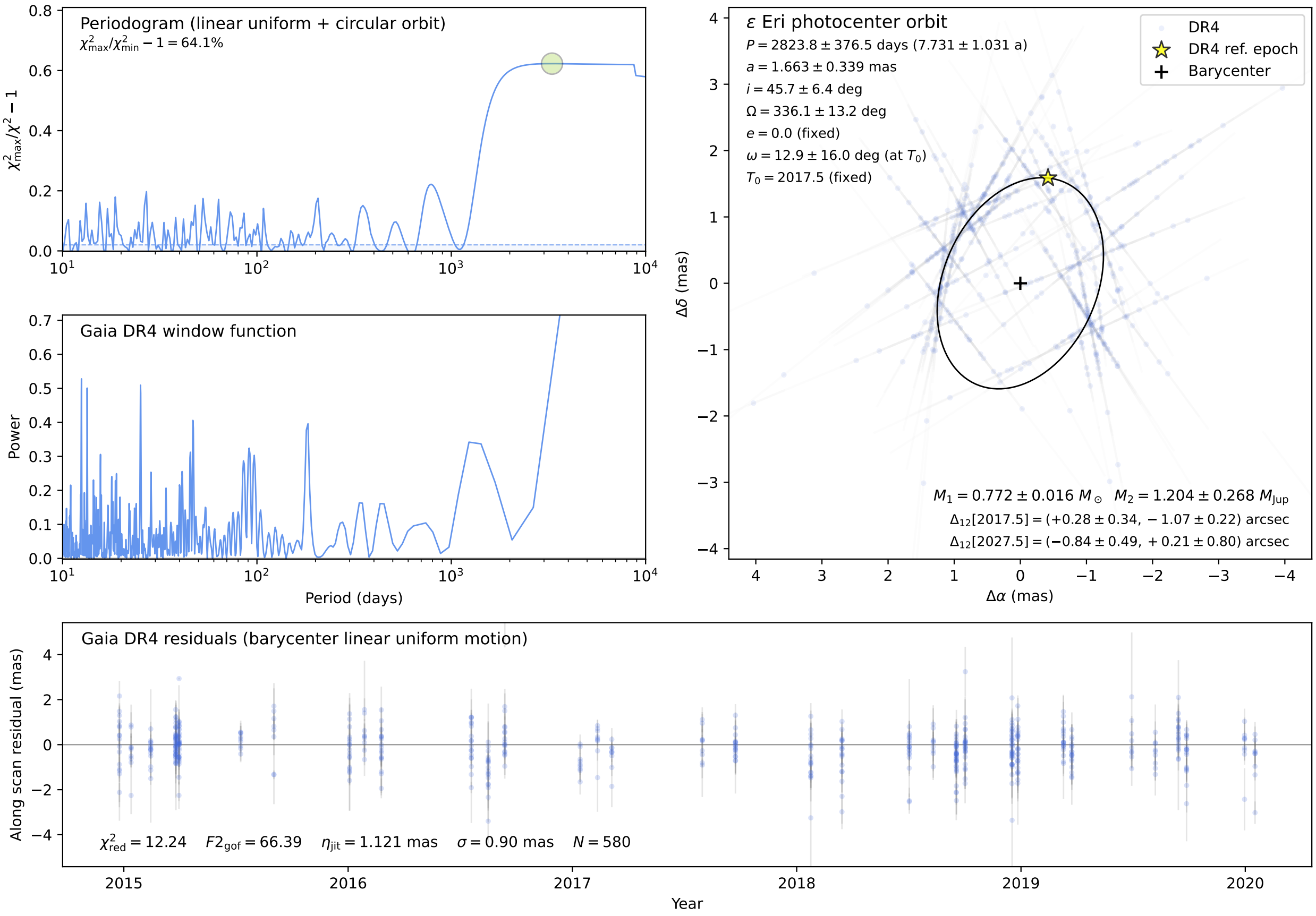}
     \caption{Photocentric orbital model of $\epsilon$~Eridani. The panels are the same as in Fig.~\ref{fig:Proxima_photocenter}.}
     \label{fig:EpsEri_photocenter}
\end{figure*}

The photocentric orbit detected in the astrometry of $\epsilon$~Eri (\object{GJ~144}, \object{HIP~16537}) has a large semi-amplitude of $a=1.66 \pm 0.34$\,mas superimposed on the linear uniform astrometric model.
Such an amplitude is detected with a high $S/N$ ratio in the \textit{Gaia} epoch astrometry (Fig.~\ref{fig:EpsEri_photocenter}).
For $\epsilon$~Eri, we implemented a specific process for the photocentric orbital fit. The imperfect calibration of core saturation for extremely bright stars results in a crosstalk between the photocentric orbital parameters and the parallactic wobble (Sect.~\ref{sect:photmodel}). We observed this effect in the five very bright stars listed at the end of Table~\ref{table:photorbits}. It is not so extreme in $\epsilon$~Eri thanks to the long period of the candidate planet compared to the one-year parallactic wobble.
However, when leaving all astrometric parameters free in the fit, the saturation bias results in an unrealistic parallax value and strong biases on the orbital parameters ($P$ and $a$ in particular). To tackle this problem, we fixed the parallax in the orbital fit to its value determined from the linear uniform motion without photocentric orbit. $\epsilon$~Eri is the only star of our sample for which we adopted this approach, due to its extreme brightness.
The best-fit period of $P=2820 \pm 380$\,days ($7.7 \pm 1.0$\,a) is longer than the \textit{Gaia} DR4 time window (5.5\,a).
A significant fraction of this orbital signal can be represented by an acceleration, and a jerk model can reproduce it even more closely.
We obtained an orbital  inclination of $i=46\pm6$\,deg, a longitude of ascending node $\Omega = 336 \pm 13$\,deg, and an estimated planet mass of $M_2 = 1.20 \pm 0.27~M_\mathrm{Jup}$. The orbital parameters are listed in Table~\ref{table:photorbits}.

A long-period radial velocity signal was conclusively identified for the first time in $\epsilon$~Eri by \citetads{2000ApJ...544L.145H}, with a period of almost seven years. Combining datasets from multiple radial velocity spectrometers and constraints from direct imaging searches, \citetads{1538-3881-157-1-33} derived an orbital period of $7.37 \pm 0.07$\,a, a deprojected planet mass of $0.78^{+0.38}_{-0.12}~M_\mathrm{Jup}$, and a low eccentricity of $e=0.07^{+0.07}_{-0.06}$ compatible with a circular orbit.
Our orbital period and planet mass are in good agreement with these values.
\citetads{2026AJ....172..292L} estimated a mass of $0.91 \pm 0.06~M_\mathrm{Jup}$ for $\epsilon$~Eri b, only $1\sigma$ lower than our astrometric estimate, and an orbital inclination of $i=42 \pm 4$\,deg, which is in excellent agreement with our value.
\citetads{2025AJ....170..301T} obtained a mass of $1.00 \pm 0.10~M_\mathrm{Jup}$, in good agreement with our astrometric estimate, and a near-circular orbit.
The orbital period of $2650 \pm 50$\,days ($7.26 \pm 0.14$\,a) determined by \citetads{2022AJ....163...19R} from radial velocities is also in agreement with our estimate within $1\sigma$.

The first attempt to identify the astrometric signature of a planet orbiting $\epsilon$~Eri was presented by \citetads{1974AJ.....79..491V}. From a combination of radial velocities and HST/FGS astrometry, \citetads{2022RNAAS...6...45B} constrained the orbit of the photocentre of $\epsilon$~Eri to $P=2775\pm7$\,days ($7.60 \pm 0.02$\,a), with a semi-amplitude of $a=1.16 \pm 0.16$\,mas, an eccentricity of $e=0.16 \pm 0.01$, and an inclination of $i=45\pm 8$\,deg. The period, semi-major axis, and inclination are overall in good agreement with our values.
No planetary companion of $\epsilon$~Eri has been detected to date from direct imaging (e.g. \citeads{2021A&A...652A.121P, 2024A&A...687A..74T,2025AJ....170..229L}).
A large debris disk is known around $\epsilon$~Eri (e.g. \citeads{1998ApJ...506L.133G, 2005ApJ...619L.187G, 2023MNRAS.521.6180B, 2026RAA....26e5022B}) whose inclination is $i_\mathrm{ring} = 34 \pm 2$\,deg with respect to the plane of the sky \citepads{1538-3881-157-1-33}.
This is a difference of only $-1.7\sigma$ compared to our determination of the planet's orbital plane inclination.
The position angle of the major axis of the ring was measured at $356 \pm 3$\,deg by \citetads{2017MNRAS.469.3200B}, which is within $1.5\sigma$ of the value of $\Omega$.
Despite some differences in the details, we can conclude that the \textit{Gaia} DR4 data show credible signs of $\epsilon$~Eri's planet.

\subsection{GJ\,832\label{gj832_planet}}

\begin{figure*}
     \centering
         \includegraphics[width=0.9\hsize,page=5]{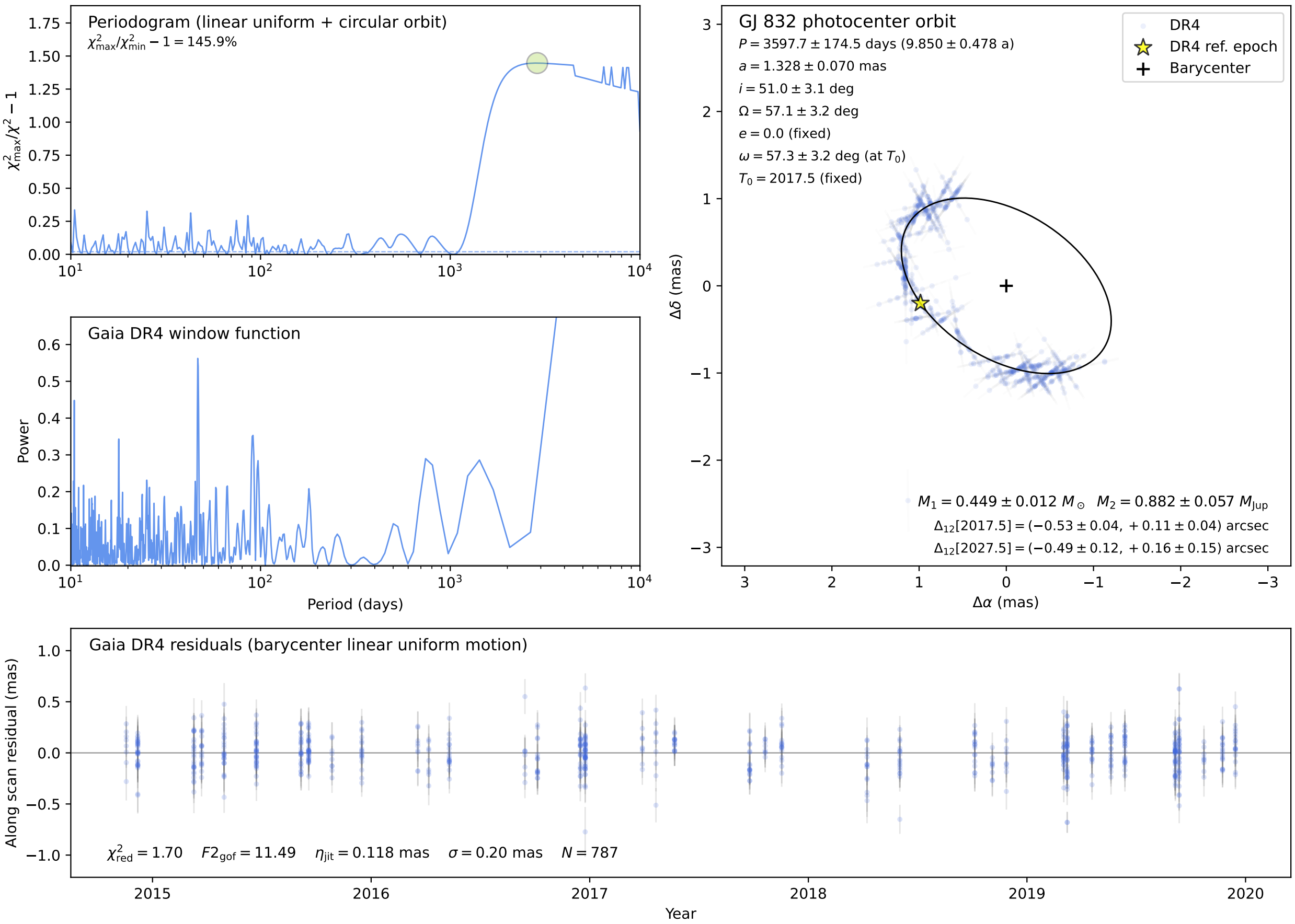}
     \caption{Photocentric orbital model of GJ\,832. The panels are the same as in Fig.~\ref{fig:Proxima_photocenter}.}
     \label{fig:GJ832_photocenter}
\end{figure*}

The photocentric orbital signal that we detected in GJ\,832 is shown in Fig.~\ref{fig:GJ832_photocenter}.
It corresponds to the expected signature of a giant planet with a mass of $M_2 = 0.882 \pm 0.057~M_\mathrm{Jup}$ on a $P = 3600 \pm 170$~days ($9.85 \pm 0.48$\,a) orbit.
While this period is almost twice as long as the \textit{Gaia} DR4 time window, the orbital parameters are determined accurately thanks to the large amplitude of the astrometric wobble ($a=1.38 \pm 0.07$\,mas). The extended coverage that will be offered by \textit{Gaia} DR5 will result in a further improvement of the orbital parameters.

\object{GJ\,832} is known to host a Jupiter-like planet (\object{GJ\,832\,b}) discovered by \citetads{2009ApJ...690..743B}. Another super-Earth planet was proposed from radial velocities by \citetads{2014ApJ...791..114W}, but subsequently refuted by \citetads{2022A&A...664A..64G} as the signal is most likely caused by the star's rotation and activity.
The spectroscopic orbital parameters of the giant planet b were determined by \citetads{2022A&A...664A..64G} and \citetads{2024A&A...690A.234L}, the latter obtaining a projected mass of $M_2 \sin i = 0.777 \pm 0.032~M_\mathrm{Jup}$ and an orbital period of $P = 3808^{+111}_{-95}$\,days.
The estimated eccentricity is low at $e=0.036^{+0.030}_{-0.023}$ in accord with our circular orbit hypothesis.
The spectroscopic orbital period is in agreement with the \textit{Gaia}-based determination within $1.0\sigma$.
Considering the orbital inclination of $i=51.0 \pm 3.1$\,deg that we determined, the spectroscopic deprojected mass is $M_2 = 1.000 \pm 0.060~M_\mathrm{Jup}$.
This is within $1.4\sigma$ of our purely astrometric mass estimate. From this convergence of independent mass and period estimates, we conclude that the orbital signal present in \textit{Gaia}'s epoch astrometry is most likely the signature of the Jupiter-mass planet GJ 832 b.

\subsection{Other stars with exoplanet candidates \label{other_planets}}

\begin{figure}
     \includegraphics[width=\hsize]{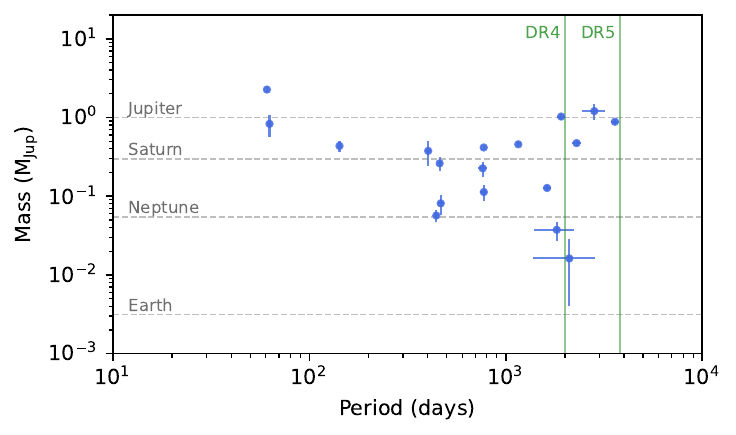}
     \caption{Diagram of the masses and orbital periods of the 18 candidate planetary companions.
     The durations of the \textit{Gaia} DR4 and DR5 measurement windows are shown as vertical green lines.}
     \label{fig:exoplanet_overview}
\end{figure}

We list in Table~\ref{table:photorbits} the photocentric orbital parameters and candidate companion masses for the 18 single stars with a significant signature of orbital motion.
This sample comprises candidate companions with masses from $5.2\,M_\oplus$ to $2.3~M_\mathrm{Jup}$ and orbital periods between $60$ and $3600$\,days.
The host stars are M-type red dwarfs, with the exception of a K2V dwarf (\object{$\epsilon$~Eri}) and a DQ8-type cool white dwarf (\object{EGGR 41}).
\citetads{2026AJ....171...18L} predicted a high false-positive rate of $\sim 50\%$ for M-dwarf planets, due to contamination by nearly equal-mass binaries.
For the 10-pc sample, this problem is mitigated by the fact that \textit{Gaia} can partially resolve individual stellar components down to an angular separation of $\sim 0.1$\,arcsec (1\,au at 10\,pc).
Equal brightness binaries are therefore more likely to have a detectable signature in the \textit{Gaia} data \citepads{DR4-DPACP-295, 2024A&A...688A...1C}.
We list separately in Table~\ref{table:photorbits} four stars that exhibit a long-term perturbation of their space trajectory compatible with a long-period orbit, but for which the parameters are poorly constrained.
Their determination will strongly benefit from the longer time baseline provided by the upcoming \textit{Gaia} DR5.
In order to present examples of false positives, we also list the five very bright stars that produce a spurious one-year period signal that we attribute to core saturation of their images on \textit{Gaia}'s detectors (Sect.~\ref{sect:photmodel}).
An overview of the orbital periods and masses of the robustly detected planetary mass candidates is shown in Fig.~\ref{fig:exoplanet_overview}.

\begin{figure}
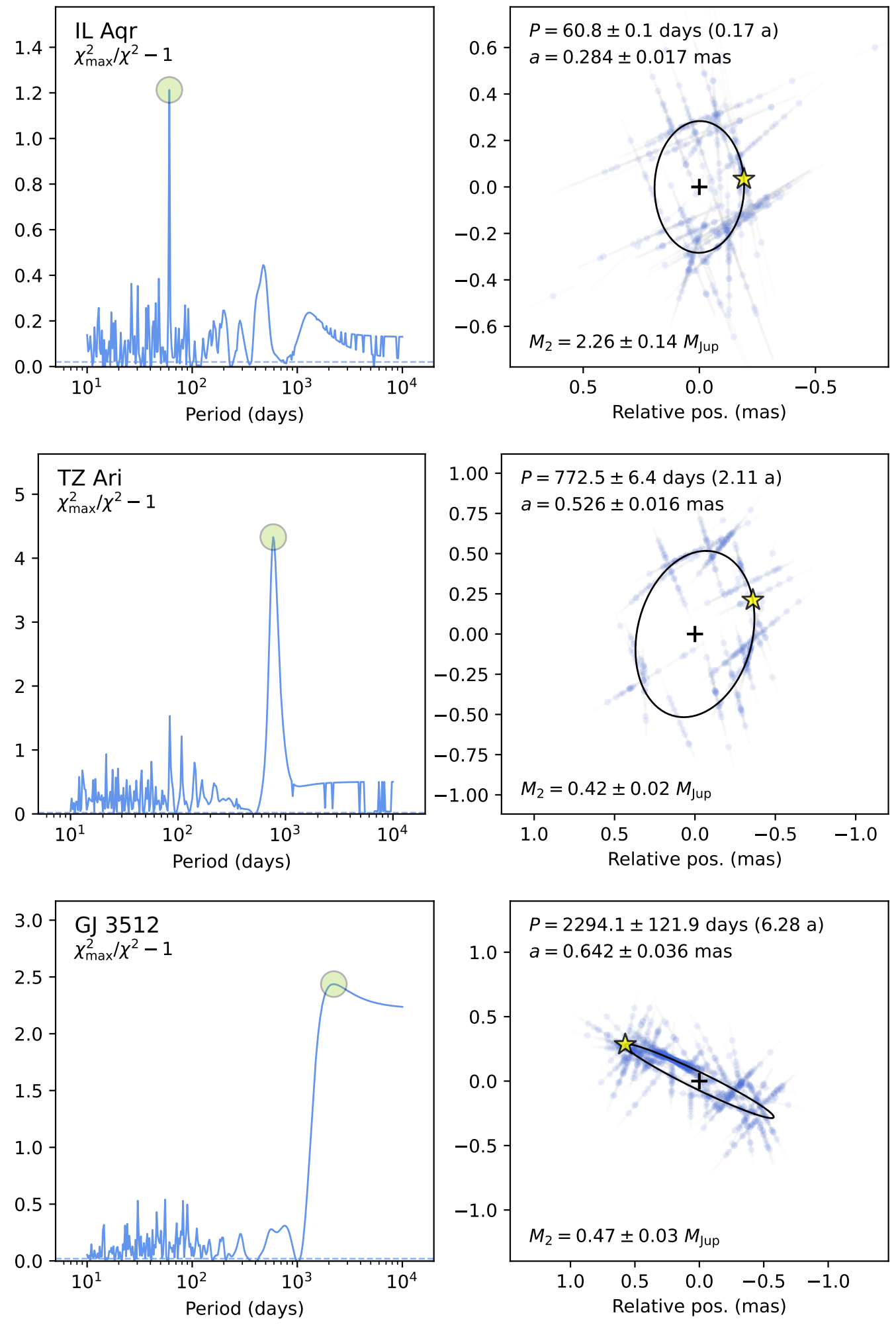

     \centering
  \includegraphics[width=\hsize,page=2]{figures/045_IL_Aqr_planet.pdf}
  \includegraphics[width=\hsize,page=2]{figures/037_GJ_9066_planet.pdf}
  \includegraphics[width=\hsize,page=2]{figures/290_GJ_3512_planet.pdf}
     \caption{Photocentric orbits of selected single stars in the 10\,pc sample ordered by increasing orbital period from top to bottom.
     For each star, the left panel shows the periodogram of the $\chi^2$ contrast, and the right panel shows the best-fit orbit. The star symbol indicates the position of the photocentre at J2017.5.}\label{fig:exoplanets}
\end{figure}

As an illustration of the diversity of the observed orbital signatures, we present in Fig.~\ref{fig:exoplanets} three examples of periodograms and best-fit orbital trajectories.
We recognise the signatures of \object{GJ 876 b} (top panel; $P=61$\,days; \citeads{1998ApJ...505L.147M, 1998A&A...338L..67D}),
the Saturn-mass planet \object{TZ Ari b} (second panel from top; $P=771$\,days; \citeads{2022A&A...663A..48Q}),
and \object{GJ 3512 c} (third panel from top; $P=2300$\,days; \citeads{2025A&A...700A.242M}).

The objective of the present work is to demonstrate the extraordinary potential of \textit{Gaia} DR4 epoch astrometry for the identification of exoplanet signatures.
But our study is subject to certain limitations: we considered only a small sample of targets and did not incorporate additional data sources, such as time series of high-precision radial velocities.
A range of approaches to analyse the \textit{Gaia} DR4 data in conjunction with external data are presented, for instance, in \citetads{DR4-DPACP-223}, \cite{DR4-DPACP-248}, \citetads{DR4-DPACP-256}, and \citetads{DR4-DPACP-293, DR4-DPACP-292}.
Moreover, powerful orbital modelling tools capable of fitting the \textit{Gaia} astrometry together with complementary data are already available, such as \texttt{Orbitize!} \citepads{2020AJ....159...89B}, \texttt{Orvara} \citepads{2021AJ....162..186B},  \texttt{kepmodel} \citepads{2022A&A...667A.172D}, \texttt{Binarys} \citepads{2023A&A...672A..82L}, \texttt{Octofitter} \citepads{2023AJ....166..164T}, \texttt{kima} \citepads{2026A&A...714A.288B}, or \texttt{ExoPlanetLab} \citepads{2026arXiv261113770H}.
The diversity of the fitting methods implemented in these tools will enable a robust and efficient analysis of the \textit{Gaia} epoch astrometry for exoplanet detection.

\subsection{Effect of light travel time and radial velocity}

\begin{figure}
     \centering
\includegraphics[width=\hsize]{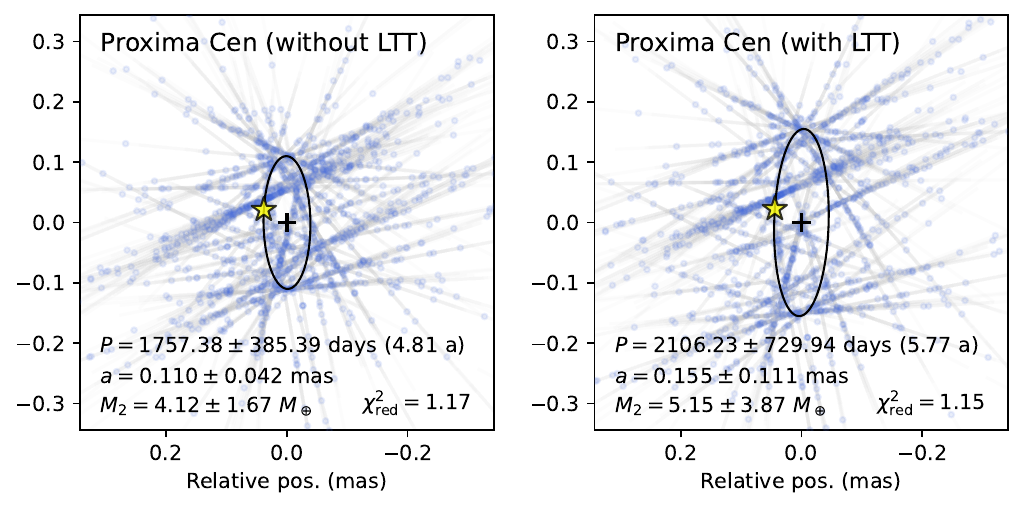}
\includegraphics[width=\hsize]{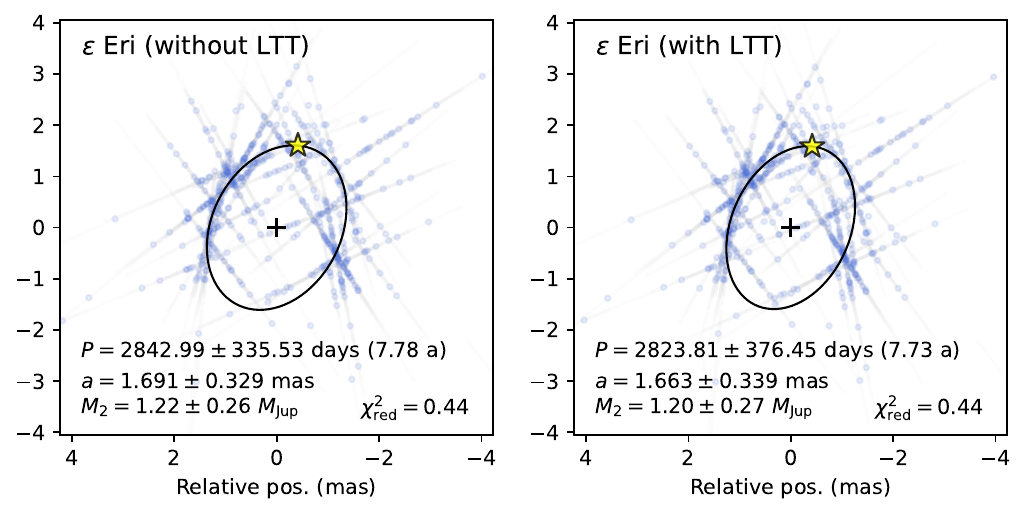}
\includegraphics[width=\hsize]{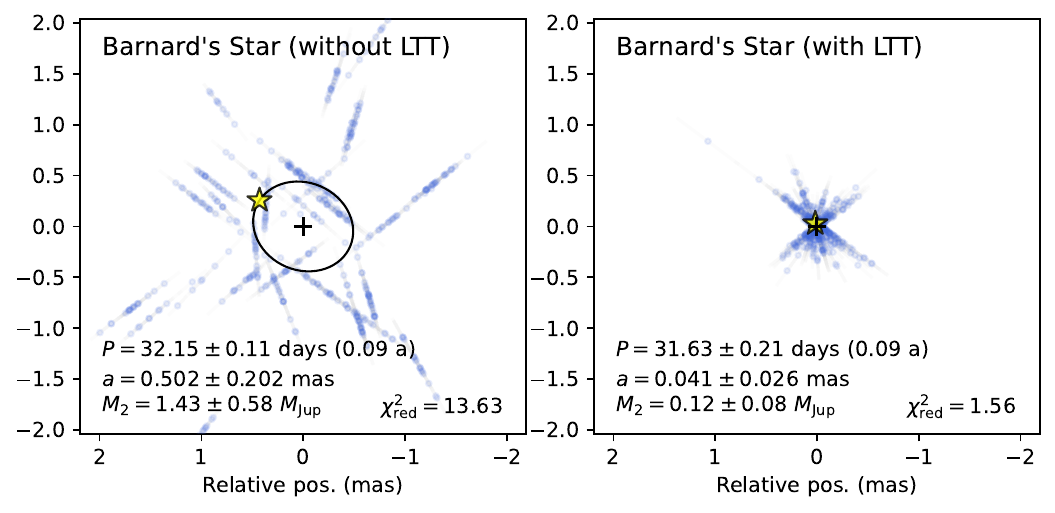}
     \caption{Impact of the LTT on the photocentric orbits determined using a linear uniform model. }\label{fig:noLTT}
\end{figure}

For the nearest stars, the LTT affects the apparent sky trajectory.
We systematically took into account the LTT in the present work, and we discuss here its effect on the measurement of a low-amplitude photocentric orbital signal.
The influence of the LTT effect is presented in Fig.~\ref{fig:noLTT} for two stars with exoplanet candidates (Proxima and $\epsilon$~Eri) and a star that does not exhibit a significant signature of photocentric orbit (Barnard's star).
For the two sources with an orbital signature, the effect of omitting LTT on the orbital parameters ranges from negligible ($\epsilon$~Eri) to large (Proxima).
Barnard's star is an interesting case as it does not exhibit a significant signature of orbital motion when the LTT effect is included in the computation. However, owing to its very fast proper motion and high radial velocity, the effect of LTT is exacerbated in this source, and omitting the LTT creates strong residuals (Fig.~\ref{fig:noLTT}, bottom left panel). 
It should be noted, however, that considering a baseline astrometric model with acceleration (instead of a linear uniform motion) would to some extent compensate for the effect of LTT and may result in less biased photocentric orbital parameters.
On the other hand, an accelerated model could potentially absorb part of the orbital motion of the photocentre, in particular along the direction of proper motion, biasing the derived elements.

Similarly to the LTT effect, adopting a zero radial velocity for a nearby star with a high true radial velocity component may also result in an incorrect reproduction of the perspective acceleration by the model. The resulting residuals of the epoch astrometry with respect to the model may mimic the astrometric signature of a long-period orbiting exoplanet. However, such an effect would be noticeable mainly for the nearest stars, for which accurate spectroscopic radial velocity measurements are available. So, in practice, we do not expect such a radial velocity bias to be present in our analysis.

\section{Conclusion\label{sect:conclusion}}

Leveraging the epoch astrometry data of \textit{Gaia} DR4, we were able to determine accurate dynamical parameters for most of the nearest individual stars and a significant number of multiple systems within 10\,pc from the Sun.
Our analysis began with a description of the sample selection and the data sources, and this was followed by illustrative examples of individual sources that demonstrate the precision of the astrometric solutions. We investigated the astrometric radial velocities and compared the astrometric parameters with those available in the NSS \texttt{acceleration\_astro} and \texttt{all\_source\_astrometry} catalogues while highlighting the consistency and improvements achieved.
Special attention was given to resolved stellar systems, with detailed applications to binary and triple systems. Furthermore, we explored photocentric orbital motion as a powerful tool for identifying exoplanetary companions and characterising their orbital parameters.
Overall, our results demonstrate the exceptional capability of \textit{Gaia} DR4 epoch astrometry to provide high-accuracy dynamical information, offering unprecedented insights into stellar kinematics, multiplicity, and exoplanets of our nearest stellar neighbours. \textit{Gaia} DR5, which will be based on 10.5 years of observations, will further increase these capabilities inherent in \textit{Gaia} epoch astrometry data.

\section*{Data availability}
The \textit{Gaia} Nearest Stars Dynamics (NSD) catalogue of astrometric parameters for individual stars (whose content is described in Table~\ref{table:dataformat}) is available from the \textit{Gaia} archive hosted at ESA.
A set of figures similar to Figs.~\ref{fig:BarnardVel}, \ref{fig:BarnardLin}, and \ref{fig:Proxima_system} is available for each individual star at \url{https://doi.org/10.5281/zenodo.23489011}.
They display the astrometric fit results and residuals for the linear uniform, accelerated, and jerk displacement models and the radial velocity time series. For the 201 single stars, the figures also contain the photocentric periodograms and orbital elements based on the linear uniform model. Figures similar to Figs.~\ref{fig:Luh16} and \ref{fig:GJ1245} illustrating the orbital fits of 28 binary systems and two triple systems are also available at the same address along with Tables~\ref{table:bary_triples} and \ref{table:bary} in machine-readable formats. An extended version of Table \ref{table:photorbits} is also provided for the 201 single stars, including additional fields such as the predicted relative positions of the exoplanet candidates with respect to their parent stars at epochs 2017.5 and 2027.5 (upper right panel of Fig.~\ref{fig:Proxima_photocenter}).

\begin{acknowledgements}
We thank Dr Yiting Li for kindly sharing with us astrometric and radial velocity data of 70 Oph, and Dr Nadège Meunier for fruitful discussions on the convective blueshift of the Sun.
We thank the referee, Dr Sarah Blunt, for valuable insights that resulted in improvements to this article.
This work presents results from the European Space Agency (ESA) space mission {\it Gaia}. {\it Gaia} data are being processed by the {\it Gaia} Data Processing and Analysis Consortium (DPAC). Funding for the DPAC is provided by national institutions, in particular the institutions participating in the {\it Gaia} Multilateral Agreement (MLA). The {\it Gaia} mission website is \url{https://www.cosmos.esa.int/gaia}. The {\it Gaia} archive website is \url{https://archives.esac.esa.int/gaia}. The detailed list of acknowledgements for the {\it Gaia} mission and data processing can be found in \citetads{DR4-DPACP-297} and at \url{https://gea.esac.esa.int/archive/documentation/GDR4/Miscellaneous/sec_acknowl}. Instructions for how to acknowledge the use of {\it Gaia} data are given at \url{https://www.cosmos.esa.int/web/gaia-users/credits}.
This publication makes use of The Data \& Analysis Center for Exoplanets (DACE), which is a facility based at the University of Geneva (CH) dedicated to extrasolar planet data visualisation, exchange, and analysis. DACE is a platform of the Swiss National Centre of Competence in Research (NCCR) PlanetS, federating the Swiss expertise in exoplanet research. The DACE platform is available at \url{https://dace.unige.ch}.
The research leading to these results has received funding from the European Research Council (ERC) under the European Union's Horizon 2020 research and innovation programme (project UniverScale, grant agreement 951549).
This research has made use of Astropy available at \url{http://www.astropy.org/}, a community-developed core Python package for astronomy \citepads{2013A&A...558A..33A, 2018AJ....156..123A, 2022ApJ...935..167A}, the \texttt{NumPy} library \citepads{numpy}, the \texttt{SciPy} library \citepads{scipy}, the \texttt{Astroquery} library \citepads{2019AJ....157...98G}, and the \texttt{Matplotlib} graphics environment \citepads{Hunter:2007}.
This research has made use of the Jean-Marie Mariotti Center \texttt{GetStar} service.
We used the SIMBAD and VizieR databases and catalogue access tool at the CDS, Strasbourg (France), and NASA's Astrophysics Data System Bibliographic Services. The original description of the VizieR service was published in \citetads{2000A&AS..143...23O}.
\end{acknowledgements}

%

\bibliographystyle{aa} 
\bibliography{Bibliography-Kervella.bib} 


\begin{appendix}
\onecolumn
\section{Ancillary data tables}
Tables~\ref{table:wd} and \ref{table:bd} give a summary of the properties of the white dwarfs and brown dwarfs present in the 10\,pc sample.
The format of all fields in the Nearest Stars Dynamics (NSD) catalogue of individual sources is presented in Table~\ref{table:dataformat}.
This table is available in electronic form from the \textit{Gaia} archive at ESA.
Tables~\ref{table:bary} and \ref{table:orbits} are dedicated to the astrometric and orbital properties of the 28 binary systems, and Tables~\ref{table:bary_triples} and \ref{table:orbits_triples} give the orbital parameters of the two studied triple systems.


\begin{table*}[hp]
\caption{Designation, \textit{Gaia} DR4 source identifiers, ABC barycentric parallax $\varpi_G$, and photometric mass estimates of two selected triple systems from the 10\,pc sample.
\label{table:bary_triples}}
\centering
\small
\renewcommand{\arraystretch}{1.1}
\setlength\tabcolsep{5pt}
\begin{tabular}{lllllllll}
\hline \hline
\noalign{\smallskip}
Sys. & Designation & Source id A & Source id B & Source id C & $\varpi_G$ (mas) \\
 & & $m_A$ (phot., $\mathrm{M_{\odot}}$) & $m_B$ (phot., $\mathrm{M_{\odot}}$) & $m_C$ (phot., $\mathrm{M_{\odot}}$) \\
 \hline
\noalign{\smallskip}
43 & \object{GJ 1245} B(AC) & 2079073928612821760 & 2079074130463898624 & 2079073928615525760 & $214.702 \pm {0.008}$ \\
 & & $0.1129 \pm {0.0026}$ & $0.129 \pm {0.0039}$ & $0.088 \pm {0.0026}$ \\
125 & \object{BD-17 588} ABC & 5153091836072107136 & 5153091836072107008 & 5153091836071381248 & $145.604 \pm {0.013}$ \\
 & & $0.2545  \pm {0.0079}$ & $0.2341 \pm {0.0070}$ & $0.1776 \pm {0.0053}$ \\
\hline
\end{tabular}
\end{table*}

\begin{table*}[hp]
\caption{Orbital parameters of two selected triple systems of the 10\,pc sample.\label{table:orbits_triples}}
\centering
\small
\renewcommand{\arraystretch}{1.1}
\setlength\tabcolsep{4.5pt}
\begin{tabular}{llllllllllllllll}
\hline \hline
\noalign{\smallskip}
Sys$^a$ & Designation & NoFit \\
Ref1 & $P1$ (a) & $T01$ & $a1$ (arcsec)  & $e1$ & $i1$ (deg)  & $\Omega1$ (deg)  & $\omega1$ (deg) \\
Ref2 & $P2$ (a) & $T02$ & $a2$ (arcsec)  & $e2$ & $i2$ (deg)  & $\Omega2$ (deg)  & $\omega2$ (deg)\\
$\chi^2_\mathrm{orb}$ & $m_\mathrm{A,fit}$ & $m_\mathrm{B,fit}$ & $m_\mathrm{C,fit}$ \\
\noalign{\smallskip}
\hline
\noalign{\smallskip}
43 & \object{GJ 1245} B(AC) & P1,T01,q1 \\
1 & $342.0_{55}$ & $1971 \pm {15}$ & $12.018 \pm {0.071}$ & $0.3175 \pm {0.0084}$ & $110.54 \pm {0.19}$ & $100.44 \pm {0.10}$ & $156.88 \pm {0.95}$ \\
2 & $16.875 \pm {0.025}$ & $1999.999 \pm {0.025}$ & $0.82630 \pm {0.00027}$ & $0.34624 \pm {0.00073}$ & $135.522 \pm {0.030}$ & $260.773 \pm {0.039}$ & $39.082 \pm {0.077}$ \\
1.13 & $0.51 \pm \mathrm{0.17}$ & $0.1190 \pm \mathrm{0.0021}$ & $0.0812 \pm \mathrm{0.0021}$ \\
\hline
\noalign{\smallskip}
125 & \object{BD-17 588} ABC & P1,T01,q1 \\
1 & $216.0 \pm {15.4}$ & $2116.5 \pm {3.9}$ & $4.545 \pm {0.018}$ & $0.6632 \pm {0.0068}$ & $86.444 \pm {0.060}$ & $135.704 \pm {0.042}$ & $344.06 \pm {0.55}$ \\
3 & $65 \pm {66}$ & $2023 \pm {21}$ & $1.68 \pm {0.73}$ & $0.14 \pm {0.49}$ & $89.814 \pm {0.032}$ & $137.717 \pm {0.045}$ & $156 \pm {139}$ \\
1.35 & $0.249 \pm \mathrm{0.036}$ & $0.21 \pm \mathrm{0.51}$ & $0.16 \pm \mathrm{ 0.38}$ \\
\hline
\end{tabular}
\tablefoot{ The reference epochs $T_0$ are in Julian year, and all masses are expressed in solar units. The GJ\,1245 system is discussed in Sect.~\ref{sect:gj1245}.
\\ (a) the 'Sys' field is the reference of the stellar system as defined by \citetads{2021A&A...650A.201R}.}
\tablebib{
(1)~\citetads{2026MNRAS.549ag838G};
(2)~\citetads{2016AJ....152..141B};
(3)~\citetads{2019AJ....158..152W};
(4)~\citetads{2008A&A...478..187D}.
}
\end{table*}


\begin{sidewaystable*}
\caption{Properties of the white dwarfs of the 10\,pc sample.
\label{table:wd}}
\centering
\small
\setlength\tabcolsep{2.4pt}
\renewcommand{\arraystretch}{1.2}
\begin{tabular}{llccccccccccl}
\hline \hline
\noalign{\smallskip}
Name & \textit{Gaia} DR4 & Sys.$^{a}$ & Spect. & Mass (M$_\odot$) & Ref. & Radius (R$_\odot$)  & Ref. & $T_\mathrm{eff}$ (K) & Ref. & $v_\mathrm{rad}$ (km\,s$^{-1}$) & Ref. & Comment \\
\hline \noalign{\smallskip}
\object{Sirius B} & 2947050466531873024 & 7 & DA1.9 & $ 1.0180 \pm { 0.0110 }$ & 1 & $ 0.008098 \pm { 4.6\,10^{-5} }$ & 1 & $ 25369 \pm { 46 }$ & 1 & $+7.69 \pm { 0.20 }$ & 2 & Systemic velocity of AB \\
\object{Wolf 28}  & 2552928187080872832 & 34 & DZ & $ 0.7120 \pm { 0.0020 }$ & 3 & $ 0.01165 \pm { 4.0\,10^{-4} }$ & 3 & $ 6168 \pm { 8 }$ & 3 &    &  &  \\
\object{LAWD 37}  & 5332606522595645952 & 42 & DQ & $ 0.5270 \pm { 0.0030 }$ & 3 & $ 0.01326 \pm { 4.6\,10^{-5} }$ & 3 & $ 7599 \pm { 17 }$ & 3 &    &  & Lensing observation (5) \\
\object{GJ 166 B} & 3195919254111315712 & 54 & DA2.9 & $ 0.568 \pm { 0.012 }$ & 4 & $ 0.01378 \pm { 3.3\,10^{-4} }$ & 4 & $ 17200 \pm { 110 }$ & 7 & $-44.06 \pm { 0.20 }$ & 6 & From companion, see also (8)  \\
\object{GJ 169.1 B} & 470826482637310848 & 67 & DC & $ 0.5950 \pm { 0.0040 }$ & 3 & $ 0.01230 \pm { 7.1\,10^{-5} }$ & 3 & $ 6722 \pm { 20 }$ & 3 & $+27.82 \pm { 0.14 }$ & 6 & From companion, see also (9) \\
\object{EGGR 372} & 1638979384378696704 & 98 & DQ9P  & $ 0.6634 \pm { 0.0089 }$ & 4 & $ 0.01163 \pm { 1.8\,10^{-4} }$ & 4 & $ 5243 \pm { 21 }$ & 4 &    &  &  \\
\object{EGGR 45}  & 3022956969731332096 & 107 & DZ11  & $ 0.6890 \pm { 0.0090 }$ & 4 & $ 0.01129 \pm { 1.8\,10^{-4} }$ & 4 & $ 4900 \pm { 19 }$ & 4 &    &  &  \\
\object{EGGR 290} & 3320184202856435840 & 185 & DA8P  & $ 0.7230 \pm { 0.0030 }$ & 3 & $ 0.01102 \pm { 3.8\,10^{-5} }$ & 3 & $ 5887 \pm { 10 }$ & 3 &    &  &  \\
\object{UCAC4 747-070768} & 2202703050401536000 & 186 & DAH   & $ 0.5721 \pm { 0.0090 }$ & 4 & $ 0.01276 \pm { 2.2\,10^{-4} }$ & 4 & $ 5105 \pm { 20 }$ & 4 &    &  &  \\
\object{LAWD 26}  & 5273943488410008832 & 188 & DA & $ 0.5880 \pm { 0.0030 }$ & 3 & $ 0.01268 \pm { 5.8\,10^{-5} }$ & 3 & $ 5753 \pm { 10 }$ & 3 &    &  &  \\
\object{LAWD 96}  & 4994877094997259264 & 195 & DAP   & $ 0.8100 \pm { 0.0040 }$ & 3 & $ 0.01012 \pm { 5.8\,10^{-5} }$ & 3 & $ 8358 \pm { 27 }$ & 3 &    &  &  \\
\object{Wolf 489} & 3713594960831605760 & 199 & DA & $ 0.4980 \pm { 0.0030 }$ & 3 & $ 0.01373 \pm { 7.9\,10^{-5} }$ & 3 & $ 4923 \pm { 8 }$ & 3 &    &  &  \\
\object{CD-32 5613} & 5639391810273308416 & 209 & DA5.5 & $ 0.4560 \pm { 0.0020 }$ & 3 & $ 0.01512 \pm { 6.9\,10^{-5} }$ & 3 & $ 8953 \pm { 20 }$ & 3 &    &  &  \\
\object{EGGR 453} & 2611561706216413696 & 211 & DZ13  & $ 0.6310 \pm { 0.0090 }$ & 3 & $ 0.01193 \pm { 1.2\,10^{-4} }$ & 3 & $ 4173 \pm { 22 }$ & 3 &    &  &  \\
\object{EGGR 246} & 2349916559152267008 & 252 & DQ9   & $ 0.6900 \pm { 0.0030 }$ & 3 & $ 0.01139 \pm { 3.9\,10^{-5} }$ & 3 & $ 5684 \pm { 10 }$ & 3 &    &  &  \\
\object{GJ 283 A} & 5717278911884258176 & 257 & DZA   & $ 0.720 \pm { 0.011 }$ & 4 & $ 0.01118 \pm { 2.2\,10^{-4} }$ & 4 & $ 8154 \pm { 62 }$ & 4 & $ -27.93 \pm { 0.40 }$ & 6 & From companion \\
\object{EGGR 41}  & 3186021141200137472 & 281 & DQ8   & $ 0.6140 \pm { 0.0020 }$ & 3 & $ 0.01205 \pm { 2.8\,10^{-5} }$ & 3 & $ 6711 \pm { 7 }$ & 3 &    &  &  \\
\object{HD 100623 B} & 3478127467639543296 & 297 & DC & $ 0.7470 \pm { 0.0040 }$ & 3 & $ 0.01071 \pm { 6.1\,10^{-5} }$ & 3 & $ 5677 \pm { 13 }$ & 3 & $ -22.06 \pm { 0.11 }$ & 6 & From companion \\
\object{L 88-59} & 4698424845771339520 & 310 & DA8.1 & $ 0.57764 \pm { 0.0086 }$ & 4 & $ 0.01290 \pm { 2.1\,10^{-4} }$ & 4 & $ 6350 \pm { 32 }$ & 4 &    &  &  \\
\hline
\end{tabular}
\tablefoot{(a) the 'Sys' column is the number of the stellar system as defined by \citetads{2021A&A...650A.201R}.}
\tablebib{
(1)~\citetads{2017ApJ...840...70B};
(2)~\citetads{2018MNRAS.481.2361J};
(3)~\citetads{2024A&A...682A...5V};
(4)~\citetads{2021MNRAS.508.3877G};
(5)~\citetads{2023MNRAS.520..259M};
(6)~\citetads{DR4-DPACP-241};
(7)~\citetads{2017ApJ...848...16B};
(8)~\citetads{2017AJ....154..200M};
(9)~\citetads{2017Sci...356.1046S};
}
\end{sidewaystable*}

\begin{sidewaystable*}
\caption{Properties of the brown dwarfs of the 10\,pc sample.
\label{table:bd}}
\centering
\small
\setlength\tabcolsep{2.4pt}
\renewcommand{\arraystretch}{1.2}
\begin{tabular}{llccccccccccl}
\hline \hline
\noalign{\smallskip}
Name & \textit{Gaia} DR4 & Sys.$^{a}$ & Spect. & Mass (M$_\odot$) & Ref. & Radius (R$_\odot$)  & Ref. & $T_\mathrm{eff}$ (K) & Ref. & $v_\mathrm{rad}$ (km\,s$^{-1}$) & Ref. & Comment \\
\hline \noalign{\smallskip}
\object{Luhman 16 A} & 5353626573563200384 & 3 & L7.5  & $ 0.03379 \pm { 0.00019 }$ &1& $ 0.1020 \pm { 0.0050 }$ & 2 & $ 1305 \pm { 180 }$ & 2 & $ +22.2 \pm { 7.5 }$ & 2 & Systemic velocity of AB \\
\object{Luhman 16 B} & 5353626573566855040 & 3 & T0.5  & $ 0.02806 \pm { 0.00019 }$ &1& $ 0.1020 \pm { 0.0050 }$ & 2 & $ 1320 \pm { 185 }$ & 2 & $ +22.2 \pm { 7.5 }$ & 2 & Systemic velocity of AB \\
\object{eps Ind Ba} & 6412596012147286784 & 12 & T1 & $ 0.06388 \pm { 0.00034 }$ & 3 & $ 0.0910 \pm { 0.0050 }$ & 4 & $ 1320 \pm { 20 }$ & 5 & $-40.43 \pm { 0.13 }$ & 27 & Velocity of companion A \\
\object{eps Ind Bb} & 6412596012148550528 & 12 & T6 & $ 0.05083 \pm { 0.00028 }$ & 3 & $ 0.0960 \pm { 0.0050 }$ & 4 & $ 910 \pm { 30 }$ & 5 & $-40.43 \pm { 0.13 }$ & 27 & Velocity of companion A \\
\object{SCR J1845-6357 B} & 6439125097428575360 & 29 & T6 & $ 0.0430 \pm { 0.0048 }$ & 6 & $ 0.0719 \pm { 0.0070 }$ & 8 & $ 969 \pm { 88 }$ & 7 & $ -18.2 \pm { 2.1 }$ & 9 &  \\
\object{DENIS J025503.3-470049}  & 4752399493622045696 & 48 & L9 & $ 0.058 \pm { 0.010 }$ & 10 & $ 0.0776 \pm { 0.0060 }$ & 10 & $ 1300 \pm { 100 }$ & 10 & $ +25.0 \pm { 4.1 }$ & 11 &  \\
\object{2MASS J15065257+7027247} & 1695191332232990720 & 59 & T6 & $ 0.0382 \pm { 0.0096 }$ & ST & $ 0.102 \pm { 0.010 }$ & ST & $ 900 \pm { 100 }$ & ST & $ +2.5 \pm { 0.5 }$ & 12 &  \\
\object{2MASS J08173001-6155158} & 5278042880077383040 & 61 & T6 & $ 0.01432 \pm { 0.00013 }$ & 32 & $ 0.097 \pm { 0.017 }$ & 14 & $ 1004 \pm { 91 }$ & 7 & $ +6.5 \pm { 0.5 }$ & 15 &  \\
\object{SIMP J013656.5+093347.3} & 2572901021957789568 & 94 & T2 & $ 0.01212 \pm { 0.00095 }$ & 16 & $ 0.1254 \pm { 0.0010 }$ & 16 & $ 1243 \pm { 100 }$ & 17 & $ +10.4 \pm { 0.3 }$ & 12 &  \\
\object{2MASS J15031961+2525196} & 1267906854386665088 & 105 & T5.5  & $ 0.048 \pm { 0.014 }$ & ST & $ 0.102 \pm { 0.010 }$ & ST & $ 1000 \pm { 100 }$ & ST & $ -35.9 \pm { 0.3 }$ & 12 &  \\
\object{2MASS J19284155+2356016} & 2019802555283940608 & 123 & T6 & $ 0.0382 \pm { 0.0096 }$ & ST & $ 0.102 \pm { 0.010 }$ & ST & $ 900 \pm { 100 }$ & ST & $ -26.3 \pm { 0.3 }$ & 12 &  \\
\object{V488 Hya} & 5753687109122994048 & 138 & L6.5  & $ 0.060 \pm { 0.015 }$ & 18 & $ 0.1020 \pm { 0.0080 }$ & 18 & $ 1754 \pm { 122 }$ & 18 & $ +29.89 \pm { 0.06 }$ & 12 & $+26.5 \pm 2.2$\,km\,s$^{-1}$ from (19) \\
\object{2MASS J06073908+2429574} & 3426333598021539840 & 141 & L9 & $ 0.048 \pm { 0.014 }$ & ST & $ 0.102 \pm { 0.010 }$ & ST & $ 1355 \pm { 105 }$ & 19 &    &  &  \\
\object{2MASSW J1507476-162738}  & 6306068659857135232 & 143 & L5.5  & $ 0.0430 \pm { 0.0096 }$ & ST & $ 0.080 \pm { 0.010 }$ & 20 & $ 1600 \pm { 150 }$ & 20 & $ -39.85 \pm { 0.05 }$ & 12 & $-40.4 \pm 1.8$\,km\,s$^{-1}$ from (19) \\
\object{WISEP J180026.60+013453.1}  & 4468009917744160000 & 167 & L7.5  & $ 0.045 \pm { 0.014 }$ & 25 & $ 0.102 \pm { 0.010 }$ & ST & $ 1430 \pm { 100 }$ & 26 &    &  &  \\
\object{2MASSW J2148162+400359}  & 1954170404122975232 & 181 & L7 & $ 0.048 \pm { 0.014 }$ & ST & $ 0.102 \pm { 0.010 }$ & ST & $ 1550 \pm { 150 }$ & ST & $ -14.5 \pm { 0.7 }$ & 12 &  \\
\object{SCR J1546-5534 B} & 5884382654720707584 & 202 & T6 & $ 0.033 \pm { 0.014 }$ & ST & $ 0.102 \pm { 0.010 }$ & ST & $ 950 \pm { 100 }$ & ST &    &  &  \\
\object{LSPM J0036+1821} & 2794735086363871360 & 226 & L3.5  & $ 0.053 \pm { 0.014 }$ & ST & $ 0.102 \pm { 0.010 }$ & ST & $ 1650 \pm { 150 }$ & ST & $ +20.9 \pm { 0.14 }$ & 12 & $+21 \pm 1.8$\,km\,s$^{-1}$ from (19) \\
\object{2MASS J06523073+4710348} & 954697944875755136 & 254 & L4.5  & $ 0.048 \pm { 0.014 }$ & ST & $ 0.102 \pm { 0.010 }$ & ST & $ 1750 \pm { 150 }$ & ST & $ -7.03 \pm { 0.07 }$ & 12 &  \\
\object{2MASS J14162408+1348263 A} & 1227133699053734528 & 256 & L6 & $ 0.057 \pm { 0.017 }$ & 21 & $ 0.0945 \pm { 0.0082 }$ & 21 & $ 1694 \pm { 74 }$ & 21 & $ -42.2 \pm { 5.1 }$ & 23 &  \\
\object{2MASS J03552337+1133437} & 3303349202364648320 & 259 & L5.5  & $ 0.0289 \pm { 0.0065 }$ & 22 & $ 0.1240 \pm { 0.0082 }$ & 22 & $ 1573 \pm { 51 }$ & 22 & $ +11.9 \pm { 0.2 }$ & 12 &  \\
\object{2MASS J17502484-0016151} & 4371611781971072768 & 264 & L5.5  & $ 0.038 \pm { 0.014 }$ & ST & $ 0.102 \pm { 0.010 }$ & ST & $ 1550 \pm { 150 }$ & ST & $ +19.3 \pm { 3.4 }$ & 9 &  \\
\object{2MASS J18212815+1414010} & 4485574134969389312 & 276 & L5 & $ 0.048 \pm { 0.014 }$ & ST & $ 0.0945 \pm { 0.0082 }$ & ST & $ 1635 \pm { 66 }$ & 24 & $ +9.8 \pm { 0.2 }$ & 12 &  \\
\object{2MASS J03400942-6724051} & 4667836363565989120 & 277 & L7 & $ 0.033 \pm { 0.014 }$ & ST & $ 0.0945 \pm { 0.0082 }$ & ST & $ 1250 \pm { 150 }$ & ST &    &  &  \\
\object{2MASS J14053729+8350248} & 1725759404752580736 & 304 & L8 & $ 0.033 \pm { 0.014 }$ & ST & $ 0.0945 \pm { 0.0082 }$ & ST & $ 1250 \pm { 150 }$ & ST &    &  &  \\
\object{2MASS J20304235+0749358} & 1749030362195988096 & 312 & T1.5  & $ 0.0382 \pm { 0.0096 }$ & ST & $ 0.0945 \pm { 0.0082 }$ & ST & $ 1300 \pm { 100 }$ & ST & $ +13.5 \pm { 0.3 }$ & 12 &  \\
\object{2MASS J02572581-3105523} & 5052876333365036928 & 314 & L8.5  & $ 0.033 \pm { 0.014 }$ & ST & $ 0.0945 \pm { 0.0082 }$ & ST & $ 1500 \pm { 150 }$ & ST &    &  &  \\
\object{2MASSW J1515008+484742}  & 1589250088362827776 & 319 & L6 & $ 0.033 \pm { 0.014 }$ & ST & $ 0.0945 \pm { 0.0082 }$ & ST & $ 1550 \pm { 150 }$ & ST & $ -29.97 \pm { 0.11 }$ & 12 &  \\
\hline
\end{tabular}
\tablefoot{(a) The 'Sys' column is the number of the stellar system as defined by \citetads{2021A&A...650A.201R}.}
\tablebib{
(1)~\citetads{2024AN....34530158B};
(2)~\citetads{2015A&A...581A..73L};
(3)~\citetads{2022AJ....163..288C};
(4)~\citetads{2004A&A...413.1029M};
(5)~\citetads{2012RSPTA.370.2765A};
(6)~\citetads{2007A&A...471..655K};
(7)~\citetads{2021ApJS..253....7K};
(8)~\citetads{2012A&A...540A.131V};
(9)~\citetads{2015ApJS..220...18B};
(10)~\citetads{2020A&A...642A.115C};
(11)~\citetads{2010A&A...512A..37S};
(12)~\citetads{2021ApJS..257...45H};
(13)~\citetads{2010ApJ...718L..38A};
(14)~\citetads{2020AJ....160...38V};
(15)~\citetads{2022MNRAS.514.3160T};
(16)~\citetads{2017ApJ...841L...1G};
(17)~\citetads{2025A&A...702A...1N};
(18)~\citetads{2015ApJ...810..158F};
(19)~\citetads{2023A&A...669A.139S};
(20)~\citetads{2009ApJ...702..154S};
(21)~\citetads{2020ApJ...905...46G};
(22)~\citetads{2026A&A...709A..56L};
(23)~\citetads{2010AJ....139.1045S};
(24)~\citetads{2017ApJ...849..163S};
(25)~\citetads{2015AJ....150..179G};
(26)~\citetads{2011AJ....142..171G};
(27)~\citetads{2023A&A...674A...5K}
(ST)~From spectral type.
}
\end{sidewaystable*}


\longtab[5]{
\begin{tiny}
\begin{longtable}{llll}
\caption{Description of the fields in the GNSD catalog for individual sources.\label{table:dataformat}}\\
\hline\hline
Num & Field & Unit & Description \\
\hline
\endfirsthead
\caption{continued.}\\
\hline\hline
Num & Field & Unit & Description \\
\hline
\endhead
\hline
1& \texttt{source\_id} &&Gaia DR4 source id\\
2& \texttt{designation} &&Gaia DR4 name including source id\\
3& \texttt{common\_name} &&Common name source designation\\
4& \texttt{model\_type} &&Type of astrometric model (lin, acc, jrk)\\
5& \texttt{sys} &&Stellar system number (Reylé et al. 2021)\\
6& \texttt{multiplicity} &&Stellar system multiplicity \\
7& \texttt{simbad} &&SIMBAD source name\\
8& \texttt{gliese} &&Gliese catalog source number\\
9& \texttt{dr3\_source\_id} &&Gaia DR3 source id\\
10& \texttt{hip} &&Hipparcos catalog source number\\
11& \texttt{objtype} &&Object type (*=star, WD=white dwarf, BD=brown dwarf, LM=low mass *)\\
12& \texttt{sptype} &&Spectral type\\
13& \texttt{sptype\_ref} &&Refertence for spectral type\\
14& \texttt{ref\_epoch} &&Reference epoch of astrometric parameters\\
15& \texttt{ra} &deg&Right ascension at reference epoch (ICRS)\\
16& \texttt{ra\_error} &mas&Right ascension uncertainty\\
17& \texttt{dec} &deg&Declination at reference epoch (ICRS)\\
18& \texttt{dec\_error} &mas&Declination uncertainty\\
19& \texttt{parallax} &mas&Parallax at reference epoch including the bias correction\\
20& \texttt{parallax\_error} &mas&Parallax uncertainty\\
21& \texttt{tentative\_parallax\_bias} &mas&Parallax bias (Gaia DR4, Hernandez et al. 2026)\\
22& \texttt{tentative\_parallax\_bias\_error} &mas&Parallax bias uncertainty\\
23& \texttt{distance\_pc} &pc&Source distance\\
24& \texttt{distance\_pc\_error} &pc&Source distance uncertainty\\
25& \texttt{pmra} &mas\,a$^{-1}$&Proper motion in right ascension\\
26& \texttt{pmra\_error} &mas\,a$^{-1}$&Proper motion in right ascension uncertainty\\
27& \texttt{pmdec} &mas\,a$^{-1}$&Proper motion in declination\\
28& \texttt{pmdec\_error} &mas\,a$^{-1}$&Proper motion in declination uncertainty\\
29& \texttt{pm} &mas\,a$^{-1}$&Total tangential proper motion\\
30& \texttt{pm\_error} &mas\,a$^{-1}$&Total tangential proper motion uncertainty\\
31& \texttt{vtan} &km\,s$^{-1}$&Linear tangential source velocity\\
32& \texttt{vtan\_error} &km\,s$^{-1}$&Linear tangential source velocity uncertainty\\
33& \texttt{pseudocolor} &$\mu$m$^{-1}$&Astrometric pseudocolor term\\
34& \texttt{pseudocolor\_error} &$\mu$m$^{-1}$&Astrometric pseudocolor term uncertainty\\
35& \texttt{rv\_spect} &km\,s$^{-1}$&Spectroscopic radial velocity at reference epoch\\
36& \texttt{rv\_spect\_stat\_error} &km\,s$^{-1}$&Spectroscopic radial velocity statistical uncertainty\\
37& \texttt{rv\_spect\_sys\_error} &km\,s$^{-1}$&Spectroscopic radial velocity systematic uncertainty\\
38& \texttt{rv\_spect\_tot\_error} &km\,s$^{-1}$&Spectroscopic radial velocity total uncertainty\\
39 & \texttt{accel\_spect} &m\,s$^{-1}$\,a$^{-1}$&Radial acceleration from spectroscopic radial velocity time series\\
40 & \texttt{accel\_spect\_error} &m\,s$^{-1}$\,a$^{-1}$&Radial acceleration uncertainty\\
41& \texttt{rv\_spect\_type} &&Spectroscopic radial velocity type (abs: absolute, rel: relative)\\
42& \texttt{n\_rv\_spect} &&Number of spectroscopic radial velocity measurements\\
43& \texttt{rv\_ref} &&Reference of spectroscopic radial velocity measurements\\
44& \texttt{rv\_astrom} &km\,s$^{-1}$&Astrometric radial velocity\\
45& \texttt{rv\_astrom\_error} &km\,s$^{-1}$&Astrometric radial velocity uncertainty\\
46& \texttt{accel\_ra} &mas\,a$^{-2}$&Acceleration in right ascension\\
47& \texttt{accel\_ra\_error} &mas\,a$^{-2}$&Acceleration in right ascension uncertainty\\
48& \texttt{accel\_ra\_linear} &m\,s$^{-1}$\,a$^{-1}$&Linear acceleration in right ascension\\
49& \texttt{accel\_ra\_linear\_error} &m\,s$^{-1}$\,a$^{-1}$&Linear acceleration in right ascension uncertainty\\
50& \texttt{accel\_ra\_snr} &&Acceleration in right ascension signal-to-noise ratio\\
51& \texttt{accel\_dec} &mas\,a$^{-2}$&Acceleration in declination\\
52& \texttt{accel\_dec\_error} &mas\,a$^{-2}$&Acceleration in declination uncertainty\\
53& \texttt{accel\_dec\_linear} &m\,s$^{-1}$\,a$^{-1}$&Linear acceleration in declination\\
54& \texttt{accel\_dec\_linear\_error} &m\,s$^{-1}$\,a$^{-1}$&Linear acceleration in declination uncertainty\\
55& \texttt{accel\_dec\_snr} &&Acceleration in declination signal-to-noise ratio\\
56& \texttt{accel\_tan} &mas\,a$^{-2}$&Total tangential acceleration\\
57& \texttt{accel\_tan\_error} &mas\,a$^{-2}$&Total tangential acceleration uncertainty\\
58& \texttt{accel\_tan\_linear} &m\,s$^{-1}$\,a$^{-1}$&Linear tangential acceleration\\
59& \texttt{accel\_tan\_linear\_error} &m\,s$^{-1}$\,a$^{-1}$&Linear tangential acceleration uncertainty\\
60& \texttt{accel\_tan\_snr} &&Linear tangential acceleration signal-to-noise ratio\\
61& \texttt{jerk\_ra} &mas\,a$^{-3}$&Jerk in right ascension\\
62& \texttt{jerk\_ra\_error} &mas\,a$^{-3}$&Jerk in right ascension uncertainty\\
63& \texttt{jerk\_ra\_linear} &m\,s$^{-1}$\,a$^{-2}$&Linear jerk in right ascension\\
64& \texttt{jerk\_ra\_linear\_error} &m\,s$^{-1}$\,a$^{-2}$&Linear jerk in right ascension uncertainty\\
65& \texttt{jerk\_ra\_snr} &&Linear jerk in right ascension signal-to-noise ratio\\
66& \texttt{jerk\_dec} &mas\,a$^{-3}$&Jerk in declination\\
67& \texttt{jerk\_dec\_error} &mas\,a$^{-3}$&Jerk in declination uncertainty\\
68& \texttt{jerk\_dec\_linear} &m\,s$^{-1}$\,a$^{-2}$&Linear jerk in right ascention\\
69& \texttt{jerk\_dec\_linear\_error} &m\,s$^{-1}$\,a$^{-2}$&Linear jerk in right ascention uncertainty\\
70& \texttt{jerk\_dec\_snr} &&Jerk in right ascention signal-to-noise ratio\\
71& \texttt{jerk\_tan} &mas\,a$^{-3}$&Total tangential jerk\\
72& \texttt{jerk\_tan\_error} &mas\,a$^{-3}$&Total tangential jerk uncertainty\\
73& \texttt{jerk\_tan\_linear} & m\,s$^{-1}$\,a$^{-2}$ &Linear tangential jerk\\
74& \texttt{jerk\_tan\_linear\_error} & m\,s$^{-1}$\,a$^{-2}$ &Linear tangential jerk uncertainty\\
75& \texttt{jerk\_tan\_snr} &&Tangential jerk signal-to-noise ratio\\
76& \texttt{astrometric\_n\_obs\_al} &&Number of Gaia CCD transits included in fit\\
77& \texttt{astrometric\_jitter} &mas&Along-scan astrometric jitter term\\
78& \texttt{chi2} &&Reduced chi2 of the astrometric fit\\
79& \texttt{chi2\_dr4} &&Reduced chi2 for the Gaia DR4 epoch astrometry data\\
80& \texttt{chi2\_hip} &&Reduced chi2 for the Hipparcos astrometry\\
81& \texttt{gof} &&Goodness-of-fit statistic of the solution\\
82& \texttt{persp\_accel\_ra} &mas\,a$^{-2}$&Perspective acceleration in right ascension\\
83& \texttt{persp\_accel\_ra\_error} &mas\,a$^{-2}$&Perspective acceleration in right ascension uncertainty\\
84& \texttt{persp\_accel\_dec} &mas\,a$^{-2}$&Perspective acceleration in declination\\
85& \texttt{persp\_accel\_dec\_error} &mas\,a$^{-2}$&Perspective acceleration in declination uncertainty\\
86& \texttt{persp\_accel\_tan} &mas\,a$^{-2}$&Tangential perspective acceleration\\
87& \texttt{persp\_accel\_tan\_error} &mas\,a$^{-2}$&Tangential perspective acceleration uncertainty\\
88& \texttt{persp\_accel\_tan\_linear} &m.s$^{-1}$\,a$^{-1}$&Linear tangential perspective acceleration\\
89& \texttt{persp\_accel\_tan\_linear\_error} &m.s$^{-1}$\,a$^{-1}$&Linear tangential perspective acceleration uncertainty\\
90& \texttt{persp\_accel\_rv} &m.s$^{-1}$\,a$^{-1}$&Radial velocity perspective acceleration\\
91& \texttt{persp\_accel\_rv\_error} &m.s$^{-1}$\,a$^{-1}$&Radial velocity perspective acceleration uncertainty\\
92& \texttt{derivative\_parallax} &mas\,a$^{-1}$&Time derivative of parallax\\
93& \texttt{derivative\_parallax\_error} &mas\,a$^{-1}$&Time derivative of parallax uncertainty\\
94& \texttt{derivative\_distance} &au\,a$^{-1}$&Time derivative of distance\\
95& \texttt{derivative\_distance\_error} &au\,a$^{-1}$&Time derivative of distance uncertainty\\
96& \texttt{gal\_u} &pc&Galactic u coordinate\\
97& \texttt{gal\_u\_error} &pc&Galactic u coordinate uncertainty\\
98& \texttt{gal\_v} &pc&Galactic v coordinate\\
99& \texttt{gal\_v\_error} &pc&Galactic v coordinate uncertainty\\
100& \texttt{gal\_w} &pc&Galactic w coordinate\\
101& \texttt{gal\_w\_error} &pc&Galactic w coordinate uncertainty\\
102& \texttt{gal\_vel\_u} &km\,s$^{-1}$&Galactic U velocity\\
103& \texttt{gal\_vel\_u\_error} &km\,s$^{-1}$&Galactic U velocity uncertainty\\
104& \texttt{gal\_vel\_v} &km\,s$^{-1}$&Galactic V velocity\\
105& \texttt{gal\_vel\_v\_error} &km\,s$^{-1}$&Galactic V velocity uncertainty\\
106& \texttt{gal\_vel\_w} &km\,s$^{-1}$&Galactic W velocity\\
107& \texttt{gal\_vel\_w\_error} &km\,s$^{-1}$&Galactic W velocity uncertainty\\
108& \texttt{hg\_pmra} &mas\,a$^{-1}$&Hipparcos2-Gaia DR4 proper motion in right ascension\\
109& \texttt{hg\_pmra\_error} &mas\,a$^{-1}$&Hipparcos2-Gaia DR4 PM in right ascension uncertainty\\
110& \texttt{hg\_pmde} &mas\,a$^{-1}$&Hipparcos2-Gaia DR4 proper motion in declination\\
111& \texttt{hg\_pmde\_error} &mas\,a$^{-1}$&Hipparcos2-Gaia DR4 PM in declination uncertainty\\
112& \texttt{hg\_pma\_ra} &mas\,a$^{-1}$&Hipparcos2-Gaia DR4 proper motion anomaly in right ascension\\
113& \texttt{hg\_pma\_ra\_error} &mas\,a$^{-1}$&Hipparcos2-Gaia DR4 PMa in right ascension uncertainty\\
114& \texttt{hg\_pma\_de} &mas\,a$^{-1}$&Hipparcos2-Gaia DR4 proper motion anomaly in declination\\
115& \texttt{hg\_pma\_de\_error} &mas\,a$^{-1}$&Hipparcos2-Gaia DR4 PMa in declination uncertainty\\
116& \texttt{hg\_pma\_norm} &mas\,a$^{-1}$&Total Hipparcos2-Gaia DR4 proper motion anomaly\\
117& \texttt{hg\_pma\_norm\_error} &mas\,a$^{-1}$&Total Hipparcos2-Gaia DR4 PMa uncertainty\\
118& \texttt{hg\_pma\_snr} &&Hipparcos2-Gaia DR4 proper motion anomaly signal-to-noise ratio\\
119& \texttt{g\_mag} &mag&Gaia DR4 G band mean magnitude\\
120& \texttt{bp\_mag} &mag&Gaia DR4 BPmag band mean magnitude\\
121& \texttt{rp\_mag} &mag&Gaia DR4 RPmag band mean magnitude\\
122& \texttt{bp\_rp} &mag&Gaia DR4 BP-RP mean color\\
123& \texttt{j\_mag} &mag&2MASS J band magnitude\\
124& \texttt{h\_mag} &mag&2MASS H band magnitude\\
125& \texttt{k\_mag} &mag&2MASS K band magnitude\\
126& \texttt{mass} &M$_\odot$&Object mass\\
127& \texttt{mass\_error} &M$_\odot$&Object mass uncertainty\\
128& \texttt{mass\_ref} &&Object mass reference\\
129& \texttt{radius} &R$_\odot$&Object radius\\
130& \texttt{radius\_error} &R$_\odot$&Object radius uncertainty\\
131& \texttt{radius\_ref} &&Object radius reference\\
132& \texttt{teff} &K&Object effective temperature\\
133& \texttt{teff\_error} &K&Object effective temperature uncertainty\\
134& \texttt{teff\_ref} &&Object effective temperature reference\\
135& \texttt{conv\_shift} &km\,s$^{-1}$&Convective shift radial velocity correction\\
136& \texttt{conv\_shift\_error} &km\,s$^{-1}$&Convective shift radial velocity correction uncertainty\\
137& \texttt{grav\_shift} &km\,s$^{-1}$&Gravitational shift radial velocity correction\\
138& \texttt{grav\_shift\_error} &km\,s$^{-1}$&Gravitational shift radial velocity correction uncertainty\\
139& \texttt{correlations} & & Correlation coefficients between astrometric parameters\\
\hline
\end{longtable}
\end{tiny}
}


\begin{sidewaystable*}
\caption{Designation, Gaia DR4 source identifiers, barycentric parallax $\varpi_G$, and photometric mass estimates of selected binary systems from the 10\,pc sample.
\label{table:bary}}
\centering
\small
\renewcommand{\arraystretch}{1.2}
\setlength\tabcolsep{5pt}
\begin{tabular}{llcccccc}
\hline \hline
\noalign{\smallskip}
Sys. & Designation & \textit{Gaia} DR4 A & \textit{Gaia} DR4 B & Barycenter $\varpi_G$ & $q$ (fit) & $m_A$ (phot.) & $m_B$ (phot.) \\
 & & & & $\mathrm{mas}$ & $m_A/(m_A+m_B)$ & $\mathrm{M_{\odot}}$ & $\mathrm{M_{\odot}}$ \\
\hline \noalign{\smallskip}
3 & \object{ Luhman 16} AB & 5353626573563200384 & 5353626573566855040 & $ 501.731 \pm 0.088 $ & $ 0.5463 \pm 0.0022 $ & $ 0.03380 \pm 0.00022 $ & $ 0.02806 \pm 0.00019 $ \\
8 & \object{ GJ 65 AB } & 5140693571158739840 & 5140693571158946048 & $ 370.771 \pm 0.011 $ & $ 0.511 \pm 0.011 $ & $ 0.1212 \pm 0.0036 $ & $ 0.1159 \pm 0.0035 $ \\
14 & \object{EZ Aqr} (AC)B (wide) & 2596740426913239424 & 2596740426913080576 & $ 297.63 \pm 0.92 $ & $ 0.525 \pm 0.011 $ & $ 0.1267 \pm 0.0038 $ & $ 0.1145 \pm 0.0034 $ \\
15 & \object{ 61 Cyg} AB & 1872046609345556480 & 1872046574983497216 & $ 286.156 \pm 0.012 $ & $ 0.523 \pm 0.008 $ & $ 0.696 \pm 0.015 $ & $ 0.6335 \pm 0.0144 $ \\
17 & \object{ GJ 725} AB & 2154880616774131840 & 2154880616774131712 & $ 283.832 \pm 0.006 $ & $ 0.540 \pm 0.010 $ & $ 0.3402 \pm 0.0098 $ & $ 0.2898 \pm 0.0087 $ \\
18 & \object{ GJ 15} AB & 385334230892516480 & 385334196532776576 & $ 280.766 \pm 0.007 $ & $ 0.716 \pm 0.008 $ & $ 0.409 \pm 0.011 $ & $ 0.1622 \pm 0.0051 $ \\
20 & \object{ $\epsilon$ Ind} (BaBb) & 6412596012147286784 & 6412596012148550528 & $ 274.77 \pm 0.18 $ & $ 0.557 \pm 0.002 $ & $ 0.0639 \pm 0.0003 $ & $ 0.0508 \pm 0.0003 $ \\
28 & \object{ HD 239960} AB & 2007876324466455040 & 2007876324472098432 & $ 247.136 \pm 0.010 $ & $ 0.602 \pm 0.010 $ & $ 0.2980 \pm 0.0089 $ & $ 0.1967 \pm 0.0059 $ \\
29 & \object{ SCR J1845-6357} AB & 6439125097427143808 & 6439125097428575360 & $ 249.687 \pm 0.023 $ & $ 0.650 \pm 0.026 $ & $ 0.0797 \pm 0.0024 $ & $ 0.0430 \pm 0.0048 $ \\
31 & \object{ Ross 614} AB & 3117120863523946368 & 3117120863525952000 & $ 241.470 \pm 0.049 $ & $ 0.676 \pm 0.009 $ & $ 0.2409 \pm 0.0075 $ & $ 0.1153 \pm 0.0035 $ \\
35 & \object{ Wolf 424} AB & 3902874650602495232 & 3902874650601954816 & $ 228.897 \pm 0.036 $ & $ 0.491 \pm 0.011 $ & $ 0.1303 \pm 0.0039 $ & $ 0.1348 \pm 0.0040 $ \\
54 & \object{ $o^2$ Eri} BC & 3195919254111315712 & 3195919254111314816 & $ 199.639 \pm 0.009 $ & $ 0.708 \pm 0.008 $ & $ 0.568 \pm 0.012 $ & $ 0.2349 \pm 0.0074 $ \\
56 & \object{ G 9-38} AB & 660597997696173440 & 660597997697274752 & $ 194.950 \pm 0.009 $ & $ 0.521 \pm 0.011 $ & $ 0.1204 \pm 0.0036 $ & $ 0.1109 \pm 0.0033 $ \\
57 & \object{ 70 Oph} AB & 4468557611984384512 & 4468557611977674496 & $ 195.693 \pm 0.017 $ & $ 0.566 \pm 0.009 $ & $ 0.889 \pm 0.018 $ & $ 0.682 \pm 0.020 $ \\
67 & \object{ GJ 169.1} (A+C)B & 470826482637310080 & 470826482637310848 & $ 181.286 \pm 0.006 $ & $ 0.331 \pm 0.007 $ & $ 0.2950 \pm 0.0088 $ & $ 0.5950 \pm 0.0040 $ \\
84 & \object{ $\eta$ Cas} AB & 425040000962559616 & 425040000962497792 & $ 168.784 \pm 0.012 $ & $ 0.591 \pm 0.007 $ & $ 0.903 \pm 0.018 $ & $ 0.624 \pm 0.014 $ \\
85 & \object{ 36 Oph} AB & 4109030160308317312 & 4109030160308320128 & $ 168.30 \pm 0.21 $ & $ 0.500 \pm 0.011 $ & $ 0.796 \pm 0.024 $ & $ 0.796 \pm 0.024 $ \\
100 & \object{ EQ Peg} AB & 2824770686019003904 & 2824770686019004032 & $ 159.835 \pm 0.009 $ & $ 0.650 \pm 0.010 $ & $ 0.356 \pm 0.011 $ & $ 0.1914 \pm 0.0057 $ \\
103 & \object{ GJ 338} AB & 1022456139210632064 & 1022456104850892928 & $ 157.921 \pm 0.010 $ & $ 0.509 \pm 0.008 $ & $ 0.630 \pm 0.014 $ & $ 0.609 \pm 0.014 $ \\
118 & \object{ $\xi$ Boo} AB & 1237090738916392704 & 1237090738916392832 & $ 148.310 \pm 0.013 $ & $ 0.575 \pm 0.010 $ & $ 0.889 \pm 0.027 $ & $ 0.657 \pm 0.020 $ \\
176 & \object{ CD-44} 3045 AB & 5559035514779971456 & 5559035514776717312 & $ 124.549 \pm 0.015 $ & $ 0.564 \pm 0.010 $ & $ 0.365 \pm 0.010 $ & $ 0.2820 \pm 0.0085 $ \\
190 & \object{ GJ 66} AB & 4911306239828325760 & 4911306239828325632 & $ 122.116 \pm 0.010 $ & $ 0.496 \pm 0.009 $ & $ 0.781 \pm 0.023 $ & $ 0.793 \pm 0.016 $ \\
196 & \object{ $\mu$ Her} BC & 4594497834189213184 & 4594497838483177984 & $ 120.063 \pm 0.023 $ & $ 0.537 \pm 0.011 $ & $ 0.422 \pm 0.013 $ & $ 0.363 \pm 0.011 $ \\
202 & \object{ SCR J1546-5534} AB & 5884382654720707712 & 5884382654720707584 & $ 109.98 \pm 0.89 $ & $ 0.728 \pm 0.085 $ & $ 0.0893 \pm 0.0027 $ & $ 0.033 \pm 0.014 $ \\
213 & \object{ G 89-32} AB & 3142052628981390464 & 3142052633279617024 & $ 112.33 \pm 0.11 $ & $ 0.510 \pm 0.011 $ & $ 0.1579 \pm 0.0047 $ & $ 0.1516 \pm 0.0045 $ \\
240 & \object{ SCR J0630-7643} AB & 5260451999700465536 & 5260451999698559872 & $ 112.536 \pm 0.020 $ & $ 0.508 \pm 0.011 $ & $ 0.1192 \pm 0.0036 $ & $ 0.1155 \pm 0.0035 $ \\
309 & \object{ AT Mic} AB & 6792436799475128960 & 6792436799477051904 & $ 101.387 \pm 0.009 $ & $ 0.500 \pm 0.011 $ & $ 0.422 \pm 0.013 $ & $ 0.421 \pm 0.013 $ \\
1004 & \object{ Ross 440} AB & 5690031948585514496 & 5690033426054600320 & $ 97.725 \pm 0.038 $ & $ 0.582 \pm 0.009 $ & $ 0.557 \pm 0.013 $ & $ 0.400 \pm 0.012 $ \\
\hline
\end{tabular}
\end{sidewaystable*}

\begin{sidewaystable*}
\caption{Orbital elements of selected binary systems from the 10\,pc sample.
\label{table:orbits}}
\centering
\tiny
\setlength{\tabcolsep}{2pt}
\renewcommand{\arraystretch}{1.2}
\setlength\tabcolsep{2.4pt}
\begin{tabular}{lllccccccccccc}
\hline \hline
\noalign{\smallskip}
Sys & Designation$^a$ & NoFit & Ref. & $P$ (a) & $T_0$ & $a$ (arcsec)  & $e$ & $i$ (deg)  & $\Omega$ (deg)  & $\omega$ (deg)  & $\chi^2$ & $m_A$ (M$_\odot$) & $m_B$ (M$_\odot$)   \\
\hline \noalign{\smallskip}
3 &  Luhman 16 AB (\ref{sect:Luh16}) &  & 1 & $ 23.85 \pm { 0.93 }$ & $ 2017.855 \pm { 0.014 }$ & $ 1.634 \pm { 0.033 }$ & $ 0.296 \pm { 0.019 }$ & $ 100.41 \pm { 0.04 }$ & $ 139.784 \pm { 0.095 }$ & $ 130.97 \pm { 0.26 }$ & 2.06 & $ 0.0332 \pm { 0.0033 }$ & $ 0.0275 \pm { 0.0027 }$ \\
8 &  GJ 65 AB (\ref{sect:gj65})  &    & 2 & $ 26.3660 \pm { 0.0010}$ & $ 1972.0717 \pm { 0.0014 }$ & $ 2.04231 \pm { 0.00013 }$ & $ 0.61771 \pm { 0.00008 }$ & $ 128.535 \pm { 0.004 }$ & $ 325.837 \pm { 0.008 }$ & $ 103.201 \pm { 0.006 }$ & 3.12 & $ 0.1229 \pm { 0.0025 }$ & $ 0.1175 \pm { 0.0025 }$ \\
14 &  EZ Aqr (AC)B (wide)  &    & 3 & $ 2.286 \pm { 0.001 }$ & $ 1987.122 \pm { 0.015 }$ & $ 0.335 \pm { 0.006 }$ & $ 0.686 \pm { 0.014 }$ & $ 115.78 \pm { 0.82 }$ & $ 182.74 \pm { 0.99 }$ & $ 44.8 \pm { 2.2 }$ & 259 & $ 0.1435 \pm { 0.0087 }$ & $ 0.1297 \pm { 0.0079 }$ \\
15 &  61 Cyg AB (\ref{sect:61Cyg}) &  P,T0  & 4 & $ 707.1 \pm { 5.0 }$ & $ 2396.9 \pm { 3.6 }$ & $ 24.84 \pm { 0.20 }$ & $ 0.436 \pm { 0.022 }$ & $ 52.31 \pm { 0.89 }$ & $ 355.9 \pm { 2.1 }$ & $ 150.9 \pm { 2.9 }$ & 0.67 & $ 0.685 \pm { 0.022 }$ & $ 0.623 \pm { 0.020 }$ \\
17 &  GJ 725 AB  &  P,T0  & 5 & $ 1166 \pm { 53 }$ & $ 1837.0 \pm { 4.0}$ & $ 26.6 \pm { 1.3 }$ & $ 0.400 \pm { 0.074 }$ & $ 73.0 \pm { 1.6 }$ & $ 145.36 \pm { 0.57 }$ & $ 325.1 \pm { 9.3 }$ & 0.86 & $ 0.326 \pm { 0.057 }$ & $ 0.278 \pm { 0.048 }$ \\
18 &  GJ 15 AB  &  P,T0  & 5 & $ 1065 \pm { 26 }$ & $ 2279.0 \pm { 5.4 }$ & $ 24.58 \pm { 0.50 }$ & $ 0.734 \pm { 0.020 }$ & $ 36.3 \pm { 3.1 }$ & $ 255.3 \pm { 4.8 }$ & $ 324.2 \pm { 5.7 }$ & 0.73 & $ 0.424 \pm { 0.033 }$ & $ 0.168 \pm { 0.014 }$ \\
20 &  $\epsilon$ Ind (BaBb)  &    & 6 & $ 13.327 \pm { 0.082 }$ & $ 2008.12 \pm { 0.11 }$ & $ 0.757 \pm { 0.002 }$ & $ 0.398 \pm { 0.007 }$ & $ 79.20 \pm { 0.17 }$ & $ 147.227 \pm { 0.099 }$ & $ 314.6 \pm { 1.1 }$ & 2.65 & $ 0.0655 \pm { 0.0009 }$ & $ 0.0521 \pm { 0.0008 }$ \\
28 &  HD 239960 AB  &    & 7 & $ 43.275 \pm { 0.058 }$ & $ 2014.779 \pm { 0.002 }$ & $ 2.391 \pm { 0.002 }$ & $ 0.4003 \pm { 0.0006 }$ & $ 165.71 \pm { 0.05 }$ & $ 149.29 \pm { 0.42 }$ & $ 204.70 \pm { 0.42 }$ & 0.89 & $ 0.2914 \pm { 0.0050 }$ & $ 0.1924 \pm { 0.0050 }$ \\
29 &  SCR J1845-6357 AB  &    &    & $ 36.4 \pm { 2.9 }$ & $ 2000.3 \pm { 1.2 }$ & $ 2.83 \pm { 0.62 }$ & $ 0.78 \pm { 0.11 }$ & $ 79.6 \pm { 2.9 }$ & $ 140.6 \pm { 1.6 }$ & $ 285.4 \pm { 5.7 }$ & 1.20 & $ 0.71 \pm { 0.48 }$ & $ 0.38 \pm { 0.26 }$ \\
31 &  Ross 614 AB  &    & 8 & $ 16.0570 \pm { 0.0010 }$ & $ 1983.714 \pm { 0.003 }$ & $ 1.0689 \pm { 0.0006 }$ & $ 0.3779 \pm { 0.0009 }$ & $ 52.99 \pm { 0.06 }$ & $ 210.845 \pm { 0.049 }$ & $ 217.67 \pm { 0.17 }$ & 0.33 & $ 0.2275 \pm { 0.0032 }$ & $ 0.1089 \pm { 0.0032 }$ \\
35 &  Wolf 424 AB  &    & 9 & $ 19.51 \pm { 0.13 }$ & $ 2004.59 \pm { 0.15 }$ & $ 1.0630 \pm { 0.0030 }$ & $ 0.1567 \pm { 0.0053 }$ & $ 101.670 \pm { 0.070 }$ & $ 141.997 \pm { 0.038 }$ & $ 321.7 \pm { 1.2 }$ & 0.27 & $ 0.1295 \pm { 0.0034 }$ & $ 0.1340 \pm { 0.0035 }$ \\
54 &  $o^2$ Eri BC  &  P,T0  & 10 & $ 233.20 \pm { 0.73 }$ & $ 1848.8 \pm { 1.3 }$ & $ 7.042 \pm { 0.021 }$ & $ 0.382 \pm { 0.016 }$ & $ 107.42 \pm { 0.19 }$ & $ 151.93 \pm { 0.34 }$ & $ 320.4 \pm { 1.4 }$ & 0.80 & $ 0.5711 \pm { 0.0088 }$ & $ 0.2360 \pm { 0.0068 }$ \\
56 &  G 9-38 AB  &  P,T0  & 11 & $ 123.6 \pm { 7.1 }$ & $ 2002.286 \pm { 0.095 }$ & $ 3.104 \pm { 0.037 }$ & $ 0.5789 \pm { 0.0182 }$ & $ 30.7 \pm { 2.8 }$ & $ 325.4 \pm { 6.3 }$ & $ 158 \pm { 10 }$ & 0.95 & $ 0.137 \pm { 0.017 }$ & $ 0.127 \pm { 0.016 }$ \\
57 &  70 Oph AB (\ref{sect:70Oph}) &  P,T0  & 12 & $ 88.126 \pm { 0.010 }$ & $ 2072.169 \pm { 0.093 }$ & $ 4.570 \pm { 0.007 }$ & $ 0.4951 \pm { 0.0026 }$ & $ 120.74 \pm { 0.16 }$ & $ 121.49 \pm { 0.11 }$ & $ 192.85 \pm { 0.35 }$ & 0.53 & $ 0.928 \pm { 0.015 }$ & $ 0.711 \pm { 0.015 }$ \\
67 &  GJ 169.1 (A+C)B  &  P,T0  & 11 & $ 1800 \pm { 19 }$ & $ 1799.0 \pm { 1.0 }$ & $ 35.4 \pm { 3.1 }$ & $ 0.755 \pm { 0.055 }$ & $ 103.6 \pm { 1.8 }$ & $ 9.1 \pm { 1.6 }$ & $ 144.7 \pm { 9.9 }$ & 0.80 & $ 0.76 \pm { 0.20 }$ & $ 1.54 \pm { 0.41 }$ \\
84 &  $\eta$ Cas AB  &  P,T0  & 13 & $ 472.0 \pm { 0.9 }$ & $ 1889.6 \pm { 1.0 }$ & $ 11.92 \pm { 0.17 }$ & $ 0.492 \pm { 0.021 }$ & $ 35.2 \pm { 1.2 }$ & $ 99.2 \pm { 5.3 }$ & $ 87.8 \pm { 4.1 }$ & 0.47 & $ 0.935 \pm { 0.041 }$ & $ 0.647 \pm { 0.030 }$ \\
85 &  36 Oph AB  &  P,T0  & 14 & $ 471 \pm { 27 }$ & $ 2017.5 \pm { 5.2 }$ & $ 5.232 \pm { 0.023 }$ & $ 0 \pm { 0.0013 }$ & $ 114.7 \pm { 1.0 }$ & $ 314.06 \pm { 0.63 }$ & $ 345.5 \pm { 3.8 }$ & 0.27 & $ 0.0678 \pm { 0.0080 }$ & $ 0.0678 \pm { 0.0080 }$ \\
100 &  EQ Peg AB  &  P,T0  & 15 & $ 228.061 \pm { 0.006 }$ & $ 1864.056 \pm { 0.003 }$ & $ 4.825 \pm { 0.007 }$ & $ 0.1970 \pm { 0.0025 }$ & $ 135.90 \pm { 0.18 }$ & $ 249.95 \pm { 0.20 }$ & $ 306.67 \pm { 0.06 }$ & 0.86 & $ 0.3440 \pm { 0.0053 }$ & $ 0.1849 \pm { 0.0052 }$ \\
103 &  GJ 338 AB  &  P,T0,q  & 11 & $ 934 \pm { 71 }$ & $ 1538 \pm { 46 }$ & $ 19.35 \pm { 0.61 }$ & $ 0.301 \pm { 0.085 }$ & $ 48.2 \pm { 2.8 }$ & $ 22.6 \pm { 7.7 }$ & $ 257.6 \pm { 7.1 }$ & 0.25 & $ 1.07 \pm { 0.19 }$ & $ 1.04 \pm { 0.19 }$ \\
118 &  $\xi$ Boo AB  &  P,T0  & 5 & $ 152.46 \pm { 0.062 }$ & $ 2061.90 \pm { 0.10 }$ & $ 4.933 \pm { 0.012 }$ & $ 0.509 \pm { 0.004 }$ & $ 140.06 \pm { 0.18 }$ & $ 166.78 \pm { 0.77 }$ & $ 22.8 \pm { 1.0 }$ & 0.37 & $ 0.910 \pm { 0.018 }$ & $ 0.673 \pm { 0.017 }$ \\
176 &  CD-44 3045 AB  &  T0,q  & 16 & $ 105 \pm { 34 }$ & $ 1978.3 \pm { 2.3 }$ & $ 2.49 \pm { 0.44 }$ & $ 0.20 \pm { 0.20 }$ & $ 109.1 \pm { 1.3 }$ & $ 54.4 \pm { 2.8 }$ & $ 0 \pm { 47 }$ & 1.19 & $ 0.41 \pm { 0.35 }$ & $ 0.32 \pm { 0.27 }$ \\
190 &  GJ 66 AB  &  P,T0  & 11 & $ 468 \pm { 24 }$ & $ 1807 \pm { 24 }$ & $ 8.51 \pm { 0.38 }$ & $ 0.36 \pm { 0.05 }$ & $ 126.2 \pm { 2.1 }$ & $ 12.5 \pm { 5.2 }$ & $ 19 \pm { 18 }$ & 0.68 & $ 0.77 \pm { 0.13 }$ & $ 0.78 \pm { 0.13 }$ \\
196 &  $\mu$ Her BC  &  P  & 17 & $ 43.141 \pm { 0.008 }$ & $ 2008.442 \pm { 0.039 }$ & $ 1.401 \pm { 0.003 }$ & $ 0.142 \pm { 0.012 }$ & $ 65.71 \pm { 0.10 }$ & $ 59.57 \pm { 0.36 }$ & $ 177.9 \pm { 1.8 }$ & 0.28 & $ 0.4583 \pm { 0.0094 }$ & $ 0.3947 \pm { 0.0093 }$ \\
202 &  SCR J1546-5534 AB  &  P  & 18 & $ 36.56 \pm { 4.7 }$ & $ 2020.24 \pm { 0.41 }$ & $ 1.08 \pm { 0.23 }$ & $ 0.827 \pm { 0.069 }$ & $ 75.4 \pm { 2.3 }$ & $ 19.1 \pm { 2.6 }$ & $ 50.2 \pm { 8.4 }$ & 61 & $ 0.52 \pm { 0.37 }$ & $ 0.20 \pm { 0.15 }$ \\
213 &  G 89-32 AB  &    & 19 & $ 19.793 \pm { 0.106 }$ & $ 2016.0905 \pm { 0.0038 }$ & $ 0.5767 \pm { 0.0019 }$ & $ 0.5421 \pm { 0.0016 }$ & $ 19.72 \pm { 0.36 }$ & $ 106.60 \pm { 0.98 }$ & $ 30.56 \pm { 1.01 }$ & 1.69 & $ 0.1758 \pm { 0.0045 }$ & $ 0.1688 \pm { 0.0044 }$ \\
240 &  SCR J0630-7643 AB  &  P  & 11 & $ 35 \pm { 0.111 }$ & $ 2029.28 \pm { 0.73 }$ & $ 2.23 \pm { 0.42 }$ & $ 0.919 \pm { 0.029 }$ & $ 72.3 \pm { 3.8 }$ & $ 145.9 \pm { 2.2 }$ & $ 91.47 \pm { 0.43 }$ & 0.64 & $ 3.2 \pm { 1.8 }$ & $ 3.1 \pm { 1.8 }$ \\
309 &  AT Mic AB  &    &   & $ 154 \pm { 12 }$ & $ 2032.56 \pm { 0.18 }$ & $ 2.70 \pm { 0.10 }$ & $ 0.598 \pm { 0.012 }$ & $ 158.7 \pm { 2.1 }$ & $ 102 \pm { 14 }$ & $ 65.5 \pm { 9.4 }$ & 0.87 & $ 0.396 \pm { 0.077 }$ & $ 0.396 \pm { 0.077 }$ \\
1004 &  Ross 440 AB  &    & 7 & $ 19.242 \pm { 0.037 }$ & $ 2020.466 \pm { 0.008 }$ & $ 0.6604 \pm { 0.0004 }$ & $ 0.323 \pm { 0.0013 }$ & $ 140.02 \pm { 0.08 }$ & $ 51.68 \pm { 0.13 }$ & $ 281.02 \pm { 0.26 }$ & 0.49 & $ 0.4854 \pm { 0.0081 }$ & $ 0.3480 \pm { 0.0079 }$ \\
\hline
\end{tabular}
\tablefoot{(a) For the systems discussed separately, the corresponding section is indicated in brackets after their designation.}
\tablebib{
(1)~\citetads{2024AN....34530158B};
(2)~\citetads{2024A&A...685L...9G};
(3)~\citetads{2000A&A...353..253W};
(4)~\citetads{2025AJ....170...52G};
(5)~\citetads{2025RAA....25a5016I};
(6)~\citetads{2022AJ....163..288C};
(7)~\citetads{2019ApJ...871...63M};
(8)~\citetads{2022ApJS..262...21F};
(9)~\citetads{2022AcA....72..113L};
(10)~\citetads{2021AJ....162...53M};
(11)~\citetads{2020JDSO...16..229K};
(12)~\citetads{2026ApJ..1009..199L};
(13)~\citetads{2026MNRAS.549ag838G};
(14)~\citetads{2017ApJ...844..103T};
(15)~\citetads{2022AJ....164...93C};
(16)~\citetads{2003IAUDS.151....1Z};
(17)~\citetads{2026A&A...709A.145M};
(18)~\citetads{2022AJ....163..178V};
(19)~\citetads{2020AJ....160....7T}.
}
\end{sidewaystable*}


\begin{sidewaystable*}[p]
\caption{Photocentric orbital solutions for single stars in the 10\,pc sample.}
\label{table:photorbits}
\centering
\tiny
\setlength\tabcolsep{2.1pt}
\renewcommand{\arraystretch}{1.2}
\begin{tabular}{llclcccccccccccc}
\hline \hline
\noalign{\smallskip}
Sys$^a$ & Designation$^b$ & \textit{Gaia} DR4 & SpT & $G$ (mag) & $C_{\chi^2}$$^c$ & $S/N$ peak$^d$ & $F2_\mathrm{gof}$ & $m_A$ ($\mathrm{M_{\odot}}$)$^e$  & $m_B$ ($\mathrm{M_{\rm Jup}}$)$^e$ & $P$ (d) & $a_1$ (mas)$^f$ & $a_2$ (au)$^g$ & $i$ (deg) & $\Omega$ (deg) & $\omega$ (deg)$^h$ \\
\hline \noalign{\smallskip}
\multicolumn{16}{c}{\textit{Robust solutions}} \\
1 & \object{Proxima Cen} (\ref{proxcen_planets}) & 5853498713190525696 & M5.5 & 9.02 & 0.059 & 7.95 & 23.5 & 0.1222 $\pm$ 0.0032 & 0.016 $\pm$ 0.012 & 2106 $\pm$ 730 & 0.16 $\pm$ 0.11 & 1.60 $\pm$ 0.38 & 73.1 $\pm$ 7.8 & 358.5 $\pm$ 6.9 & 82.1 $\pm$ 6.9 \\
11 & $\epsilon$ Eri (\ref{epseri_planet}) & 5164707970261890560 & K2 & 3.48 & 0.641 & 11.0& 66.4 & 0.772 $\pm$ 0.016 & 1.20 $\pm$ 0.27 & 2824 $\pm$ 376 & 1.66 $\pm$ 0.34 & 3.59 $\pm$ 0.34 & 45.7 $\pm$ 6.4 & 336 $\pm$ 13 & 13 $\pm$ 16 \\
 37 & \object{TZ Ari} (\ref{other_planets}) & 76868614540049408 & M4.5 & 10.71 & 4.356 & 4.61 & 21.0 & 0.1465 $\pm$ 0.0045 & 0.416 $\pm$ 0.015 & 772.5 $\pm$ 6.4 & 0.526 $\pm$ 0.016 & 0.869 $\pm$ 0.014 & 132.8 $\pm$ 3.7 & 345.6 $\pm$ 5.4 & 56.0 $\pm$ 4.6 \\ 
45 & \object{IL Aqr} (\ref{other_planets}) & 2603090003484152064 & M4 & 8.90 & 1.224 & 3.10 & 11.8 & 0.3456 $\pm$ 0.0099 & 2.26 $\pm$ 0.14 & 60.821 $\pm$ 0.072 & 0.284 $\pm$ 0.017 & 0.2124 $\pm$ 0.0022 & 47.2 $\pm$ 5.7 & 359.0 $\pm$ 7.5 & 277.5 $\pm$ 7.7 \\ 
46 & \object{L 143-23} & 5254061535106490112 & M5.5 & 11.87 & 0.044 & 3.98 & 18.4 & 0.1069 $\pm$ 0.0021 & 0.057 $\pm$ 0.010 & 443 $\pm$ 10 & 0.057 $\pm$ 0.010 & 0.540 $\pm$ 0.012 & 89.5 $\pm$ 8.5 & 32.0 $\pm$ 8.4 & 350 $\pm$ 10 \\
51 & \object{AD Leo} & 625453654702751872 & M3 & 8.25 & 0.040 & 4.44 & 24.0 & 0.433 $\pm$ 0.011 & 0.226 $\pm$ 0.049 & 763 $\pm$ 40 & 0.124 $\pm$ 0.026 & 1.237 $\pm$ 0.054 & 99.1 $\pm$ 7.5 & 288.1 $\pm$ 8.4 & 309 $\pm$ 12 \\
52 & \object{GJ 832} (\ref{gj832_planet}) & 6562924609150908416 & M1.5 & 7.78 & 1.459 & 24.07 & 11.5 & 0.449 $\pm$ 0.012 & 0.882 $\pm$ 0.057 & 3598 $\pm$ 175 & 1.328 $\pm$ 0.070 & 3.52 $\pm$ 0.14 & 51.0 $\pm$ 3.1 & 57.1 $\pm$ 3.2 & 57.3 $\pm$ 3.2 \\ 
62 & \object{G 254-29} & 1129149723913123456 & M4e & 9.58 & 0.072 & 4.97 & 17.5 & 0.2497 $\pm$ 0.0077 & 0.081 $\pm$ 0.023 & 467 $\pm$ 16 & 0.044 $\pm$ 0.012 & 0.741 $\pm$ 0.025 & 102 $\pm$ 15 & 72 $\pm$ 15 & 70 $\pm$ 16 \\
104 & \object{LP 368-128} & 685103912857072640 & M6.5 & 13.43 & 0.513 & 10.67 & 15.1 & 0.0958 $\pm$ 0.0029 & 0.127 $\pm$ 0.010 & 1623 $\pm$ 72 & 0.247 $\pm$ 0.016 & 1.236 $\pm$ 0.049 & 93.2 $\pm$ 5.4 & 356.2 $\pm$ 4.9 & 11.5 $\pm$ 4.1 \\
154 & \object{G 258-33} & 2257597439718033536 & M4.5 & 11.93 & 0.038 & 5.87 & 14.6 & 0.1374 $\pm$ 0.0041 & 0.037 $\pm$ 0.010 & 1818 $\pm$ 418 & 0.051 $\pm$ 0.012 & 1.50 $\pm$ 0.25 & 100 $\pm$ 14 & 54 $\pm$ 12 & 22 $\pm$ 16 \\
157 & \object{L 499-56} & 6575069780231675264 & M3 & 10.50 & 0.100 & 4.84 & 9.4 & 0.2570 $\pm$ 0.0079 & 0.435 $\pm$ 0.073 & 142.4 $\pm$ 1.3 & 0.071 $\pm$ 0.012 & 0.3393 $\pm$ 0.0055 & 81 $\pm$ 11 & 305 $\pm$ 12 & 289 $\pm$ 11 \\ 
233 & \object{GJ 849} & 2627117287488522240 & M3.5 & 9.27 & 2.160 & 15.01 & 27.3 & 0.475 $\pm$ 0.012 & 1.026 $\pm$ 0.095 & 1914 $\pm$ 85 & 0.551 $\pm$ 0.048 & 2.354 $\pm$ 0.089 & 70.8 $\pm$ 4.0 & 310.9 $\pm$ 4.8 & 282.7 $\pm$ 2.6 \\ 
253 & \object{V374 Peg} & 1893189736896880640 & M3.5e & 10.66 & 0.050 & 4.14 & 17.6 & 0.2840 $\pm$ 0.0085 & 0.261 $\pm$ 0.050 & 461 $\pm$ 10 & 0.074 $\pm$ 0.014 & 0.767 $\pm$ 0.019 & 90.8 $\pm$ 8.4 & 278.4 $\pm$ 8.9 & 350 $\pm$ 11 \\
281 & \object{EGGR 41} & 3186021141200137472 & DQ8 & 13.62 & 0.031 & 4.63 & 17.9 & 0.6140 $\pm$ 0.0020 & 0.38 $\pm$ 0.13 & 403 $\pm$ 12 & 0.056 $\pm$ 0.020 & 0.907 $\pm$ 0.019 & 108 $\pm$ 26 & 319 $\pm$ 26 & 333 $\pm$ 21 \\
290 & \object{GJ 3512} (\ref{other_planets}) & 1040827088726734976 & M5.5 & 13.11 & 2.469 & 21.13 & 20.1 & 0.1266 $\pm$ 0.0038 & 0.472 $\pm$ 0.033 & 2294 $\pm$ 122 & 0.642 $\pm$ 0.036 & 1.709 $\pm$ 0.078 & 84.1 $\pm$ 2.2 & 64.0 $\pm$ 1.1 & 2.7 $\pm$ 2.1 \\
292 & \object{L 35-12} & 5203276810942065536 & M4.5 & 11.58 & 0.051 & 4.48 & 23.9 & 0.2251 $\pm$ 0.0071 & 0.83 $\pm$ 0.26 & 62.71 $\pm$ 0.22 & 0.069 $\pm$ 0.021 & 0.1879 $\pm$ 0.0024 & 77 $\pm$ 16 & 327 $\pm$ 17 & 291 $\pm$ 17 \\
300 & \object{PM J20502-3424} & 6779821003058453120 & M5e & 12.07 & 0.038 & 4.01 & 10.9 & 0.1727 $\pm$ 0.0052 & 0.113 $\pm$ 0.027 & 773 $\pm$ 32 & 0.060 $\pm$ 0.014 & 0.918 $\pm$ 0.034 & 105.1 $\pm$ 9.8 & 270 $\pm$ 12 & 21 $\pm$ 13 \\
316 & \object{LP 655-48} & 3200303384927512960 & M6e & 14.92 & 0.527 & 8.70 & 11.9 & 0.0890 $\pm$ 0.0027 & 0.456 $\pm$ 0.026 & 1158 $\pm$ 17 & 0.483 $\pm$ 0.025 & 0.963 $\pm$ 0.019 & 72.6 $\pm$ 3.3 & 300.9 $\pm$ 3.5 & 346.3 $\pm$ 3.7 \\ 
\hline \noalign{\smallskip}
\multicolumn{16}{c}{\textit{Long-period partially constrained solutions}} \\
111 & \object{L 100-115} & 5243594081269535872 & M4 & 11.16 & 0.159 & 7.57 & 17.1 & 0.1764 $\pm$ 0.0053 & $\sim$0.2 & $\sim$4873 & $\sim$0.4 & 3.2 $\pm$ 2.8 & 119 $\pm$ 36 & 38 $\pm$ 47 & 31 $\pm$ 58 \\
219 & \object{LP 666-9} & 5761985432616501376 & M9 & 15.89 & 0.44 & 9.96 & 20.4 & 0.0790 $\pm$ 0.0024 & $\sim$0.3 & 2239 $\pm$ 349 & $\sim$0.7 & 1.44 $\pm$ 0.16 & $\sim$180 & $\sim$65 & $\sim$14 \\
220 & \object{AP Col} & 2886233695250041216 & M5 & 11.14 & 0.177 & 8.99 & 24.7 & 0.2225 $\pm$ 0.0067 & $\sim$0.3 & $\sim$4374 & $\sim$0.4 & 3.2 $\pm$ 2.2 & 119 $\pm$ 16 & 315 $\pm$ 43 & 57 $\pm$ 50 \\
325 & \object{UPM J0815-2344} & 5699418131466175488 & M4 & 11.08 & 0.052 & 6.34 & 41.4 & 0.25342 $\pm$ 0.0076 & $\sim$0.3 & $\sim$8919 & $\sim$0.5 & $\sim$5.3 & $\sim$0.0 & $\sim$36 & $\sim$69 \\
\hline \noalign{\smallskip}
\multicolumn{16}{c}{\textit{Spurious one-year period solutions probably due to the effects of saturation}} \\
21 & \object{$\tau$ Cet} & 2452378776434477184 & G8.5 & 3.31 & 0.060 & 4.00 & 70.2 & 0.812 $\pm$ 0.016 & 1.91 $\pm$ 0.76 & 385.2 $\pm$ 5.8 & 0.59 $\pm$ 0.24 & 0.967 $\pm$ 0.016 & 48 $\pm$ 16 & 60 $\pm$ 25 & 311 $\pm$ 31 \\
93 & \object{$\delta$ Pav} & 6427464123776727168 & G8 & 3.37 & 0.057 & 4.30 & 135.8 & 0.904 $\pm$ 0.018 & 1.84 $\pm$ 0.42 & 379.9 $\pm$ 5.4 & 0.316 $\pm$ 0.072 & 0.993 $\pm$ 0.016 & 46 $\pm$ 17 & 339 $\pm$ 30 & 75 $\pm$ 29 \\
145 & \object{$\beta$ Hyi} & 4683897617110115200 & G2 & 2.66 & 0.336 & 4.65 & 552.6 & 0.953 $\pm$ 0.019 & 10.9 $\pm$ 2.0 & 377.7 $\pm$ 2.6 & 1.47 $\pm$0.27 & 1.006 $\pm$ 0.011 & 51.4 $\pm$8.3 & 12 $\pm$ 11 & 40 $\pm$ 11 \\
175 & \object{Tabit} & 3288921720025503360 & F6.0 & 3.08 & 0.149 & 4.25 & 95.2 & 0.946 $\pm$ 0.019 & 7.4 $\pm$ 2.9 & 349.7 $\pm$ 5.3 & 0.89 $\pm$ 0.34 & 0.954 $\pm$ 0.016 & 93 $\pm$ 21 & 20 $\pm$ 41 & 317 $\pm$ 13 \\
249 & \object{Rana}  & 5164120762333028736 & K0 & 3.29 & 0.085 & 4.23 & 69.4 & 0.937 $\pm$ 0.019 & 7.0 $\pm$ 3.8 & 372.6 $\pm$ 5.5 & 0.78 $\pm$ 0.42 & 0.992 $\pm$ 0.016 & 68.0 $\pm$ 9.9 & 63 $\pm$ 12 & 310 $\pm$ 18 \\
\hline
\end{tabular}
\tablefoot{The orbital fits were all done considering a circular orbit ($e=0$).\\ (a) `Sys' is the reference number of the stellar system as defined by \citetads{2021A&A...650A.201R}.
(b) For the systems discussed separately, the corresponding section is indicated in brackets after their designation.
(c) $C_{\chi^2}$ is defined in Eq.~\ref{eq:cchi2}.
(d) `Peak' is the signal-to-noise ratio of the main peak in the periodogram.
(e) The star mass is listed in the  $m_A$ column and $m_B$ is the mass of the candidate companion.
(f) Angular radius of the photocentric orbit.
(g) Linear radius of the companion orbit.
(h) $\omega$ is here defined as the mean argument of latitude for the reference Gaia epoch (2017.5).}
\end{sidewaystable*}

\FloatBarrier
\end{appendix}
\end{document}